\pdfoutput=1
\PassOptionsToPackage{unicode}{hyperref}
\PassOptionsToPackage{hyphens}{url}
\documentclass[
  letterpaper,
  11pt]{article}
\usepackage{amsmath,amssymb}
\usepackage{lmodern}
\usepackage{iftex}
\usepackage[T1]{fontenc}
\usepackage[utf8]{inputenc}
\usepackage{textcomp}
\IfFileExists{upquote.sty}{\usepackage{upquote}}{}
\IfFileExists{microtype.sty}{%
  \usepackage[]{microtype}
  \UseMicrotypeSet[protrusion]{basicmath} %
}{}
\makeatletter
\@ifundefined{KOMAClassName}{%
  \IfFileExists{parskip.sty}{%
    \usepackage{parskip}
  }{%
    \setlength{\parindent}{0pt}
    \setlength{\parskip}{6pt plus 2pt minus 1pt}}
}{%
  \KOMAoptions{parskip=half}}
\makeatother
\usepackage{xcolor}
\IfFileExists{xurl.sty}{\usepackage{xurl}}{} %
\IfFileExists{bookmark.sty}{\usepackage{bookmark}}{\usepackage{hyperref}}
\hypersetup{
  pdftitle={When a Phonological Deficit Becomes Dyslexia: Grain Size as Cost Minimization Across Orthographies},
  hidelinks,
  pdfcreator={LaTeX via pandoc}}
\usepackage{longtable,booktabs,array}
\usepackage{calc} %
\usepackage{etoolbox}
\makeatletter
\patchcmd\longtable{\par}{\if@noskipsec\mbox{}\fi\par}{}{}
\makeatother
\IfFileExists{footnotehyper.sty}{\usepackage{footnotehyper}}{\usepackage{footnote}}
\makesavenoteenv{longtable}
\usepackage{graphicx}
\makeatletter
\def\maxwidth{\ifdim\Gin@nat@width>\linewidth\linewidth\else\Gin@nat@width\fi}
\def\maxheight{\ifdim\Gin@nat@height>\textheight\textheight\else\Gin@nat@height\fi}
\makeatother
\setkeys{Gin}{width=\maxwidth,height=\maxheight,keepaspectratio}
\makeatletter
\def\fps@figure{htbp}
\makeatother
\providecommand{\tightlist}{%
  \setlength{\itemsep}{0pt}\setlength{\parskip}{0pt}}
\usepackage[T1]{fontenc}
\usepackage[utf8]{inputenc}
\usepackage{lmodern}
\usepackage{textcomp}
\usepackage{amsmath,amssymb}
\usepackage{booktabs,longtable,array}
\usepackage{graphicx}
\usepackage{needspace}
\usepackage[margin=1in]{geometry}
\def\UrlBreaks{\do\.\do\/\do\-\do\_\do\:\do0\do1\do2\do3\do4\do5\do6\do7\do8\do9}
\AtBeginDocument{\hypersetup{pdftitle={When a Phonological Deficit Becomes Dyslexia: Grain Size as Cost Minimization Across Orthographies},pdfauthor={Adam Y. Shavit}}}
\DeclareUnicodeCharacter{2212}{\ensuremath{-}}
\DeclareUnicodeCharacter{2713}{\ensuremath{\checkmark}}
\DeclareUnicodeCharacter{00D7}{\ensuremath{\times}}
\DeclareUnicodeCharacter{2248}{\ensuremath{\approx}}
\DeclareUnicodeCharacter{27E8}{\ensuremath{\langle}}
\DeclareUnicodeCharacter{27E9}{\ensuremath{\rangle}}
\DeclareUnicodeCharacter{03B5}{\ensuremath{\varepsilon}}
\DeclareUnicodeCharacter{0394}{\ensuremath{\Delta}}
\DeclareUnicodeCharacter{00B2}{\ensuremath{^2}}
\DeclareUnicodeCharacter{00BD}{\ensuremath{\tfrac{1}{2}}}
\DeclareUnicodeCharacter{220E}{\ensuremath{\blacksquare}}
\ifLuaTeX
  \usepackage{selnolig}  %
\fi

\title{When a Phonological Deficit Becomes Dyslexia: Grain Size as Cost
Minimization Across Orthographies}
\author{Adam Y. Shavit\\ {\small Hunter College and the Graduate Center, City University of New York}\\ {\small ORCID 0009-0008-1235-0995 \textperiodcentered{} Correspondence: as1127@hunter.cuny.edu}}
\date{}

\begin{document}
\maketitle

\begin{center}\rule{0.5\linewidth}{0.5pt}\end{center}

\hypertarget{abstract}{%
\subsection{Abstract}\label{abstract}}

The same phonological deficit may lead to dyslexia in one writing system
but not another. The granularity-and-transparency hypothesis predicts
this from the size of written units and how consistently they map to
sounds. We formalize this account as a cost readers minimize by choosing
a \emph{grain size}, the unit size used to pronounce every word. A
grain's cost adds three parts: uncertainty about pronunciation, a cost
per stored unit, and a cost per link that rises with deficit severity. A
link joins two units when a word is sounded out, so smaller units need
more links. Reading fails if every grain costs more than a threshold.
For this cost we prove four results at any severity, threshold and cost
per stored unit. A greater deficit never makes the best grain smaller. A
reader who succeeds in one writing system succeeds in any system costing
no more on every part at every grain. If no setting makes a grain best,
it costs no less on every part than another grain or a weighted average
of grains, which no reader can choose. A whole word needs no links, so
if the whole-word grain costs at most the threshold, reading fails at no
severity. At least four of the model's predictions are wrong, including
that units shrink as skill grows (if severity falls with skill) and that
Japanese readers never become dyslexic if they store kanji and read
kanji words whole. Published dyslexia rates cannot test predicted
differences between countries, because studies define dyslexia
differently. An acquisition version adds one term: a reader with a
greater deficit keeps less of the link saving that larger units offer.
At our settings its readers keep the smallest units, whose many links
make reading fail at high enough severity in every measured system,
Japanese included. Published findings do not settle which version is
right.

\hypertarget{introduction}{%
\subsection{1. Introduction}\label{introduction}}

Dyslexia looks different in different writing systems. The underlying
deficit is usually phonological, a difficulty with the sounds of speech,
and it is not specific to one language. Researchers who compare
languages conclude that its effect on reading depends on what the
writing system requires of the reader. Even the main symptom differs. In
deep orthographies, where spelling maps to sound inconsistently, readers
with dyslexia make accuracy errors. In shallow orthographies, where the
mapping is consistent, their accuracy is near ceiling and they read
slowly and effortfully (Lyytinen et al., 2015).

One published case shows the dependence on the writing system within a
single reader. Wydell and Butterworth (1999) report AS, a 16-year-old
English--Japanese bilingual boy who was severely dyslexic in English. In
Japanese he read kanji and kana at the level of Japanese undergraduates
and graduates. At 16 he read above his age level, better than many of
his Japanese contemporaries. His digit span was the same in both
languages: 5 forwards and backwards, ``1 SD below the age-matched norm,
and at the bottom of the normal range'' (p.~290). His Japanese reading
showed no sign of this weak memory score: his kanji naming latencies
matched those of Japanese adults aged 20 and 22, and he read Katakana
nonwords with 91.3\% accuracy against a control figure of 92.1\%.
English readers with phonological dyslexia, by contrast, do poorly on
nonword reading. A single case shows only that severe dyslexia in one
language can occur with good reading in another, not how often it
occurs. The case also fits the idea that a deficit harms reading only
past some level: a reader fails when the cost of reading exceeds a
threshold. The case's support for a threshold is weak: in Japanese, AS's
deficit shows only as a low memory score, and AS's one kanji-reading
score below the normal adult range, for rare words with irregular
whole-word readings, may reflect too little exposure to those words
(p.~286).

Two theories identify the properties of a writing system that shape how
a phonological deficit affects reading. Ziegler and Goswami's (2005)
psycholinguistic grain size theory names consistency and granularity
among three problems that a beginning reader must solve. Wydell and
Butterworth's granularity-and-transparency hypothesis names two
dimensions and treats them as independent. A reader's grain size is the
size of the written unit used to pronounce a word, from a single letter
up to a whole word. \emph{Transparency} is whether the print-to-sound
mapping is one-to-one. \emph{Granularity} is a property of the writing
system: the size of the smallest written unit that represents sound. It
is coarse when that unit is a whole character or a whole word. Under
Wydell and Butterworth's hypothesis, an orthography that is transparent
or coarse-grained will not produce a \emph{high incidence} of
phonological dyslexia, a wording that leaves room for some cases,
although they also write that it ``should not manifest itself'' there
(p.~282). Kana is transparent: almost every character maps one-to-one to
a mora, a syllable-like unit of Japanese. Kanji is coarse-grained. The
character-to-sound mapping of kanji is very opaque, but the smallest
unit that determines a pronunciation is the whole character or the whole
word. Kanji therefore does not require the assembly of sounds below the
syllable that English requires. English is neither transparent nor
coarse-grained: its granularity is fine and its mapping is not always
one-to-one. Against this hypothesis, Ziegler and Goswami predict that
the incidence of dyslexia will be very similar across consistent and
inconsistent orthographies, though its manifestation might differ, and
that coarse grains will not reduce phonological dyslexia in any simple
way (p.~20). Ziegler and Goswami's granularity problem implies that an
English reader could avoid fine-grained assembly only by storing many
larger units, up to whole words. We quantify the cost of storage: we
count the units a reader must store and weigh them against the
uncertainty left about pronunciation and the cost of assembling sounds.

Grain size theory describes a trade-off but does not formalize it.
Larger units save assembly and cost more to store. Whether larger units
are also less ambiguous depends on how ambiguity is counted (§2.1). Two
existing tools bear on this trade-off. Conditional entropy
\(H(\text{pronunciation} \mid  \text{unit})\), the uncertainty that
remains about a unit's pronunciation, is an established theory-neutral
measure of depth at word onset (Borgwaldt, Hellwig \& De Groot, 2005,
and later studies). Minimum description length, which selects the
representation that makes the data shortest to write down, is a standard
formal account of learning as compression, and our cost resembles a
description length. Vousden, Ellefson, Solity and Chater (2011) used
description length to compare unit sizes for reading English. Their
description length adds the cost of listing the spelling-to-sound
mappings to the cost of recovering pronunciations from them. The
Less-is-Better model of Yang, Frank and van den Bosch (2020) also
balances storage against processing. The model builds a lexicon of units
that keeps down both the number of unit types stored and the number of
unit tokens a text is split into. Yang, van den Bosch and Frank (2022)
found that the model's units predict readers' eye fixations better than
words do. Virpioja et al.~(2018) tested Morfessor, a segmenter that
balances the storage of its lexicon against the cost of coding the data,
against lexical decision times for Finnish complex nouns. Three
connectionist reading models bear on the same question but have no
explicit cost: their representations come from training. In Harm and
Seidenberg's (1999) network, a mild phonological impairment hurt nonword
reading and a more severe one also hurt exception words (irregular
spellings such as \emph{pint}). Ijuin and Wydell (2018) built a network
of the same kind for Japanese to test the granularity dimension of
Wydell and Butterworth's hypothesis. Smith, Monaghan and Huettig (2021)
trained the triangle model, another network of this family, on
alphabetic, alphasyllabic, consonantal, syllabic and logographic writing
systems, with the phonological and semantic structure of the language
controlled. Networks trained on a shallow alphabet showed more
phoneme-level structure in their phonological representations during
reading than networks trained on a deep alphabet. A search of OpenAlex
and Semantic Scholar in December 2026 found no published model in which
a reader chooses a grain size with all four elements of this paper's
model together: ambiguity, storage, an assembly cost that grows with
phonological difficulty, and a threshold for failure. We price the
assembly of units by a reader's phonological difficulty and add a
threshold above which reading fails. We do not derive our cost function
from description length, and §2.1 and Appendix C state how our cost
differs from a description length. The aim of this paper is to write the
trade-off as a cost for each grain size, to compute the cost's terms
from word lists, and to test what the cost predicts.

Writing the trade-off as a cost lets us test claims that the verbal
theories state only loosely. Several of the model's own predictions fail
those tests (§6). The contrast between English and Japanese sets the
range of the storage cost, so the model does not predict that contrast
(§7). The model does not fully account for the bilingual reader AS
either (§8). No data here pair a reader's measured deficit with that
reader's reading (§8.1). Without the acquisition term of §2.3, four
results are proved for every value of the model's free parameters (§4).
First, a reader with a greater deficit never moves to a grain with
smaller units (fewer letters per unit). Second, if one writing system
costs no more than another on each part of the cost at every grain,
every reader who can read the second can also read the first. Third, a
grain that no parameter setting selects is either dominated or shadowed.
A dominated grain has a competitor that is no worse on any part of the
cost and better on at least one. No single grain dominates a shadowed
grain, but a weighted blend of grains (a \emph{mixture}) does. A reader
who minimizes a cost that adds its parts therefore never picks a
shadowed grain, although a reader with fixed caps on storage and
assembly would. Fourth, a whole-word grain that costs no more than the
threshold prevents reading failure at every severity.

\hypertarget{the-model}{%
\subsection{2. The model}\label{the-model}}

We use the model in four forms. The plain, acquisition and partition
versions are alternatives, and we leave the choice among them open
(§6.5, Appendix C). Layer 2 adds accuracy and reading time to the plain
or the acquisition version. (In §6.1 we also try a pinned variant, which
we do not adopt.)

\begin{itemize}
\tightlist
\item
  \textbf{Plain version, or layer 1 (§2.1).} The reader chooses one
  grain for a whole writing system, which is a simplification: a reader
  probably does not use the same grain for every word (Appendix C). The
  results of §4 and §5 rest on this version's cost.
\item
  \textbf{Layer 2 (§2.2).} Layer 2 computes a reader's accuracy and
  reading time. We built the layer to separate reading errors from slow
  reading. Among readers of one orthography who share a grain of more
  than one unit per word, the layer cannot separate errors from slow
  reading. §6 tests its other predictions.
\item
  \textbf{Acquisition version (§2.3).} A reader with a greater deficit
  gains less from larger units. Grain choice can then reverse, and in
  every orthography of our table reading fails at some severity. At the
  settings we adopt, this version's reader uses the smallest grain at
  every severity, so grain choice plays no part in its predictions
  there. The findings that this version fits therefore do not support a
  reader who changes grain (§6.5).
\item
  \textbf{Partition version (Appendix C).} The reader stores some words
  whole and assembles the rest. The words stored first are those with
  the highest product of frequency and assembly cost. The results of §4
  to §7 do not use this version.
\end{itemize}

Appendix D lists the main scripts, section by section.

\hypertarget{cost}{%
\subsubsection{2.1 Cost}\label{cost}}

The cost is counted in bits of uncertainty about pronunciation. A reader
selects the grain \(g\) that minimizes

\[C(g, \sigma) = H_g + \lambda N_g + \sigma A(g)\]

The two weights are exchange rates. \(\lambda\) is the extra
uncertainty, in bits, that a reader accepts to store one unit type
fewer. \(\sigma\) is the extra uncertainty that a reader accepts to make
one link fewer when assembling a word. The three terms are defined as
follows.

\begin{itemize}
\item
  \(H_{g}\), residual entropy in bits: how unpredictable pronunciation
  is given a unit at grain \(g\). Measured (§3), except at the
  alphabetic whole-word grain.
\item
  \(N_{g}\), observed unit-type count: the number of distinct
  spelling-unit types in the analyzed lexicon (§3). We use the count as
  an uncalibrated proxy for storage cost, not as a measured inventory of
  the units a reader stores. \(\lambda\) is the storage cost per unit,
  charged once for each distinct unit type. Two qualifications follow.
  \(N_{g}\) is a \emph{type count}, so \(\lambda\,N_{g}\) charges a
  forty-thousand-word lexicon and a forty-thousand-symbol alphabet
  identically, which a description-length measure would not. The product
  \(\lambda\,N_{g}\) is therefore only a rough proxy for storage. And
  \(\lambda\) is a cost of \emph{long-term storage}; the assembly term
  represents the cost of working memory.
\item
  \(A(g)\), assembly penalty. Reading sub-lexically means chaining units
  in working memory, and each concatenation is an opportunity for noise.
  With mean word length \(L\) and mean unit size \(s_{g}\), both in
  graphemes, the number of units is \(L/s_{g}\) and the number of links
  is one fewer:

  \[A(g) = \max(0,\; L/s_g - 1)\]

  At the whole-word grain \(A = 0\). The model's account of kanji
  reading comes from this zero, and so does its wrong prediction that
  Japanese reading never fails (§6.1).

  \(g\) is a label and \(s_{g}\) is a number. \(g\) indexes the grains
  and has no arithmetic defined on it. The grain's mean unit size in
  graphemes is \(s_{g}\), and its number of units per word is
  \(n_{g} = L/s_{g}\), so only \(s_{g}\) has a unit of measurement. (§3
  says how \(n_{g}\) is computed.)
\end{itemize}

Manifest dyslexia is \(\min_{g} C(g, \sigma) > \tau\). A reader is
classified as manifest when every grain of the orthography costs more
than the threshold \(\tau\), and avoids that classification if even one
grain costs no more than \(\tau\). A grain whose cost is at most
\(\tau\) is called \emph{affordable}. An orthography in which reading
fails at no severity is called \emph{immune}. In any other orthography,
the severity past which reading fails is called its \emph{critical
severity}. \(\tau\) is a free parameter, one value shared by every
reader and every writing system, and §7 shows it has no absolute scale.

Three writing systems show how the cost works at the adopted settings,
\(\lambda = 2\times 10^{-4}\) and \(\tau = 2\) (Figure 1). We set
\(\tau\) by assumption and took \(\lambda\) from the range of storage
costs at which reading can fail in English and cannot fail in Japanese,
the \emph{admissible band} (§7). The contrast between the two languages
below is therefore an input. Severity is on the model's own scale: no
value of it is a score on a test, and two values can be compared only at
the same settings. In English, the phoneme grain costs least at every
severity at which reading succeeds, and reading fails once severity
passes 0.193. No larger English grain costs 2 bits or less, even with no
deficit. In German, the phoneme grain costs least up to severity 0.208
and the morpheme grain above it, so reading fails only past 0.412. With
the phoneme grain alone, German reading would fail past 0.251. In
Japanese, the mora grain costs least up to severity 0.44 and the
kanji-word grain above it. With the kanji-word grain, a reader stores
the 5,855 distinct kanji characters and reads whole words from them
without links, an assumption on which the Japanese result depends
(§6.1). The grain's cost therefore stays at 1.30 bits at every severity,
and in the plain version Japanese reading never fails, contrary to the
published cases (§6.1). In that version a reader with no deficit uses
the smallest grain in every language (Figure 3), contrary to the
developmental accounts of §6.4.

\begin{figure}
\centering
\includegraphics[width=0.95\textwidth,height=\textheight]{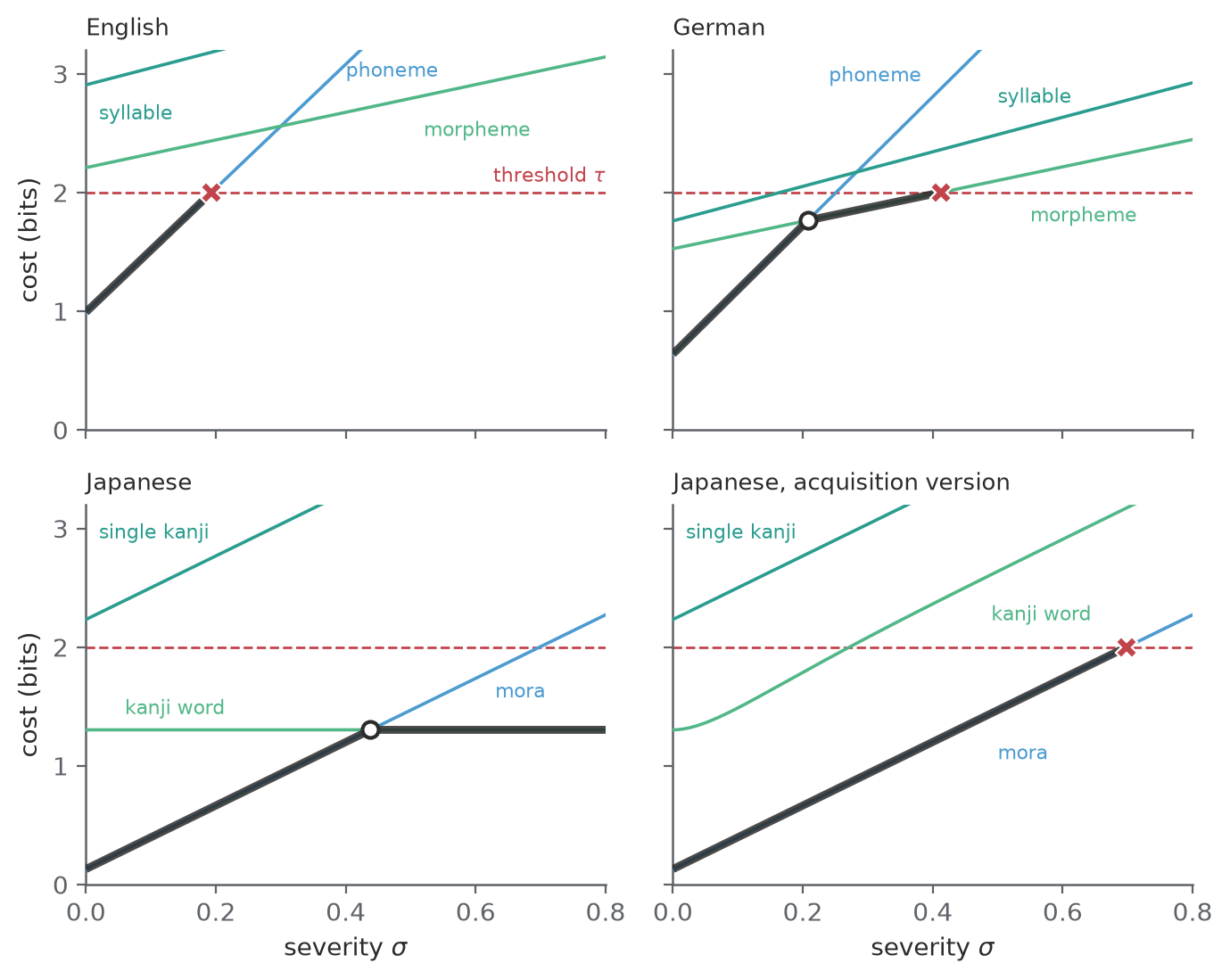}
\caption{The cost of each grain against severity, at the adopted
settings \(\lambda = 2\times 10^{-4}\) and \(\tau = 2\). In the plain
version, each colored line is one grain's cost,
\(H_{g} + \lambda\,N_{g} + \sigma\,A(g)\). The line starts at the
grain's cost at zero severity, and its slope is the number of links per
word. The thick line is the lowest cost, drawn where it is at most the
threshold \(\tau\) (dashed). An open circle marks a change of grain, and
a cross marks the severity above which reading fails. English reading
fails past 0.193 with no change of grain. German reading changes from
the phoneme to the morpheme grain at 0.208 and fails past 0.412.
Japanese reading changes from the mora to the kanji-word grain at 0.44
and never fails, because the kanji-word line is flat. The last panel
shows the acquisition version (§2.3), in which a reader with a greater
deficit keeps less of a larger grain's saving. The kanji-word line then
bends upward and stays more than 1 bit above the mora line, so Japanese
reading stays on the mora and fails past 0.698. The whole-word grain of
English and German, the assumed vocabulary of §3 at the adopted storage
cost, costs 8 bits, above the plotted range.}
\end{figure}

The ambiguity term is normalized per unit, and that choice determines
whether a larger grain counts as less ambiguous. §7 lists the choice
among the free parameters as ``the ambiguity mode'', and we sweep it in
§6.4 (settings in Appendix A.3). \(H_{g}\) is entropy per aligned unit,
while \(A(g)\) counts links per word. The two ways of counting ambiguity
are

\[\begin{aligned} &\text{per-unit:} && C = H_g + \lambda N_g + \sigma A(g) \qquad \text{(the default)}\\ &\text{per-word:} && C = H_g\,(L/s_g) + \lambda N_g + \sigma A(g) \end{aligned}\]

The per-unit count charges each word the ambiguity of one unit,
\(H_{g}\). The per-word count charges each word \(H_{g}\) once for every
unit read, adding each unit's uncertainty as if the units were
pronounced independently. Averaged over the lexicon with the same word
weights, that sum is an upper bound on a word's own pronunciation
uncertainty when the split into units gives no information about the
pronunciation beyond the spelling. Our alignment uses the pronunciation
to set the split, and the word-length ratio of §3 can also break the
bound, so here the bound is not guaranteed. Whether a larger grain is
less ambiguous depends on the normalization and on the measured table.
Appendix B gives the counts under both normalizations, and §5's
classification uses the per-unit count.

The orthography enters through \((H_{g}, N_{g})\) and through the
measured units per word that set \(A(g)\); the reader enters only
through \(\sigma\). The same child, with one value of \(\sigma\), can
therefore fail to read one orthography and succeed in another.

\(\sigma\) has two roles. In the cost above, \(\sigma\) is a reader-side
severity: a phonological deficit, which makes assembling units costly.
In §5 and §7, \(\sigma\) is also a price. Take a reader with fixed
limits on storage and on assembly who wants the least uncertainty those
limits allow. One way to approach that problem is to replace each limit
with a price and pick the grain with the lowest total, and \(\lambda\)
and \(\sigma\) are those two prices. A price that stands in for a limit
in this way is called a \emph{shadow price} (in mathematics, a
non-negative Lagrange multiplier). The \emph{shadowed} grains of §5 take
their name from it. The two roles coincide only under an assumption:
that severity maps monotonically onto the implicit price a reader pays
per assembly link. We therefore read \(\sigma\) as an assembly price
that rises with severity. The optimization results below are exact in
the price, but their psychological interpretation depends on that map.
We do not calibrate the price against a phonological score.

\hypertarget{a-probabilistic-layer-which-does-not-produce-the-dissociation}{%
\subsubsection{2.2 A probabilistic layer, which does not produce the
dissociation}\label{a-probabilistic-layer-which-does-not-produce-the-dissociation}}

A single cost cannot represent two symptoms separately, so it cannot
express the dissociation between accuracy and fluency described in §1.
We added a second layer with two outputs, accuracy and reading time
(also called \emph{decode time}, because the layer leaves out time
outside decoding), each computed from the reader's severity, the
orthography's ambiguity and the number of units in a word. The second
layer does not produce the dissociation, for a mathematical reason given
below. From here on, \emph{layer 1} is §2.1's cost-and-choice model and
\emph{layer 2} is the second layer, because several results below are
true in one layer and false in the other.

The layer needs one new quantity first. Let \(h_0 > 0\) be the
irreducible effort of holding and blending a unit. The effort is the
same at every grain and in every orthography. Unless stated otherwise,
\(h_0\) is 0.05, an assumed value that we did not fit. Then:

\[\begin{aligned} \varepsilon(\sigma, H) &= 1 - \exp(-\sigma(H + h_0)) && \text{failure per link}\\ \text{accuracy} &= (1 - \varepsilon)^{n - 1}, && n = L/s_g \geq 1\\ \text{time} &= n\,(1 + \sigma(H + h_0)) \end{aligned}\]

A link between two units fails with a probability that grows with the
reader's deficit \(\sigma\) and with the orthography's ambiguity \(H\);
a word of \(n\) units has \(n - 1\) links and is read correctly only if
none of them fails; and every one of the \(n\) units adds the same time,
which grows with \(\sigma\) and with \(H\). A word read whole
(\(n = 1\)) has no link, so its accuracy is one. Layer 2's \(\sigma\) is
a different quantity from layer 1's (one-over-bits rather than bits per
link), set equal to it by a conversion constant \(\beta\) that we set to
1 by assumption (§6.1; counted in §7). We count links for accuracy and
units for time, by a convention that the end of this section compares
with two alternatives. The \((H + h_0)\) split was intended to separate
the two channels, because ambiguity \(H\) is language-specific and
assembly effort \(h_0\) is universal.

The equations for accuracy and time are not independent. Substituting
the failure-per-link equation into the accuracy equation gives
\(\log(\text{accuracy}) = -(n - 1)\,\sigma\,(H + h_0)\), and the time
equation then reads

\[\text{time} = n + \frac{n}{n - 1}\,(-\log \text{accuracy}), \qquad n > 1\]

exactly, at every \(\sigma\) and every \(H\). At a fixed number of
units, reading time is the number of units plus a fixed multiple of
minus log accuracy, so the two measures carry the same information.
Appendix A.1 also writes the relation as
\(\text{time} - (n - \log(\text{accuracy})) = \sigma\,(H + h_0)\): the
residual is the slowdown charged to the one unit that has no link of its
own. The equation for \(n > 1\) does not apply at the whole-word grain,
where accuracy is fixed at one by convention and only time changes with
severity.

The coupling is exact only at a fixed number of units per word. At a
fixed \(n > 1\), knowing either channel determines the other, so no
reader and no orthography can move them independently. Across different
numbers of units per word the identity is a \emph{family} of lines
indexed by \(n\), each with intercept \(n\) and slope \(n/(n - 1)\), and
two settings can therefore keep accuracy equal while time differs (at
\(n = 2\) an accuracy of 0.800 costs 2.45 time units and at \(n = 8\)
the same 0.800 costs 8.26), or raise both at once, which is the
slow-but-accurate shape the literature reports. The layer can therefore
produce a dissociation across grains. The layer cannot produce the
dissociation that the literature actually reports \emph{within} an
orthography, if readers there share a fixed grain of more than one unit
per word: at such a grain the coupling is exact and the layer adds
nothing. These statements concern a word with the mean number of units,
which is how the layer is defined. Appendix A.1 bounds how far reading
time can rise while accuracy stays near ceiling, and treats words of
different lengths, for which mean accuracy can stay near ceiling while
mean time rises. The one fixed grain where the coupling does not bind is
the whole word, where accuracy is set to one by convention rather than
predicted (§3 says which readers can afford that grain).

The scale determines which channel is more sensitive to severity. On
logarithmic scales, log accuracy's severity slope divided by log time's
has size \((n - 1)(1 + \sigma\,(H + h_0))\), so accuracy is the more
severity-sensitive channel at every grain of two or more units and any
positive severity, by a factor of at least the number of links. Below
two units the order can reverse. §3 names the two measured alphabetic
grains where it can. On raw accuracy against raw time, accuracy is the
\emph{less} sensitive channel at every severity, so only one statement
holds on every scale: at a given number of units per word above one,
accuracy determines time (Appendix A.1 derives both ratios). The
logarithmic comparison still refutes one expectation: that a shallow
orthography predicts \emph{slow but accurate} reading because accuracy
does not change with \(\sigma\) when \(H\) is small. At \(H = 0\) log
accuracy's severity slope is \(-(n - 1)\,h_0\), which vanishes only if
the universal assembly effort \(h_0\) is zero or the word is read whole,
and we introduced the split to assert a non-zero \(h_0\). An accuracy
that hardly changes with severity would need a small \(h_0\), and our
data do not determine \(h_0\).

At the whole-word grain the choice between links and units matters.
Whole-word reading can be modeled in three ways. In §2.1's cost the
assembly penalty \(A\) is zero at that grain, so cost there does not
depend on severity; this zero produces Proposition 4 and the Japanese
result. A second option treats a whole word as one unit that can fail,
\(\log(\text{accuracy}) = -\sigma\,(H + h_0)\), so accuracy falls with
severity for any \(h_0 > 0\). We adopt a third, which layer 2 and the
released code follow: accuracy is computed from links and equals 1 when
there are none, and time is computed from units and keeps the
\(\sigma\,(H + h_0)\) slowdown. Whole-word accuracy is then immune to
severity and whole-word time is not. ``Severity does not matter on the
whole-word route'' is therefore true of the cost and of accuracy, and
false of decode time. Proposition 4 is a claim about the failure
threshold and about accuracy, not about the whole reading phenotype. The
choice among the three options is a modeling decision about whole-word
reading, and we cannot make it by computation.

At a grain of more than one unit per word, layer 2 predicts that
accuracy and speed both worsen as severity rises and as ambiguity rises,
and the prediction follows from the \((H + h_0)\) split without a fit.
Separating the two channels there needs a second parameter that enters
accuracy and time differently, and we have not tested one.

\hypertarget{the-acquisition-version}{%
\subsubsection{2.3 The acquisition
version}\label{the-acquisition-version}}

The cost function of §2.1 is the \emph{plain} model. The
\emph{acquisition} variant adds one term,
\(k_{g} = \exp(-\kappa\,\sigma\,N_{g})\), the \emph{retained share}: the
share of grain \(g\)'s assembly saving, relative to falling back on the
smallest grain, that the reader keeps. A worse reader keeps a smaller
share, and larger inventories become inaccessible faster. The motivation
is that a reader who cannot reliably encode units cannot store a large
inventory of them. We assume the exponential form. The share of unit
types the reader has acquired does not fix \(k_{g}\): two readers who
know the same share of a grain's types can keep different savings,
because the types they know differ in how often they occur and in how
much each one saves. The units a partly-acquired grain then costs are

\[n_{\text{eff}}(g) = k_g\,(L/s_g) + (1 - k_g)\,(L/s_{\text{min}}),\]

which reads as an interpolation: the reader pays the chosen grain's
units per word on the retained share and falls back to the smallest
grain's units per word on the rest. The severity term becomes
\(\sigma\,(n_{\text{eff}}(g) - 1)\) in place of \(\sigma\,A(g)\). Layer
2 splits the units the same way: for decode time and accuracy, the
retained share is charged at grain \(g\) and the rest at the smallest
grain, each part with its own grain's ambiguity. \(\kappa\) is the one
new free parameter, the rate per unit type at which the retained share
falls with severity. We run the variant at \(\kappa = 2\times 10^{-3}\).
We added the term after the plain version made a wrong prediction about
reading speed, and the repair depends on this rate (§6.5).

\hypertarget{measuring-the-orthographies}{%
\subsection{3. Measuring the
orthographies}\label{measuring-the-orthographies}}

\(H_{g}\) and \(N_{g}\) are computed from data, except at the alphabetic
whole-word grain, where they are assumed. English is phonemized from
CMUdict; eleven further orthographies from espeak-ng over frequency
lists capped at 20,000 words each. Letters and phonemes are aligned by a
many-to-many EM aligner, so a unit of the phoneme grain can hold several
letters (English \emph{igh}), and the conditional entropy of
pronunciation given spelling, \(H(P\mid G)\), where \(G\) is the written
unit and \(P\) its pronunciation, is computed over aligned chunk tokens
at the phoneme grain, over sonority-constrained syllables at the
syllable grain, and over Morfessor segments at the morpheme grain. The
segmenter is Morfessor Baseline (Creutz \& Lagus, 2002), run in its
Python implementation, Morfessor 2.0 (Virpioja et al., 2013). Shavit
(2026) reports the alignment method, five syllabification variants, and
a lexicon-size control in full. That paper calls the phoneme grain the
\emph{alignment unit} and measures writing systems, not readers; this
paper adds the assumption that a reader chooses among these units. Here
we quote the phoneme grain.

The table below keeps lexicon size roughly constant, and the deposited
twelve-language table of Shavit (2026) does not. The phoneme and
syllable rows of the deposited table use the words the aligner keeps:
113,724 CMUdict words for English and 18,355 to 19,952 for each of the
other eleven, from lists of 114,954 and 20,000 (word counts from the
deposited tables of Shavit, 2026). \(N\) is observed support, the number
of distinct unit types seen in each analyzed lexicon, and it grows with
the lexicon's size. English's row here therefore comes from the
lexicon-size control of Shavit (2026), a matched 20,000-word sample
(deposited table \texttt{lexicon\_size\_control.tsv}); on the full
lexicon English has 532 types and \(H\) = 0.9360. Unless the text names
English's full lexicon, every model output below uses the matched rows
or comes out the same on them. English's byte-pair grains in §5 (units
built from letters by repeatedly merging the most frequent adjacent
pair) were re-trained on the same sample. One input is an exception,
stated after Table 1. The figures draw the same matched rows, and the
sweep of Morfessor's \(\alpha\) in §5 uses the same sample.

\Needspace{24\baselineskip}

\textbf{Table 1. Ambiguity \(H\) and inventory \(N\) at the phoneme
grain, by orthography.}

\begin{longtable}[]{@{}lll@{}}
\toprule
language & \(H\) phoneme & \(N\) phoneme \\
\midrule
\endhead
Portuguese & 0.9851 & 218 \\
Danish & 0.9798 & 300 \\
English & 0.9254 & 331 \\
German & 0.6044 & 174 \\
Norwegian & 0.5993 & 71 \\
Dutch & 0.5471 & 151 \\
French & 0.4703 & 533 \\
Italian & 0.4318 & 182 \\
Swedish & 0.4171 & 94 \\
Spanish & 0.3233 & 97 \\
Hungarian & 0.0465 & 87 \\
Finnish & 0.0292 & 68 \\
\bottomrule
\end{longtable}

Table 1 has two serious limitations. The ambiguity measure did not meet
our criterion for predicting word-recognition times in any of the three
languages we tested (§8.1). And the table ranks Portuguese \emph{deeper
than English}, which no published ranking we found supports. One
candidate cause, untested here and in Shavit (2026), is that espeak-ng
writes European Portuguese's unstressed vowels as distinct phonemes,
although stress tells a reader which is meant. Finnish had a related,
confirmed transcription problem: one vowel, ⟨i⟩, written as two symbols
by syllable position (Shavit, 2026, §3.4). The table gives Finnish
corrected, as Shavit (2026) does (merging the pair moves Finnish \(H\)
from 0.0947 to 0.0292). Portuguese is not corrected, because Shavit
(2026) reports it as an open discrepancy. Every model result below that
compares whole languages uses this table and shares these limitations.

We compute the units per word from the measured chunk count. Each grain
row's unit size is its own mean word length over its mean chunk count,
\(s_r = L_r / \text{mean\_chunks}_r\), while \(L\) is the orthography's
mean word length in its phoneme row, so

\[n_r = L/s_r = \text{mean\_chunks}_r \cdot (L_{\text{phoneme}}/L_r),\]

the measured chunk count times a ratio of two mean word lengths. That
ratio is one, so \(n_r = \text{mean\_chunks}_r\) exactly, on 25 of the
36 language-by-grain rows: every phoneme and morpheme row, and English's
syllable row. On the other eleven syllable rows the aligner drops some
words, and the ratio departs from one by at most 0.47\% (Portuguese).
Differences between languages in \(A(g)\) therefore come from the
measured chunk count and not from mean word length.

One English input is not matched. The morpheme grain's number of units
per word, 2.17, comes from the full lexicon. Segmenting the matched
sample gives 2.35. The seven never-selected syllable grains and the
results of §6 are the same with either value. The note under Table B5
gives examples of printed values that would change.

Japanese is treated separately: kanji grains are computed from a
furigana-aligned dictionary, and the mora grain's ambiguity and
inventory are measured from UniDic. UniDic records each token's kana
spelling and its pronunciation separately. The number of units per word
is an assumption for the mora and the single kanji. For both grains we
use 3.68, the mean number of written characters in the dictionary's
kanji spellings. The readings of the same words have about 5.5 kana
units, and the spellings contain about 2.6 kanji besides any kana. With
5.5 units per word for the mora grain, Japanese readers would change
grain at severity 0.26 instead of 0.44, and under the acquisition
version their reading would fail past 0.41 instead of 0.698, still above
English's 0.193.

The whole-word grain of the twelve alphabetic writing systems is
assumed, not measured. We give the whole-word grain zero ambiguity and
40,000 word types, a round figure that we chose for an adult's reading
vocabulary. Later results depend on the assumed 40,000, and two examples
follow. The lower edge of the admissible storage range in §7 is the
threshold divided by 40,000. Hungarian's syllable grain is never
selected only while the assumed vocabulary stays below about 84,000
words (§5): with a larger vocabulary, the range reaches the storage
costs at which the grain is selected, and the number of never-selected
grains falls from seven to six.

\emph{Layer 2 on the measured grains.} These measurements show where two
exceptions of §2.2 apply: the whole-word grain, at which the coupling of
accuracy and time does not bind, and grains of fewer than two units per
word, at which the order of the two channels on logarithmic scales can
reverse. Inside the admissible band of \(\lambda\) (§7: the storage
costs at which English fails and Japanese stays affordable; at
\(\tau = 2\) the interval (5.0e-5, 3.2e-4{]}) only Japanese readers can
afford the whole-word grain. Two measured alphabetic grains have fewer
than two units, Danish's and French's morpheme grains (\(n\) = 1.9855
and 1.8112). At the adopted \(\lambda\), no reader who can still read
selects either one. Near the band's lower edge in \(\lambda\), Danish
readers use Danish's morpheme grain from severity about 0.010, and for
them the order reverses up to severity about 0.019. That narrow range is
the only place in the admissible band where the order reverses for a
selected grain of more than one unit.

\hypertarget{four-results-that-need-no-free-parameter}{%
\subsection{4. Four results that need no free
parameter}\label{four-results-that-need-no-free-parameter}}

The cost function supports several claims that are true for any
\(\lambda\), \(\sigma\) and \(\tau\), so the usual objection to a model
with many free parameters does not apply to them. The repository holds a
counterexample search for each claim and states the limits of each
search. In the released code, Propositions 1, 2, 3 and 4 are P2, P3, P6
and P7. The criterion result, which comes from a separate paper in
preparation and is discussed last, is P4 there and is not one of the
four propositions.

\textbf{Proposition 1: grain choice is monotone in severity.} A reader
with a greater deficit never moves to a \emph{smaller} grain. We first
prove a statement about assembly burden, which needs no tie convention.
The statement about grain size then follows. For any severities
\(\sigma_{1} < \sigma_{2}\) and any grains optimal at each, adding the
two optimality inequalities and canceling the severity-free parts leaves
\((\sigma_{2} - \sigma_{1})(A_{2} - A_{1}) \leq  0\), hence
\(A_{2} \leq  A_{1}\): the assembly burden of an optimal grain can never
rise with severity. The inequality is true for \emph{every} choice among
tied optimal grains, so no tie rule is needed. Grain monotonicity is
then a corollary, which needs two more things. Assembly burden must not
rise with grain size, which \(A(g) = \max(0, L/s_{g} - 1)\) guarantees.
A convention must also fix the choice at crossings, where two grains are
both optimal and \(g^{*}(\sigma)\) is a set rather than a number. We
break ties toward the coarser grain, as the counterexample search in
Appendix A.7 does. The result is independent of every measured number.

Two further consequences follow. The optimized cost
\(V(\sigma) = \min_{g} (B_{g} + \sigma\,A_{g})\), with
\(B_{g} = H_{g} + \lambda\,N_{g}\) the part severity does not touch, is
a pointwise minimum of straight lines, hence concave and piecewise
linear, and the active line's slope can only fall as severity rises. So
a grain once displaced by a lower-assembly grain can never become
optimal again, and with \(m\) distinct assembly slopes there are at most
\(m - 1\) switches across the whole severity range, each at a severity
available in closed form, \((B_{j} - B_{i})/(A_{i} - A_{j})\). As
severity rises, a reader therefore moves through the grains in one
direction, with a limited number of switches, and the severity of each
switch can be computed directly. Read as development, with severity
falling, the reader moves from larger to smaller grains, the reverse of
the developmental accounts of §6.4.

Proposition 1 is a theorem of the cost function of §2.1 only. Under the
acquisition version of §2.3, Proposition 1 becomes a condition that can
fail, and does (Appendix A.7 gives the counterexample).

\textbf{Proposition 2: dominance orders severity thresholds.}
\emph{Dominance} here has its meaning for grains (§1, §5), applied to
whole writing systems: orthography Y dominates orthography X when, at
every grain, Y is no worse than X on \(H\), \(N\) and \(A\), and better
somewhere. If X is at least as costly as Y on \(H\), \(N\) \emph{and}
\(A\) at every grain, every severity affordable in X is also affordable
in Y at the same storage cost per unit and threshold. All three
components are needed: the same statement over \((H, N)\) only is false,
because the assembly term can reverse a pair dominated on the other two.
Appendix B gives a related example from our table: ambiguity alone and
the full cost can rank Portuguese and English differently.

The hypothesis Proposition 2 needs is weaker than the one just stated,
and the weakest version connects it to §5. Matching X's grains to Y's
one for one is more than the argument uses. The argument needs only
that, for every grain of X, some mixture of Y's grains (a point in their
\emph{convex span}) is no worse on ambiguity, on inventory and on
assembly at once. No individual reader can select a mixture, but a
linear price cannot distinguish a mixture from a single grain. Under the
plain cost that condition is necessary and sufficient for Y's value
function to be at or below X's at every price pair, which is the
inequality Proposition 2 needs; the proof is a minimax exchange and is
given in Appendix A.5. Dropping the matching alone gives a strictly
weaker sufficient condition, and allowing mixtures weakens it further
(Appendix A.5 counts the language pairs that each condition certifies).

§5 distinguishes, within one orthography, a grain that is
\emph{dominated} (by a single competitor) from one that is
\emph{shadowed} (dominated only by a mixture). Proposition 2's exact
hypothesis applies that distinction between orthographies. A condition
stated only over single grains is the dominated-only version of
Proposition 2, and it requires more than the proof needs.

\textbf{Proposition 3: a grain that no pair of prices selects is either
dominated or shadowed.} (The two prices are \(\lambda\) and \(\sigma\).)
The \emph{classification} does not depend on the parameters: whether a
single grain or only a mixture dominates a given grain is decided over
all non-negative prices at once. The \emph{counts} do: one of §5's seven
never-selected grains, Hungarian's syllable grain, is neither dominated
nor shadowed. Only the admissible \(\lambda\) range excludes it, which
is a fact about the parameter domain rather than about the orthography.
§5 reports the class of each grain.

\textbf{Proposition 4: an affordable whole-word grain prevents manifest
failure.} Any grain with \(A(g) = 0\) caps \(\min_{g} C\) at
\(H + \lambda\,N\), so in an orthography with an affordable whole-word
grain reading fails at no \(\sigma\). The result describes the plain
version's cost and has no direct implication for teaching. It does not
hold in the acquisition version (§6.5) or in the version that stores
single words (Appendix C). An affordable zero-assembly grain is
necessary as well as sufficient: an orthography is immune if and only if
\(\min\) over its zero-assembly grains of \((H_{g} + \lambda\,N_{g})\)
is at most \(\tau\). The converse is true because the grain set is
finite and every grain with \(A(g) > 0\) has a cost that grows without
bound in \(\sigma\), so if every zero-assembly grain costs more than the
threshold, some severity puts every grain above it. The result depends
on the restriction to zero-assembly grains, which cannot be relaxed to
``some grain costs no more than the threshold'': a grain that is
affordable at low severity but assembles is unaffordable at high
severity, and confers no immunity. One corollary follows: whether
reading can fail in an orthography then depends on whether the
lowest-cost zero-assembly grain's own cost
\(H_{\text{word}} + \lambda\,N_{\text{word}}\) exceeds \(\tau\), so the
\emph{sublexical} ambiguity at every other grain, which studies of
orthographic depth usually measure, plays no part. (Depth as a whole
does not drop out: the whole-word grain's own ambiguity enters the
condition, and Japanese's kanji-word grain has 0.1327 bits of
ambiguity.)

\textbf{The criterion result, and its limit.} The result matters for
comparisons of dyslexia rates between countries (§6.2). A
within-population percentile criterion identifies exactly the share
\(q\) of that population, for any orthography with no tie at the cutoff
(Shavit, in preparation). Identifying the \emph{same readers} at every
cutoff at once, in two orthographies, needs the same strict order of
scores in both, with no ties, and layer 2 violates that condition.
Appendix A.8 gives the counts, of reversals and of ties. The fixed share
is therefore true in the model too wherever no tie falls at the cutoff,
but in layer 2 the selection of the same readers fails. Section 6.2 uses
only the fixed share.

\hypertarget{two-reasons-a-grain-is-never-chosen-and-only-one-comes-from-the-writing-system}{%
\subsection{5. Two reasons a grain is never chosen, and only one comes
from the writing
system}\label{two-reasons-a-grain-is-never-chosen-and-only-one-comes-from-the-writing-system}}

Some grains are never selected: no setting in the range we sweep gives
them the lowest cost. Seven syllable grains on the four-grain ladder
(phoneme, syllable, morpheme, word) are of this kind, whatever the
deficit: those of the six Germanic orthographies and Hungarian's (Figure
2, right). The count uses the storage costs that the model's own
constraints permit (the admissible band, §7), the default morpheme
splits and English's matched word sample, with the one exception that §3
names. Every count in this section uses these settings unless it names
another, and Table B6 varies them. In the plain version, no reader in
that range uses such a grain. We have not tested that prediction in
readers.

One plausible reason for the Germanic result, which a single
segmentation cannot isolate, is that Germanic morphology is
concatenative and roughly syllable-sized. Morphs then occupy the same
region of the \((N, H)\) plane at lower cost and displace the syllable
grain from the frontier. With the morpheme grain left out, every
orthography selects its syllable grain at some permitted storage cost.
On the four-grain ladder, Hungarian's syllable grain is selected, but
only at storage costs below the permitted ones.

\emph{Two kinds of never-selected grain.} Most grains of this kind are
either \emph{dominated} or \emph{shadowed}. The rest are selected only
outside the range we sweep. No reader needs a dominated grain, and a
shadowed grain is the best one only for a reader with hard limits on
storage and assembly. The difference comes from the form of the cost.
\(C\) adds its three parts with fixed prices and takes the grain with
the lowest total. \(C\) is the price form, or Lagrangian, of §2.1's
problem with limits, the primal problem. Such a cost can select only
grains that lie on the lower convex hull of the points
\(\{(N_{g}, A(g), H_{g})\}\), the lower boundary of the smallest convex
set that contains these points and every point at least as costly as one
of them on all three parts. A grain that no single grain dominates (it
is Pareto-nondominated) can still lie above that hull. For a reader
whose limits on storage and assembly equal that grain's own \(N_{g}\)
and \(A(g)\), the grain is the exact best choice, and yet no pair of
prices selects it. So a grain that no pair of prices selects is one of
two kinds:

\begin{itemize}
\tightlist
\item
  \textbf{dominated}: some grain is at least as good on \(H\), \(N\) and
  \(A\) at once, and better on at least one. No reader needs it under
  any limits, because a competitor does at least as well. Dominance
  therefore depends on the orthography and on the set of grains
  compared.
\item
  \textbf{shadowed}: not dominated by any single grain, but off the
  hull. A reader whose limits equal this grain's own \emph{would} use
  it. A cost that adds its parts with fixed prices (a linear
  scalarization) cannot express those limits. Shadowing therefore
  depends on how \(C\) adds its parts.
\end{itemize}

The name comes from the shadow prices of §2.1: a shadowed grain is one
that no pair of shadow prices makes the lowest-cost grain. Ehrgott
(2005, p.~73, Fig. 3.3) draws the same case in multicriteria
optimization: when the set of outcomes is not convex, a nondominated
point can lie where no weighted sum with positive weights selects it.
``Shadowed'' has an exact characterization. A nondominated grain is
selected by no non-negative price pair exactly when, at that grain's own
limits, the best mixture of grains is less ambiguous than the best
single grain. (The problem that permits mixtures is called the
convexified problem.) The amount by which the mixture is better is the
convexification gap, so a nondominated grain is shadowed exactly when
its gap is positive.

The gap \(\delta_{g}\) comes from a small linear program, which finds
the least ambiguous mixture that uses no more inventory and no more
assembly than grain \(g\). The gap is \(H_{g}\) minus that mixture's
ambiguity, and is zero exactly when some non-negative price pair selects
\(g\), by linear-programming duality. Duality also gives the gap a
direct meaning: it is the smallest amount by which grain \(g\) costs
more than the grain with the lowest cost, over all non-negative storage
and assembly prices (Appendix A.5). So if each entropy is off by at most
some error and the inventory sizes and assembly counts are exact, a gap
larger than twice that error keeps the grain unselected. The best
mixture never needs more than three grains, because the program has one
constraint on the sum of the weights and two on resources.

One qualification covers the counts in this section and in §7. Because
§3's depth measure has an unresolved transcription problem large enough
to invert the Portuguese/English ranking, Table 1 is a measurement
demonstration rather than a calibrated cross-linguistic scale, and every
language-level count should be read as exploratory. The structural
results do not depend on the table: what ``never selected'' can mean,
and the split into dominated and shadowed grains.

\emph{Why Danish differs.} On the four-grain ladder, the other Germanic
syllable grains are dominated by the morpheme grain, which is less
ambiguous, stores fewer units and needs fewer links. The one shadowed
grain is Danish's syllable grain (Figure 2, left). With the Danish sound
ε counted as a vowel, that grain needs fewer unit types than the
morpheme grain (Table B5), so no single grain dominates it. A mixture
does. The best mixture, mostly the morpheme grain with some of the
phoneme grain, is less ambiguous at the same storage and with no more
assembly. The gap is about a quarter of the grain's own ambiguity (Table
B6), so the verdict survives an error smaller than half the gap in every
entropy.

\emph{Verdicts on the byte-pair set.} To check how the verdicts depend
on the grains compared, we added each orthography's byte-pair grains
(§3) to its ladder. More grains are then shadowed, and the form of the
cost function, not any writing system, keeps them from being selected.
Danish's syllable grain is not one of them. One byte-pair grain is
better than it on all three parts of the cost, so on this set it is
dominated.

\emph{Size of the gaps.} The shadowed grains on the byte-pair set are
the syllable grains of Finnish and Spanish, one byte-pair grain of
English and one of Hungarian. Their gaps differ by an order of
magnitude. So a count of shadowed grains, without the gaps in Table B6,
does not show how much ambiguity the linear cost adds.

The gaps are not an effect of the solver's tolerance: the grains on the
lower convex hull return zero, and exact arithmetic gives the same gaps
(Appendix A.5). The gaps are less secure against measurement error. By
the rule above, a gap is guaranteed to survive only errors smaller than
half its size. English's ambiguity at the phoneme grain differs between
its full lexicon and the matched sample by more than half of any of
these four gaps, so other word samples could change these verdicts, and
with English's full lexicon different English grains are shadowed (Table
B6).

\emph{Changing the settings.} The storage range becomes a \emph{wide
sweep}, with storage costs far below and far above the admissible band
and the same severities. Morfessor's \(\alpha\), which controls how
finely it splits words into morphs, takes five values, and our morpheme
rows use \(\alpha = 1.0\).

\emph{The storage range.} Over the wide sweep, at \(\alpha = 1.0\), only
the six Germanic syllable grains are never selected. Hungarian makes the
difference between the two storage ranges because its syllable grain is
selected only below the admissible band. The admissible band would reach
down to such costs only if the assumed vocabulary were more than twice
§3's 40,000 words. With the default morpheme splits, none of the six
Germanic orthographies uses its syllable grain at any admissible
\(\lambda\), even when byte-pair grains join the ladder.

\emph{The morpheme splits.} The splits matter more: the never-selected
set changes with the value of \(\alpha\). Every orthography of the
matched table selects its syllable grain at one or more of the five
values, over either range of storage costs, and English, in the matched
sample, selects it at every value except \(\alpha = 1.0\). Over either
range, only one of the five values, the default, gives all six Germanic
grains.

Part of the result was specified in advance: the prediction that Danish,
Swedish and Norwegian never select their syllable grain, as English,
German and Dutch, already computed, do not. The author wrote the
prediction down before computing any row for the three new languages, in
a commit of 28 July 2026 to a private project repository, and did not
register it publicly. The prediction held over the wide sweep, with the
default morpheme splits, but not for Danish under §8.1's second way of
cutting syllables. The committed criteria are in the released code's
\path{prespecification/} folder, and the dated repository history is
available on request.

With any model that selects a representation by minimizing a weighted
sum, one can mistake a property of its cost function for a property of a
writing system. A more finely sampled set of grains can also include
more grains that a weighted sum cannot select.

\begin{figure}
\centering
\includegraphics[width=1\textwidth,height=\textheight]{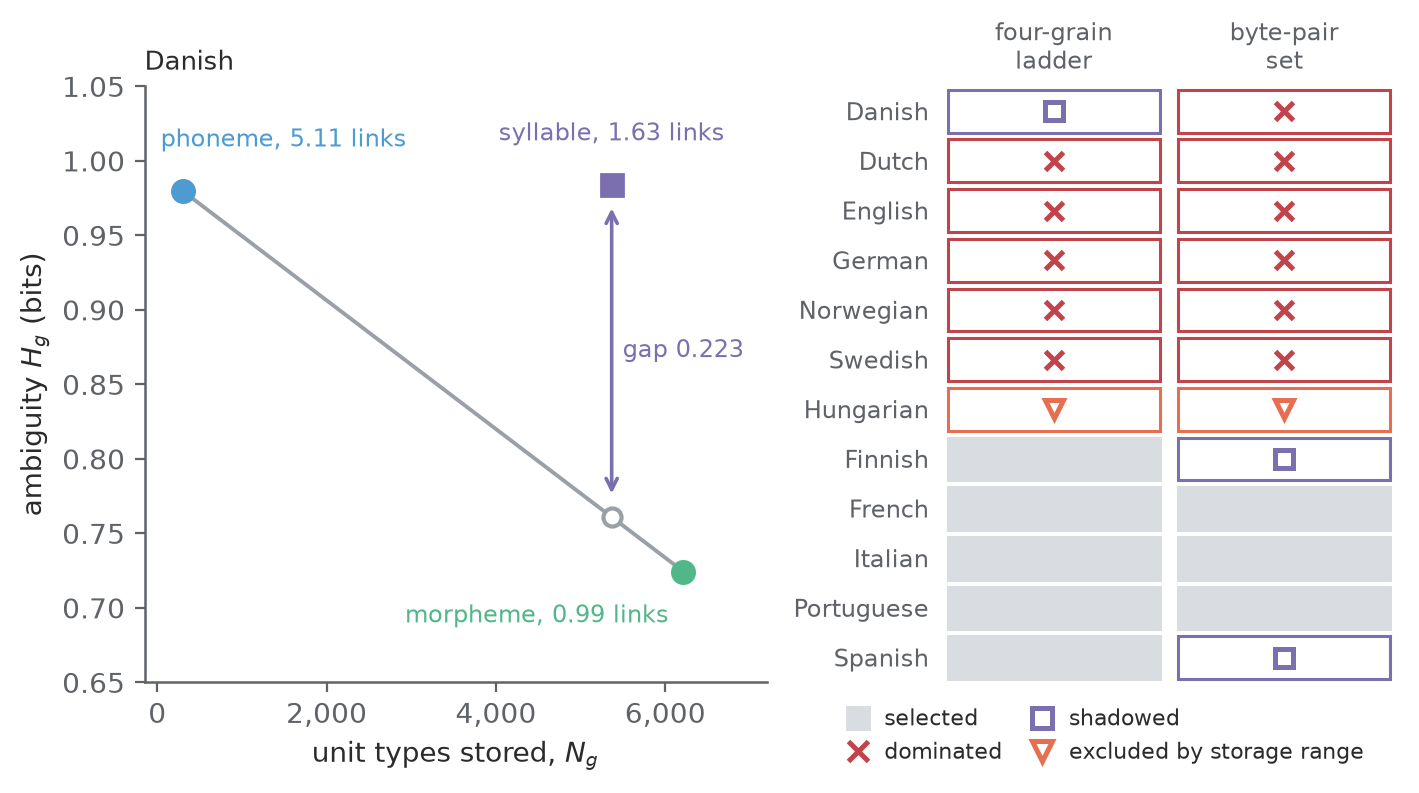}
\caption{Syllable grains that are never selected (§5). Left: Danish,
whose syllable grain is shadowed on the four-grain ladder. Each point
gives a grain's inventory and ambiguity, and the label gives its links
per word, the third part of the cost. The phoneme grain stores fewer
units than the syllable grain and is slightly less ambiguous, but it
needs 5.11 links per word against 1.63, so it does not dominate the
syllable grain. The gray line joins the mixtures of the phoneme and
morpheme grains, and the open circle is the mixture with the syllable
grain's own inventory. That mixture needs no more links per word and is
0.223 bits less ambiguous, so no pair of prices selects the syllable
grain. Danish's whole-word grain, at 40,000 types, is not drawn. Right:
the status of each language's syllable grain over the admissible storage
costs, on the four-grain ladder and on the byte-pair set. A selected
grain has the lowest cost at some admissible setting. A dominated grain
has one competitor that is no worse on all three parts of the cost and
better on at least one. A shadowed grain is dominated only by a mixture
of grains. Hungarian's grain is selected only at storage costs below the
admissible range. All statuses use the default morpheme splits
(\(\alpha = 1.0\)).}
\end{figure}

\hypertarget{predictions-the-data-contradict}{%
\subsection{6. Predictions the data
contradict}\label{predictions-the-data-contradict}}

\hypertarget{the-plain-model-predicts-no-japanese-dyslexia-at-any-severity}{%
\subsubsection{6.1 The plain model predicts no Japanese dyslexia, at any
severity}\label{the-plain-model-predicts-no-japanese-dyslexia-at-any-severity}}

The prediction follows directly from Proposition 4. Past
\(\sigma \approx  0.44\), the Japanese grain with the lowest cost
changes from the mora to the kanji word, where \(A(g) = 0\). Severity
then no longer enters the cost, and at the adopted settings Japanese
never crosses \(\tau\), at any severity or at any assembly-budget offset
we sweep (§7). (Unlike a critical severity, the switch at 0.44 does not
depend on the budget origin of §7: the budget origin adds the same term
to the cost of every grain, so the lowest-cost grain stays the same.)
Japanese dyslexia exists, and Wydell and Butterworth reported Japanese
cases themselves, calling them rare and predominantly visuospatial
rather than phonological (1999). Phonological cases exist as well:
fifteen Japanese children with dyslexia, chosen for difficulty in
reading kana, scored below controls on mora-level and phoneme-level
awareness tasks, and the authors add that the deficit is often more
evident in kanji (Seki et al., 2008, p.~188). The prediction is
therefore false. For Japanese, the plain model takes the hypothesis in
the stronger of its two wordings (§1): it rules out any reading failure
caused by phonological difficulty \(\sigma\), however large.

\begin{figure}
\centering
\includegraphics[width=1\textwidth,height=\textheight]{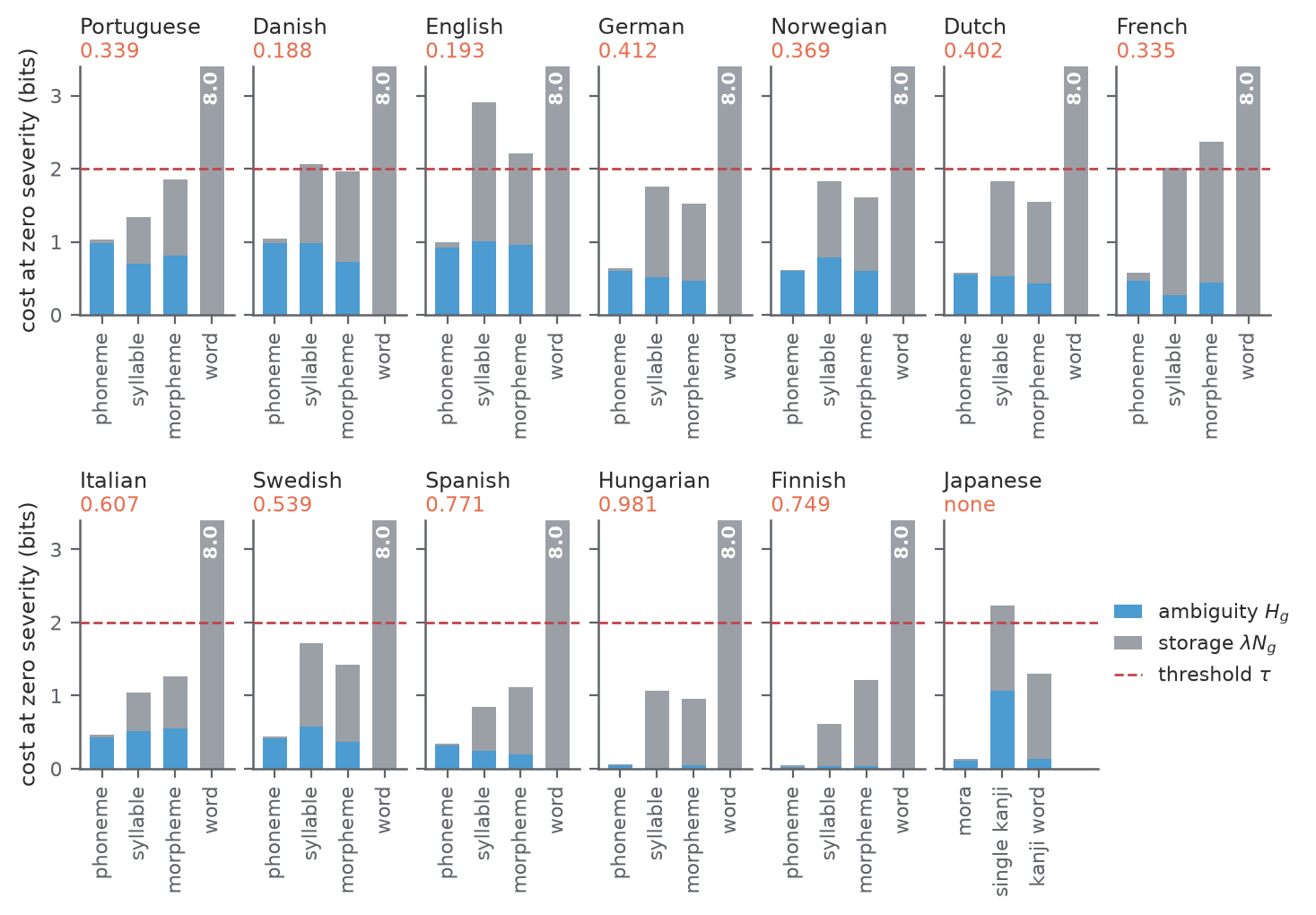}
\caption{Cost at zero severity, \(C(g, 0) = H_{g} + \lambda\,N_{g}\),
for every grain of the thirteen orthographies at
\(\lambda = 2\times 10^{-4}\). Residual entropy \(H_{g}\) (blue) is
stacked under the storage term \(\lambda\,N_{g}\) (gray), and the grains
appear in the same order in every panel. The dashed line is the
threshold \(\tau = 2\): no reader can afford a grain whose bar ends
above it. The number under each name is the severity above which reading
fails in the plain version. A deficit adds the assembly term
\(\sigma\,A(g)\) to each bar, so the figure shows a baseline and not a
comparison at matched severity. At zero severity the smallest grain
costs least in every language. English has no affordable grain above the
phoneme: its syllable grain costs 2.9 and its morpheme grain 2.2. French
has none either, because its syllable grain costs 2.009 and its morpheme
grain 2.371. Danish's one larger affordable grain, the morpheme, costs
1.967. Japanese's kanji-word grain costs 1.30 and needs no assembly, so
no severity makes Japanese reading fail. Bars that run off the axis
print their true total in white: every alphabetic whole-word grain costs
8.0. Ambiguity and inventory are measured for every grain except the
twelve alphabetic whole-word bars, which use an assumed 40,000 types and
zero ambiguity (§3).}
\end{figure}

The immunity depends on how the kanji-word grain is counted. The grain's
inventory, 5,855, counts the distinct kanji in the dictionary's 219,703
kanji spellings. The spellings themselves go uncounted. The reader
therefore stores characters and retrieves whole words with no assembly,
on the assumption that characters recombine into words at no cost.
Counting every whole spelling instead raises the grain's severity-free
cost from 1.30 (Figure 3) to 44.07 bits, far above \(\tau = 2\). The
219,703 spellings are a whole dictionary, far more than the 40,000 word
types assumed for an alphabetic lexicon. At 40,000 spellings the grain
would still cost 8.13 bits, so the grain is unaffordable under a count
of spellings at either size. Japanese then fails past severity 0.698 on
the mora route, against 0.193 for English, and Proposition 4 no longer
protects Japanese. The wrong prediction therefore depends on counting
characters, and so does the admissible range of §7: with spellings
counted, no storage cost meets both of its conditions (Appendix A.4).
The whole-word result of §4 (Proposition 4) depends on the balance
between a zero assembly penalty and \(\lambda\,N_{\text{word}}\), so if
raw type counting undercounts the cost of whole-word storage, some of
this section's Japanese result is a property of the proxy rather than of
the zero.

The plain model makes the same prediction for any orthography with an
affordable whole-word route, because the prediction follows from the
form of \(C\). The acquisition version of §2.3 does not make the
prediction: a worse reader keeps a shrinking share of the whole-word
route's saving in assembly, so that route's cost rises with severity.
The Japanese prediction is the first on which the two versions differ.
Tables 3 and 4 list the differences: four of Table 4's five rows differ
in verdict, and Proposition 2 is true in both versions.

The immunity is a singular limit: it holds only when the whole-word
route has no severity cost at all. An affordable grain with \(A(g) = 0\)
has no severity term, so its reserve, the highest severity at which that
grain stays affordable, is infinite. Give the whole-word route any
positive per-unit burden \(w_{u}\) instead of exactly zero and the
reserve becomes \((\tau - B_{\text{word}})/w_{u}\), where
\(B_{\text{word}} = H_{\text{word}} + \lambda\,N_{\text{word}}\) is the
whole-word grain's cost before severity enters. For
\(B_{\text{word}} < \tau\), the reserve is finite for every
\(w_{u} > 0\) and diverges only as \(w_{u}\) falls to zero. Immunity
therefore disappears under any positive perturbation, however small.

The rest of this section works out a variant with such a burden, which
we do not adopt. Layer 2 suggests a size for the whole-word burden
\(w_{u}\), and that size sets the severity at which the kanji-word grain
becomes unaffordable. Layer 2 already charges a per-unit cost: its
decode time is the number of units, each slowed by
\(1 + \sigma\,(H_{g} + h_0)\). Treating that slowdown as the severity
burden that layer 1 should charge at every grain gives
\(w_{u} = \beta\,(H_{g} + h_0)\), where \(\beta\) is the conversion
between layer 1's severity, which multiplies a count of links, and layer
2's, which multiplies a quantity in bits.

The variant adds no new mechanism, but we neither measure nor derive a
value for \(\beta\). We set \(\beta\) to 1 by assumption (Appendix A.6;
§7 counts it already, as a layer-2 constant), and every number below is
conditional on \(\beta = 1\).

At \(\beta = 1\) the resulting variant, which we call the \emph{pinned
variant}, gives Japanese a critical severity of 3.81 and English one of
0.166, a twenty-three-fold gap where the plain model has an infinite
one. The variant no longer predicts that Japanese dyslexia is
impossible, which the reported cases already refute. The ratio is not an
estimate about AS or any other reader: the scale has no absolute meaning
(§7), and the 3.81 also depends on the character count above. We do not
adopt the pinned variant, for three reasons. Japanese stops being
categorically different and becomes the third-safest of thirteen
orthographies, behind Finnish and Hungarian, which is a substantive
claim about reading. 8 of the sixty-six alphabetic pairs change order
relative to the plain model, so §7's analysis of stable orderings would
have to be run again. Japanese's critical severity also changes by a
factor of eight as \(\beta\) runs from 0.5 to 4, so it cannot be
reported without a value of \(\beta\), which we have not measured.
Appendix A.6 gives the derivation, the \(\beta\) sweep and the control.

\hypertarget{the-cross-national-prevalence-test-cannot-be-run-on-published-rates}{%
\subsubsection{6.2 The cross-national prevalence test cannot be run on
published
rates}\label{the-cross-national-prevalence-test-cannot-be-run-on-published-rates}}

The model was designed for a test on cross-linguistic dyslexia
prevalence: given the same distribution of severities, it predicts more
dyslexia where reading fails at lower severity, whereas Ziegler and
Goswami predict very similar incidence (§1). A prevalence test with
percentile criteria cannot discriminate between orthographies, for an
arithmetic reason: when each country identifies dyslexia as a fixed low
percentile of its own population, the identified fraction is that
percentile in every country, whatever the orthography does to the
underlying measure, provided no tie falls at the cutoff (Shavit, in
preparation). The most direct within-study cross-national comparison
with a common instrument (Lindgren, De Renzi \& Richman, 1985; see also
Stevenson et al., 1982) set a reading-only cut one standard deviation
below each country's mean (a standard score, near the 16th percentile if
scores are normal) and drew its sample from that cut. The study's figure
of 16\% poor readers in each country is the cutoff's percentile
(Lindgren et al., 1985, p.~1410), not an observed rate. Differences
appeared only once IQ-discrepancy rules were added, and the size of the
differences depended on the rule.

If we run the comparison anyway, the predicted ordering is wrong: we
predict
\(\text{English} > \text{Italian} > \text{Finnish} > \text{Spanish}\)
against observed
\(\text{Finnish} > \text{English} > \text{Italian} > \text{Spanish}\)
(Finnish: 9\% of the non-risk children in the Jyväskylä family-risk
cohort, Lyytinen et al., 2015, p.~333, not a population sample; Lindgren
et al., 1985; Jiménez et al., 2009), with Finnish two ranks out; we
entered no rate for German. The model places Finnish among the safest
orthographies and the published rates make it among the worst affected.
The predicted order is therefore wrong, but we do not count it among the
model's wrong predictions, because the published rates measure different
constructs. Dyslexia in transparent orthographies, in Lyytinen et al.'s
(2015) account, is typically a difficulty ``in fluency of decoding,
rather than simple accuracy'' (p.~331). The English and Italian rates
are Lindgren et al.'s ``Dyslexia 2'': a reading standard score below 85,
full-scale IQ of at least 85, and reading at least 15 points below that
IQ (p.~1409), which gives 7.3\% in the United States and 3.6\% in Italy
(Table 1, p.~1411). The Spanish rate, 3.2\%, is the share of 1,050
pupils identified with dyslexia by teacher report and a reading test,
with an IQ of at least 75 (Jiménez et al., 2009, p.~82). The same
study's 8.6\% adds pupils who met the same reading criterion and, by
teacher report, also had difficulties in writing. The percentile problem
affects Lindgren et al.'s reading-only cut, not their IQ-discrepancy
rates. The rates scored here have a separate problem that alone makes
the test uninformative: the Finnish rate and the two Lindgren rates
measure different constructs. The percentile argument holds only for a
fixed percentile. A common absolute criterion on one harmonized measure
would make the comparison testable in principle.

The published record does show a genuine accuracy/fluency dissociation.
In a transparent orthography, reading accuracy ``soon hits ceiling''
(Lyytinen et al., 2015, p.~333), and dyslexia typically affects the
fluency of decoding, as quoted above. The accuracy/fluency dissociation
is why the published rates measure different constructs. Layer 2 does
not predict the dissociation. §2.2 shows that layer 2's two channels are
one channel at any fixed grain of more than one unit per word, which is
every grain an alphabetic reader can afford inside the admissible band.
If readers share a grain, the layer therefore predicts no dissociation
\emph{within} an orthography. The Finnish findings show a dissociation
of exactly that kind.

The prevalence fit has a further limit. The population layer draws
severity from a lognormal distribution with parameters \(\mu\) and
\(s\), and the predicted prevalence is the share of readers whose
severity exceeds the orthography's critical severity. One common shift
and rescaling of every log critical severity, made together with the
matching change in \(\mu\) and \(s\), leaves every predicted prevalence
exactly unchanged (Appendix A.9). The fit can therefore support at most
an ordering or a standardized spacing of critical severities, never an
absolute critical severity, and never the fitted \(\mu\) or \(s\) as an
estimate of a reader population. The fit uses the four orthographies for
which we entered a published rate and which have a finite critical
severity: English, Italian, Spanish and Finnish (Japanese has no finite
critical severity, for §6.1's reason). The indeterminacy is the third
reason the population layer cannot confirm the model. The other two are
that the published rates measure different constructs and that four
languages leave only two residual degrees of freedom. Each reason is
sufficient on its own, although the three may share a cause.

\hypertarget{with-every-reader-counted-the-predicted-weight-of-phonological-skill-is-wrong-on-raw-severity}{%
\subsubsection{6.3 With every reader counted, the predicted weight of
phonological skill is wrong on raw
severity}\label{with-every-reader-counted-the-predicted-weight-of-phonological-skill-is-wrong-on-raw-severity}}

We then tested a second prediction: the skill that best predicts reading
should shift with depth. In published data, phonological skill predicts
reading better in deeper orthographies (Ziegler et al., 2010). With
every reader counted, the plain version gets the direction wrong on raw
severity only, and the acquisition version gets it wrong on every
severity scale we tried. With the readers who fail to read left out,
both versions get it right on every scale.

\emph{The published result.} Ziegler et al.~(2010) measured the
predictors of reading across five orthographies (n = 1,265 children in
Grade 2, the second year of school). They report that phonological
awareness's predictive weight grows with onset entropy, their depth
index, for three of their four outcomes (not for pseudoword accuracy).
The model's version of that result is a retrodiction, since their result
predates the model. The depth effect is itself disputed. Caravolas et
al.~(2013) followed children learning English, Spanish and Czech and
found that phoneme awareness, letter-sound knowledge and rapid naming
``did not differ in importance as predictors of variations in reading
development among the three languages'' (p.~1398). We do not score the
model against that equal-predictors result, which Table B1 marks as
contested.

\emph{The simulated readers.} The adopted population has 2,000 readers
(seed 31), with log severity of mean −1.0 and standard deviation 0.6.
The population results of this section and of Appendix B give each
reader a second severity, a retrieval severity \(\sigma_{r}\), which
stands for slow rapid naming and replaces \(\sigma\) in the
\(\sigma\,h_0\) term of both channels, so the per-link burden is
\(\sigma\,H + \sigma_{r}\,h_0\). Grain choice still uses \(\sigma\)
alone, and the two log severities are jointly normal with correlation
0.5. The model gives readers who fail an accuracy of zero. Across the
five languages, they are 5\% to 54\% of a language's sample in the plain
version and 53\% to 88\% in the acquisition version. The acquisition
version's shares are far above the published rates of dyslexia (§6.2),
so we use this population to test the sign of the slope defined next,
not to estimate how many readers fail.

\emph{The model's slope.} The model's counterpart of the weight is the
absolute correlation between a reader's severity and modeled accuracy.
We fit its least-squares slope on onset entropy across the five
languages, for both versions and four severity scales. Ziegler et
al.~report a rising slope, so each ``falls'' in Table 2 is a wrong
prediction.

\Needspace{12\baselineskip}

\textbf{Table 2. Sign of the model's slope on onset entropy, by readers
counted, version and severity scale.}

\begin{longtable}[]{@{}llllll@{}}
\toprule
readers counted & version & raw & square root & log & rank \\
\midrule
\endhead
every reader & plain & falls & rises & rises & rises \\
every reader & acquisition & falls & falls & falls & falls \\
failing readers left out & plain & rises & rises & rises & rises \\
failing readers left out & acquisition & rises & rises & rises &
rises \\
\bottomrule
\end{longtable}

The signs in Table 2 hold on seven further seeds. For readers simulated
to give a rising or a falling slope, the procedure returns the simulated
sign.

\emph{The check that matters most.} Shuffling the five entropies among
the five languages gives the sign printed in each cell of Table 2 in 57
to 63 of the 120 possible orders, about the rate expected by chance, so
the sign alone does not show that the model follows the measured order
of depth. Here the model, like Ziegler et al.'s own weights, fails the
stricter \emph{step test}, which requires a weight that rises at every
step (Appendix B).

\emph{What reverses the slope.} The slope's sign depends on how many
readers fail. With every reader counted, a population with lower typical
severity gives a rising slope: at a location of \(\mu = -2.5\), at most
11\% fail.

One explanation of the falling slope is floor truncation: accuracy
collapses toward zero in a deep orthography, the variance of the scores
shrinks near the floor, and a correlation with a truncated variable
falls even while the underlying dependence strengthens. French
illustrates floor truncation. In a plain-version draw of 4,000 readers
(seed 31), 2,198 of the French readers (55\%) fail to read, and every
French reader who can read uses the phoneme grain. Among those who can
read, the correlation between severity and accuracy has a size of 0.966,
against 0.669 over all readers (Appendix B gives the other languages).

\emph{A separate effect, within one language.} Floor truncation alone
cannot make a correlation positive. In our population layer, each reader
chooses the grain, and a change of grain can reverse the sign of the
correlation. Consider the German readers who can read at all. The
correlation between severity and log accuracy is −0.98 at a fixed grain
and +0.58 with the grain chosen. Dutch's is positive too, and signed
correlations leave every sign in Table 2 unchanged. A positive
correlation means that readers with a greater deficit read \emph{more}
accurately, which no interpretation of the model permits at a fixed
grain. The change of sign does depend on the reader population: with a
lower typical severity, fewer readers are past the switch and the
correlation stays negative.

The grain switch explains the sign without the floor. Within one grain,
a reader with a greater deficit reads less accurately. A coarser grain
leaves fewer links in a word, and at German's switch the modeled
accuracy jumps from 0.48 to 0.88 for a reader whose two severities are
equal. Readers just past the switch therefore read more accurately than
readers just before it, and the correlation over a population that spans
the switch can be positive. A simulation with a grain switch and no
floor can also give a positive correlation (Appendix A.3).

Appendix A.3 proves the general rule. If accuracy never rises with
severity, the correlation between severity and accuracy cannot be
positive, on raw accuracy or on its logarithm. In the plain version,
only a grain switch makes accuracy rise. A positive correlation there
means that a switch falls inside the swept range. For the acquisition
version, we have a computation and not a proof that nothing but a grain
switch can make accuracy rise (Appendix A.3). A correlation does not
locate the switch; the response curve does (Figure 4, left panel).

\begin{figure}
\centering
\includegraphics[width=1\textwidth,height=\textheight]{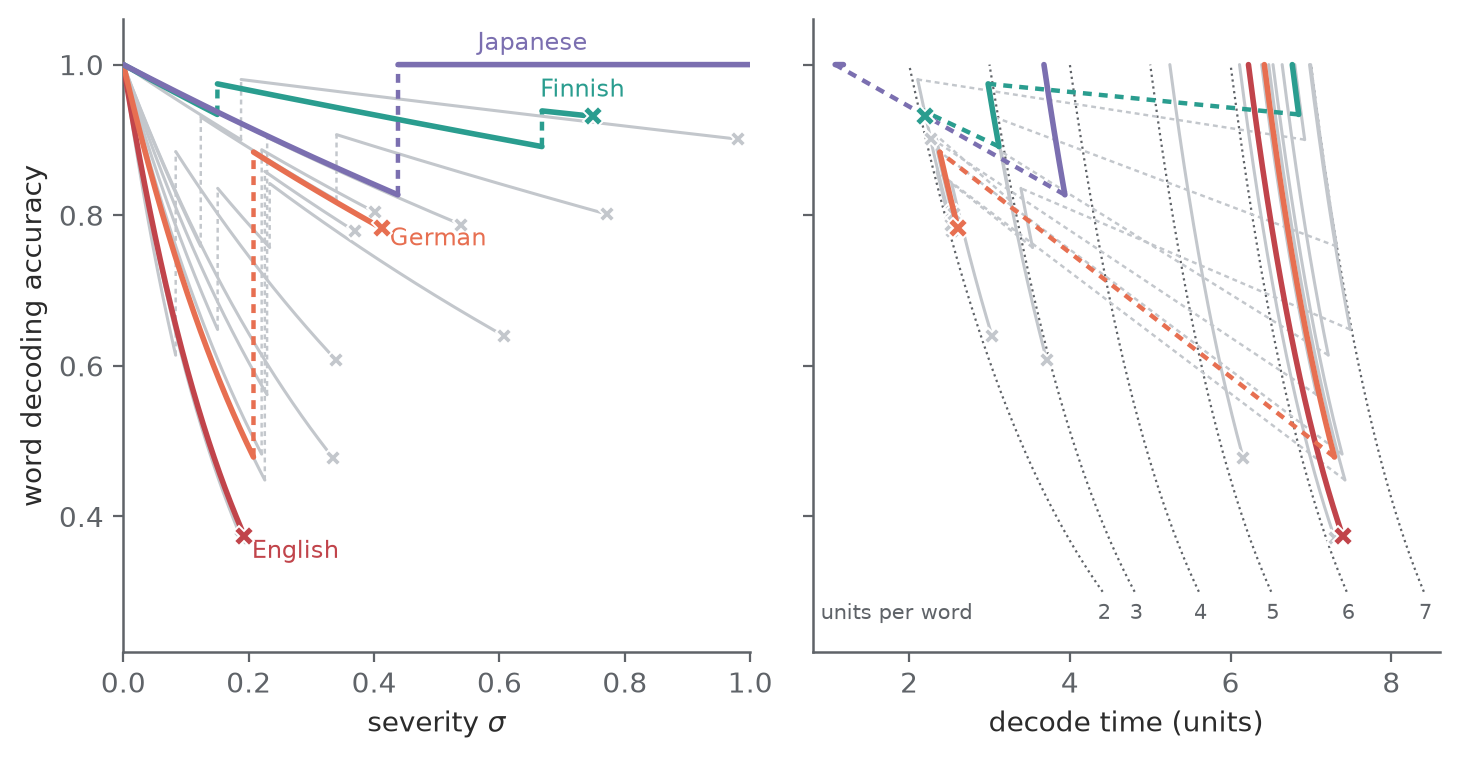}
\caption{Layer 2's two outputs, traced in severity at the adopted
parameters. The figure does not show the dissociation between accuracy
and fluency, which layer 2 does not produce (§2.2). Left: word accuracy
against severity, with the grain chosen again at every severity. Right:
the same paths, drawn as accuracy against decode time in the model's
units. Four languages are in color and the other nine are in gray. A
dashed segment is a change of grain, and a cross marks the severity
above which reading fails. The dotted curves on the right draw
\(\text{time} = n + [n/(n - 1)](-\log(\text{accuracy}))\) (§2.2) for two
to seven units per word. Within one grain of more than one unit per
word, a path follows a curve of this kind, so accuracy fixes time, and
the path leaves its curve only when the grain changes. German changes
grain at severity 0.208, Finnish at 0.150 and 0.668, and English never
before reading fails. Japanese changes to the kanji word at 0.44, where
accuracy is set to one by convention. The link-error form
\(\varepsilon = 1 - \exp(-\sigma\,(H + h_0))\) is chosen rather than
derived, and \(h_0 = 0.05\) is an assumed value that we did not fit, so
read the accuracies as contrasts between orthographies, not as predicted
scores.}
\end{figure}

\emph{Decode time at a grain switch.} The model also predicts that
decode time falls at the same switch, so that a reader with a greater
deficit can read faster. Compared between groups of readers, the
prediction already fails: readers with greater deficits are not faster
(finding 2 of §6.5). We have not tested it within one reader. In the
model, the prediction is true under a condition. A coarsening switch
that raises accuracy lowers decode time exactly when the coarser grain's
extra ambiguity costs less than the units it saves plus the accuracy it
gains (Appendix A.3).

At the adopted settings, the condition is met at every grain crossing of
the measured ladder, and decode time falls at each. Appendix A.3 gives
the settings at which the prediction no longer applies. A test within
one reader needs accuracy, time and a severity score for each reader,
across a grain boundary. Heß et al.'s trial file (§6.4) gives accuracy
and time for each child but no phonological score.

\hypertarget{the-plain-model-reverses-the-developmental-order-of-grain-sizes}{%
\subsubsection{6.4 The plain model reverses the developmental order of
grain
sizes}\label{the-plain-model-reverses-the-developmental-order-of-grain-sizes}}

The model's grain choice is monotone in severity: \(\sigma\) multiplies
the assembly penalty, so the reader who avoids assembly by using a
coarser grain is the \emph{worse} one, and the better reader can afford
the low-cost, small-inventory grain. Treated as development, with
\(\sigma\) falling as a child improves, the model predicts that the
grain gets smaller with skill.

Prominent developmental accounts, among them Frith's (1985) stage
framework and Ehri's (2005) phase model, describe the opposite: reliance
on larger orthographic and lexicalized units grows with reading
experience. Frith's third and final stage is ``orthographic,'' in which
words are analyzed into units that ``ideally coincide with morphemes''
and the strategy is ``distinguished from the alphabetic one by operating
in bigger units'' (1985, p.~306), reached only after the smaller-grained
alphabetic stage. Ehri's four-phase theory ends the same way: the last
phase is ``consolidated alphabetic, involving connections formed out of
syllabic units'' (2005, p.~140), following a pre-alphabetic phase built
on visual and contextual cues and two alphabetic phases built on
letter-sound connections. Frith and Ehri both describe the later, more
skilled phase as the one that uses larger units, the opposite of the
model's direction. We make the claim for these two accounts only. The
nearest formal account agrees with the model's direction: Vousden et
al.~(2011, p.~34) report that ``when only a small number of words are
read whole-word representations are most useful, whereas when many words
can be read graphemic representations have the highest utility.''
Vousden et al.'s variable is the number of words a reader can read, not
severity, so the agreement is one of direction, and the direction is not
peculiar to this paper's cost. Hebrew-speaking children in Grades 2 to 5
show the developmental accounts' direction when better and poorer
readers are compared (Schwartz, Frost \& Siegelman, 2026). Better
readers' naming accuracy depended less on how predictable each letter's
sound was, and more on how closely a word's pronunciation matched those
of similarly spelled words, a measure that reflects units larger than a
letter in particular. We do not compute Hebrew. At the adopted settings,
the plain version's reader moves to a smaller grain as severity falls in
all thirteen orthographies we compute, although in English, Danish and
French only at severities at which reading has already failed. The
acquisition version's reader moves in none of them (§6.5).

The developmental accounts' direction has also been measured on an
orthography we compute. Heß et al.~(2026) compared German Grades 2, 3
and 4 cross-sectionally on a lexical decision task with the same items
in every grade: the word-length slope on latency falls across grades,
from a standardized coefficient of 0.09 to 0.07 to 0.05, on
log-transformed latency with length z-standardized. The reduction
between Grades 2 and 4 is about 44\%, and every interaction of grade
with length on latency is reported at p \textless{} .001. Reanalyzing
the trial data in their OSF deposit (23,617 responses to the 75 real
words that are both in our German word list and among the 86 in the
deposit's trial file; Heß et al.~list 96; we keep incorrect responses,
which they exclude), we regressed log latency in each grade on z-scored
log childLex frequency, length and our ambiguity measure, with a cluster
bootstrap over items (400 draws, seed 20260806). We find a
Grade-4-minus-Grade-2 difference in the length slope of −0.054, 95\% CI
{[}−0.074, −0.032{]}. The whole interval lies below zero, so the length
slope falls between the two grades. With grades shuffled within items
the interval is {[}−0.014, +0.021{]}, and a fall of 0.05 added to the
shuffled data is recovered as {[}−0.062, −0.028{]}.

At the adopted settings the plain version predicts that the length slope
rises across grades. German's lowest-cost grain changes from the
morpheme to the phoneme as \(\sigma\) falls through the developing
range, and the predicted length slope about triples at the switch.

The measured fall goes against the plain version on raw latency, and
also on log latency unless time outside decoding grew faster than
decoding. Both verdicts assume that the measured coefficient follows the
model's slope, the second identification assumption below.

\begin{itemize}
\tightlist
\item
  \emph{Raw latency.} The length slope falls from 203 ms per letter in
  Grade 2 to 64 in Grade 4 (a fall of 139 ms per letter, 95\% CI 88 to
  187; from 216 to 67 on correct responses alone). Time outside decoding
  that is the same for words of every length does not enter a raw-time
  slope, so this fall goes against the plain version however that time
  changed across grades. The fall is also larger than a general gain in
  speed allows, in which one factor scales every part of a child's
  latency between grades. The length slope fell to 0.32 of its Grade 2
  value but the latency of the shortest words only to 0.71, and a
  general gain in speed would make those two shares equal (their ratio
  is 0.45, 95\% CI 0.23 to 0.62).
\item
  \emph{Log latency.} The model's slope is a derivative of raw decoding
  time, and the measured coefficients are on log latency. Under both
  versions, modeled decode time is proportional to item length at every
  grain and severity. Decode time alone would therefore give both
  versions the same log-scale length slope in every grade, and the
  measured fall, whose interval excludes zero, would contradict both.
  Latency also contains time outside decoding, such as the decision and
  the key press, which we treat as positive and the same for words of
  every length. With that time added, the log-scale slope rises with the
  ratio of decode time per letter to the time outside decoding. With the
  outside time constant across grades, the log scale keeps the raw-time
  direction, and the measured fall favors the acquisition version. The
  plain version remains consistent with log latency only if the outside
  time grew proportionally faster than decode time between Grades 2 and
  4. The raw latencies rule out that explanation.
\end{itemize}

The predicted rise depends on the grain switch. The slope is
\((1/s_{g})(1 + \sigma(H + h_0))\), with \(s_{g}\) the grain's mean unit
size. As a reader improves, the factor \(1 + \sigma\,(H + h_0)\) falls
while the finer grain raises \(1/s_{g}\). The two effects have opposite
signs, and Proposition 1 (§4) fixes only the grain's direction. A sweep
of settings (Appendix A.3) gives 191 language-by-setting cases in which
a reader can read at both ends of a developmental window, from severity
0.35 down to 0.05. The slope rises in all 77 with a grain switch inside
the window, and in none of the 114 without one. German at our adopted
setting has a switch, so the plain version predicts a rise there. At
other settings the predicted direction depends on whether the window
contains a switch.

Without a grain switch, the slope's fall as severity falls is a theorem
(Appendix A.3). With a switch, an exact condition on the two grains
gives the direction at the switch: a developmental switch to a finer
grain raises the length slope unless the coarser grain is so much more
ambiguous per unit of its own size that its severity coefficient
overtakes the finer grain's. Appendix A.3 gives the exact condition, the
two grain pairs that fail it, and why the 77-of-77 split above is a
result of the swept windows, not a theorem of the cost function.

The plain version's wrong direction rests on three identification
assumptions, each plausible and none established here.

\begin{itemize}
\tightlist
\item
  \emph{Development as falling severity.} Treating development as
  falling \(\sigma\) is an auxiliary assumption. \(\sigma\) was
  introduced as a reader-side phonological deficit, while a child
  between Grades 2 and 4 also gains lexical inventory, automaticity and
  exposure. The prediction is the model's only if development is
  \emph{primarily} a fall in \(\sigma\) with the orthographic statistics
  kept fixed, and the acquisition version of §2.3 exists because
  inventory may not stay fixed.
\item
  \emph{The coefficient as the model's slope.} The word-length
  coefficient in a lexical decision task is a proxy for the model's
  units-per-word term, not a measurement of \(1/s_{g}\): visual
  encoding, lexical access and response processes all load on it.
\item
  \emph{Children on both sides of the switch.} The slope rises only if
  the children pass severity 0.208 between the grades. If all of them
  stay below 0.208, the plain version also predicts a fall, of at most
  12\%, against the acquisition version's 14\%. The measured fall is far
  larger than either (Table 3).
\end{itemize}

If any of the three assumptions fails, the comparison is not a test of
the model.

Layer 2 makes a second, paired prediction that this dataset cannot
resolve. Differentiating \(\text{time} = n(1 + \sigma(H + h_0))\) with
\(n = L/s_{g}\) gives a length slope \((1/s_{g})(1 + \sigma(H+h_0))\)
and an ambiguity slope \((L/s_{g})\,\sigma\); at a fixed grain both
carry the same \(n\) and fall together as severity falls, but a change
of grain can move them in opposite directions. On German at the adopted
setting, a reader improving from severity 0.35 to 0.10 moves from the
morpheme to the phoneme grain, the length slope rises from 0.34 to 0.92,
and the ambiguity slope falls from 0.75 to 0.64. Across 400 bootstrap
samples of items, the mean change in the ambiguity slope on log latency
from Grade 2 to Grade 4 is +0.009, 95\% CI {[}−0.029, +0.037{]}. Because
the interval contains zero, the data leave the direction of the change
open. With grades shuffled within items, a fall of 0.05 added to the
shuffled data is recovered as {[}−0.088, −0.021{]}. The model's fall of
0.11 is in raw time units per bit of ambiguity, so it cannot be read
against a log-scale change. Heß et al.~reach the same verdict with their
own regularity index. At 75 items we cannot tell the direction of a
change smaller than about 0.03 in log latency. The point estimate moves
the wrong way, and we do not read it as a second refutation.

The acquisition version changes the first of the two predictions: large
inventories are harder to reach for a worse reader, so the grain stays
fixed, and the predicted slope then falls in the measured direction. On
log latency alone, that agreement is not yet empirical evidence for the
acquisition version, because the model's slope is in raw time. The fall
in raw latency above agrees with the acquisition version in direction,
and §6.5 compares the two versions.

\hypertarget{we-present-two-models-because-we-cannot-choose-between-them-on-this-evidence}{%
\subsubsection{6.5 We present two models, because we cannot choose
between them on this
evidence}\label{we-present-two-models-because-we-cannot-choose-between-them-on-this-evidence}}

Where the two versions differ, the acquisition version matches more of
the scored findings. We derive the bound on the storage cost from the
plain version (§7), and we have no common measure on which to weigh the
better match to the findings against that bound.

We added the acquisition term (§2.3) after the plain version predicted
that a reader with a greater deficit can read faster, so the acquisition
version's success on that finding is not an independent test. The
success also depends on the rate we chose, \(\kappa = 2\times 10^{-3}\).
In a sweep of \(\kappa\) from 2e-4 to 0.2 (\path{data/kappa_sweep.txt}),
the term is too weak at 1e-3 and below to remove the prediction of
faster reading.

At the adopted settings the acquisition version is a model with no grain
choice: its reader takes the smallest grain at every severity in all
thirteen orthographies (Appendix A.7 gives the exact test). The
version's cost is then the plain cost of the smallest grain, and reading
fails once severity exceeds \((\tau - B)/(n - 1)\), with \(B\) that
grain's cost at zero severity and \(n\) its units per word. At the
adopted acquisition rate, the reader leaves the smallest grain only at
storage costs below about 1.7e-4. At higher storage costs the reader
leaves it only at lower acquisition rates. The scorecard, our list of
published findings (Table B1), has an acquisition column at
\(\lambda = 2\times 10^{-5}\), below the admissible band, and there the
reader leaves the smallest grain in all twelve alphabetic orthographies.

\Needspace{12\baselineskip}

\textbf{Table 3. The two versions compared.}

\begin{longtable}[]{@{}
  >{\raggedright\arraybackslash}p{(\columnwidth - 4\tabcolsep) * \real{0.33}}
  >{\raggedright\arraybackslash}p{(\columnwidth - 4\tabcolsep) * \real{0.33}}
  >{\raggedright\arraybackslash}p{(\columnwidth - 4\tabcolsep) * \real{0.33}}@{}}
\toprule
& plain & acquisition \\
\midrule
\endhead
published findings on which the two versions' verdicts differ (3, not
independent tests; listed below the table) & right on \textbf{0} & right
on \textbf{3} \\
developmental length slope (§6.4) & predicts that it \textbf{rises}; the
measured slope falls & predicts that it \textbf{falls}, by at most 14\%;
the measured slope falls by 68\% \\
decode time monotone in severity & no & yes at the adopted settings,
where the grain never changes; not at every setting (A.7) \\
identification of \(\lambda\) & bounded on both sides by two
affordability conditions & that argument weakens \\
Japanese never crossing threshold (§6.1) & wrong & repaired \\
\bottomrule
\end{longtable}

Note to Table 3. The predicted length slopes are in raw time, for a
German reader at the adopted settings, and the measured slope is that of
raw latency. Both comparisons assume that the measured coefficient
follows the model's slope (§6.4). The 14\% is for a reader whose
phonological and rapid-naming severities are equal.

\textbf{The three published findings on which the versions' verdicts
differ.} The acquisition version is right on all three and the plain
version on none. The plain version's Finnish readers with a greater
deficit read faster (Table B2).

\begin{enumerate}
\def\labelenumi{\arabic{enumi}.}
\tightlist
\item
  The effect of word length on word-recognition time in lexical decision
  shrinks from Grade 2 to Grade 4 (Heß et al., 2026; §6.4 gives the
  condition).
\item
  A reader with a greater deficit does not read faster (Lyytinen et al.,
  2015, p.~331, describe dyslexia in transparent orthographies as
  difficulty ``in fluency of decoding'').
\item
  ``Predominantly, phonological awareness predicts reading accuracy and
  rapid naming predicts reading fluency'' (Lyytinen et al., 2015,
  p.~333).
\end{enumerate}

A fourth finding contradicts the third: in Finnish, phonological
awareness outweighs rapid naming for reading speed (Ziegler et al.,
2010, Table 2). Both versions are wrong on it. On the third finding, the
scorecard tests only the half about fluency. The acquisition version
matches the half about accuracy only because readers who fail are scored
at accuracy zero: among its simulated Finnish readers who can read, the
severity that stands for rapid naming predicts accuracy better than the
severity that stands for phonological awareness does.

On the scorecard's other scored published findings the two versions get
the same verdict. Both reproduce four: one that the scorecard uses to
compare the versions and three that it keeps as checks. Neither
reproduces the remaining six. Table B1 lists every finding
(\path{data/evidence_scorecard.txt}).

\emph{Reporting only the acquisition version.} The advantages of the
acquisition version are behavioral facts about reading time and its
predictors. The plain version has a storage cost bounded by an argument
and not estimated from reading times, though the bound's upper edge
depends on the Japanese immunity of §6.1, which in turn depends on the
character count (§7). The acquisition term makes access to a large
inventory depend on the reader's severity, whereas the argument that
bounds the storage cost assumes that access does not. With the
acquisition version we therefore match more of the findings but give up
that argument, and with the plain version we keep the argument but match
fewer findings.

\emph{Reporting only the plain version.} All three published findings on
which the two versions' verdicts differ fit the acquisition version, and
none fits the plain version. The developmental slope of §6.4 fits only
under a condition. We therefore cannot present the plain version as the
main account and the acquisition version as a variant.

\emph{What the findings support.} At the adopted settings the
acquisition version's reader never changes grain, and a reader fixed at
the smallest grain reproduces every finding that favors that version.
For such a reader too, reading time rises with severity, the length
slope falls as severity falls, and Japanese reading fails through the
mora grain past severity 0.698. We therefore read these verdicts as
support for a reader fixed at the smallest grain, not for a reader who
changes grain. The verdicts do not test the acquisition term itself. The
verdicts on reading time and the length slope are for the adopted
storage cost, \(\lambda = 2\times 10^{-4}\), and population location,
\(\mu = -1.0\) (Table B1).

We therefore report both versions, and Table 4 marks five earlier
results with the versions they are true under.

\Needspace{12\baselineskip}

\textbf{Table 4. Five earlier results under the two versions.}

\begin{longtable}[]{@{}
  >{\raggedright\arraybackslash}p{(\columnwidth - 4\tabcolsep) * \real{0.33}}
  >{\raggedright\arraybackslash}p{(\columnwidth - 4\tabcolsep) * \real{0.33}}
  >{\raggedright\arraybackslash}p{(\columnwidth - 4\tabcolsep) * \real{0.33}}@{}}
\toprule
result & plain & acquisition \\
\midrule
\endhead
\textbf{Proposition 1} grain choice monotone in severity & ✓ (a theorem)
& \textbf{conditional} --- true on all thirteen measured orthographies
at the adopted settings, trivially, because there the chosen grain never
changes with severity (A.7); false in general \\
\textbf{Proposition 2} dominance orders severity & ✓ & ✓ (note below) \\
\textbf{Proposition 3} which syllable grains are never selected & 7
languages & \textbf{8} languages: French joins (note below) \\
\textbf{Proposition 4} an affordable whole-word grain prevents manifest
failure & Japanese is immune, under the character count of §6.1 &
\textbf{no language is immune} \\
the severity ordering itself & --- & \textbf{17 of 66 pairs reverse} \\
\bottomrule
\end{longtable}

Notes to Table 4. \emph{The last row} counts the pairs of alphabetic
orthographies that the two versions order oppositely at the adopted
settings. \emph{Proposition 2} is true in both versions, over the same
three components grain by grain, as an implication rather than a count.
Under acquisition the grain-by-grain comparison is still enough, because
it also orders the fallback numbers of units per word. The exact
condition is a two-component mixture test, one severity at a time (A.5).
\emph{Proposition 3's} counts run over the admissible storage costs. The
count of 8 is for the adopted acquisition rate, and it varies from 6 to
11 across three orders of magnitude of that rate. At the adopted storage
cost alone, the acquisition reader never leaves the smallest grain
(Appendix A.7).

\emph{Why Proposition 1 can fail under acquisition.} Proposition 1
concerns the cost function's \emph{shape}, a monotonicity, and not the
values its terms take, so it might seem safe in both versions. It is
safe only in the plain one. There the only severity-carrying term is
assembly, which falls as the grain grows, so a worse reader can only
move coarser and Proposition 1 is a theorem with no numbers in it. Under
acquisition the severity term is \(\sigma\,(n_{\text{eff}} - 1)\). The
units a partly-acquired grain actually costs, \(n_{\text{eff}}\),
\emph{rise} with severity, and can rise fastest at a large inventory,
because that is the inventory a worse reader loses first. The two
effects have opposite signs, so Proposition 1 becomes an inequality
between them rather than a shape property.

\emph{How often it fails in a search.} Over 4,000 randomly drawn
synthetic orthographies at acquisition rates spanning three orders of
magnitude, a worse reader moves to a \emph{smaller} grain in 83 of them
(2.1\%). Appendix A.7 describes the search and its widest case.

\emph{The measured orthographies cannot test it.} At the adopted
settings the thirteen measured orthographies show no reversal, but the
agreement is not evidence for Proposition 1. Rerunning the same search
under a model deliberately built to violate Proposition 1, in which a
worse reader acquires \emph{more} of a large inventory, still produces
no violation on any of the thirteen. At those settings the acquisition
version's reader never leaves the smallest grain, and the inverted
model's reader moves only to coarser grains. Table 4 therefore marks the
proposition as conditional on the orthography under acquisition: true on
all thirteen at the adopted settings, and false as a general claim.
Appendix A.7 gives the counterexample and both controls.

Appendix A.7 also gives a condition on the cost that keeps Proposition 1
true in other extensions of the model.

Table 4's entries for Propositions 3 and 4 are counts and cases, which
can change when the cost function changes. We re-derived all three
acquisition-branch numbers in Table 4 from the cost functions rather
than from the script that first produced them, and all three reproduce
exactly. The eight languages of Proposition 3 and the seventeen
reversing pairs are counts. The absence of an immune language is a
theorem. With a positive acquisition rate and positive inventories,
every grain's retained share \(k_{g}\) goes to zero as severity grows,
so every grain's effective number of units per word rises to that of the
finest grain (the one with the most units per word), and if that grain
has more than one unit no cost stays bounded. An orthography whose
finest grain has more than one unit per word therefore cannot be immune
under acquisition. In every such orthography the lowest cost over all
grains also rises strictly with severity, so under acquisition grain
choice can reverse but affordability cannot: once reading fails at some
severity, it fails at every greater severity (Appendix A.7).

\hypertarget{sensitivity-to-the-free-parameters}{%
\subsection{7. Sensitivity to the free
parameters}\label{sensitivity-to-the-free-parameters}}

For these measured inputs, the order in which two orthographies fail can
be trusted for some pairs, but no value on the severity scale can. Of
the 66 pairs of alphabetic orthographies, 35 pass three tests of their
order (Table B4). The pairs drawn in green in Figure 5 (right) also pass
the harder tests below, and they are the safest to rely on when the
settings change. In every green pair with English, English reading fails
at the lower severity.

The plain model has ten free parameters. Eight are \(\lambda\),
\(\tau\), \(h_0\), the reader population's location \(\mu\) and spread
\(s\), the ambiguity mode, Morfessor's \(\alpha\), and the grain set
itself. The other two are set by assumption, and we count them too: the
conversion \(\beta\) between the two layers' severities, left at 1
(§2.2, Appendix A.6), and the correlation of 0.5 between each reader's
two log severities in the populations of §6.3 and Appendix B. The
acquisition version adds an eleventh, \(\kappa\). The count leaves out
one assumed input of the measured tables, the 40,000-word vocabulary of
the alphabetic whole-word grain (§3), which sets the lower edge of the
admissible storage range. The pinned-\(\beta\) variant of §6.1 adds no
parameter, because it uses the same \(\beta\) in layer 1 as well. Two of
the parameters, \(\tau\) and \(\lambda\), matter enough to quantify
here.

\emph{The storage cost.} \(\lambda\) is not independently identified.
The contrast between English, where reading fails, and Japanese, where
in the plain version it never does, sets its range. The contrast is
therefore an input here and not a prediction of the model. The lower
edge of the admissible band requires English to fail at some severity.
The upper edge requires Japanese whole-word reading to stay affordable
at every severity, which is Proposition 4's immunity. The adopted value
is about halfway from the lower edge to the upper edge (Figure 5, left).

The band's upper edge depends on two choices. The first is the count of
kanji. With only the characters of the official list for general use,
and no residual ambiguity, the band would be about three times as wide.
The second is the requirement of immunity. The band's edges encode the
plain version's own prediction for Japanese, not the dissociation in AS,
the single bilingual reader of §1. The dissociation requires less: both
languages are affordable at zero severity, and English alone fails at
one common positive severity. The dissociation alone allows storage
costs per unit up to about ten times the upper edge.

\renewcommand{\topfraction}{0.85}\renewcommand{\textfraction}{0.1}\renewcommand{\floatpagefraction}{0.8}

\begin{figure}
\centering
\includegraphics[width=1\textwidth,height=\textheight]{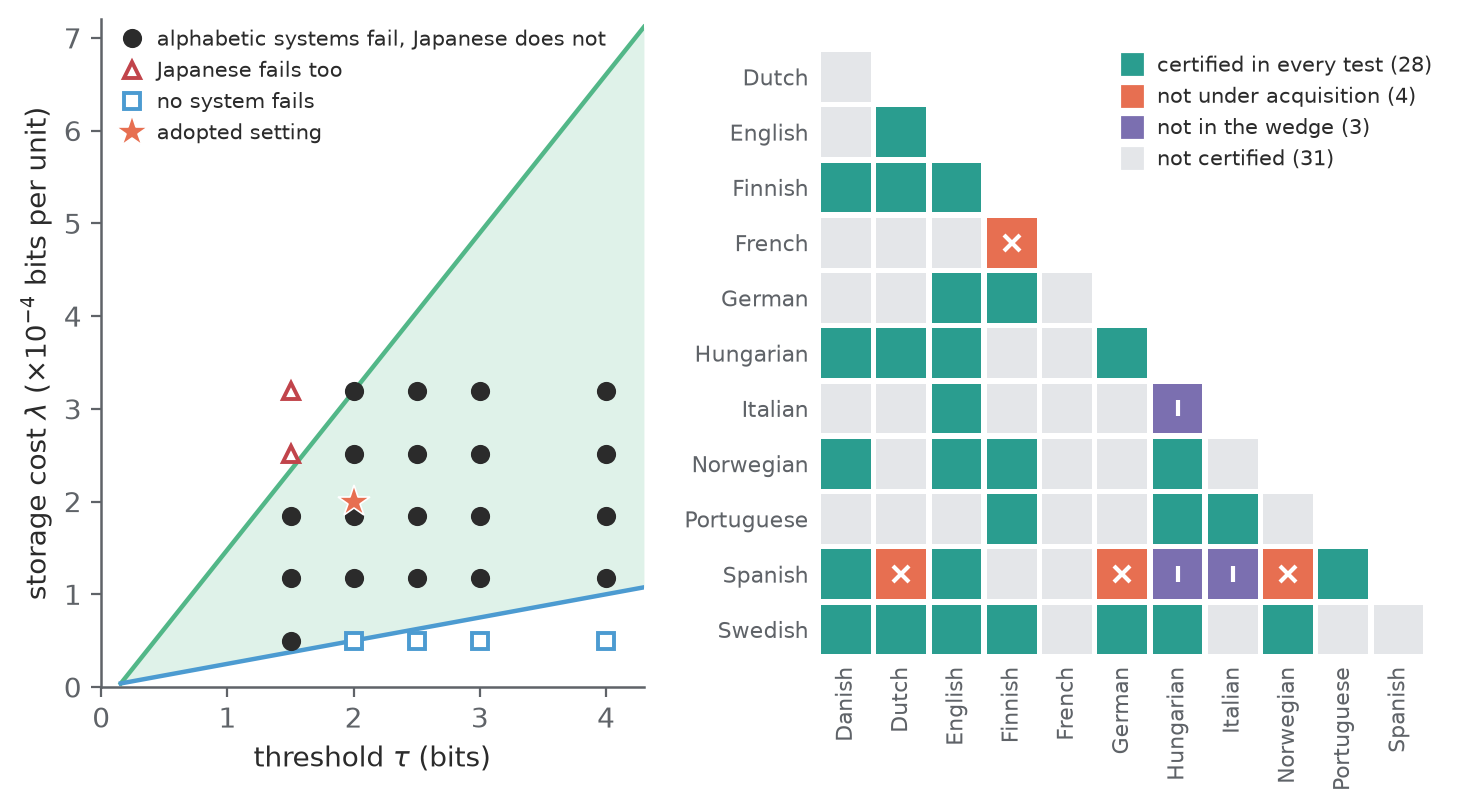}
\caption{The permitted settings and the certified orderings (§7). Left:
the storage cost per unit \(\lambda\) against the threshold \(\tau\).
The shaded wedge holds the settings at which every alphabetic system can
fail and Japanese, in the plain version, cannot (Appendix A.4). Above
the upper edge no reader can afford Japanese's kanji-word grain. At or
below the lower edge every reader can afford a vocabulary of 40,000
whole words. The two edges meet at a low threshold. The 25 points are
the grid of Appendix B: Japanese also fails at two of them, and no
system fails at four. Right: the 66 pairs of alphabetic systems in four
separate classes. A certified pair keeps its order of critical severity
in all three tests. Green pairs keep their order in every test of the
settings (28). Orange pairs, marked with a cross, keep it in both
regions but reverse under the acquisition version when the threshold
moves (4). Purple pairs, marked with a bar, keep it over the part of the
grid's rectangle inside the wedge but not over the whole wedge within
the grid's thresholds (3). Gray pairs are the rest (31). Table B4 lists
the pairs, and the number under each name in Figure 3 shows which system
of a pair fails first in the plain version.}
\end{figure}

\(\tau\) has no absolute scale. Taken as the Lagrangian of a constrained
problem, \(C\) is fixed only up to a budget origin, the zero point from
which costs are counted, which is never specified. The origin is
constant across grains, though not across values of \(\lambda\) and
\(\sigma\). The origin therefore changes the \emph{value} of the cost
but not which grain costs least, and \(\min_{g} C > \tau\) compares a
value. Every critical-severity number, every absolute predicted
prevalence and every fitted population parameter therefore depends on
that origin and on the threshold \(\tau\), which is not calibrated. A
threshold measured outside the model would not fix these numbers on its
own. The budget origin can also shift with severity. The
\emph{assembly-budget offset} that we sweep (Table B3) subtracts
\(\sigma\) times a constant from every grain's cost and leaves \(\tau\)
fixed, so no single threshold absorbs it. When the constant is positive,
the whole-word grain becomes affordable again at high severity. Failure,
where it occurs, is then a bounded range of severity, and the critical
severity is the lower end of that range.

One remedy is to report orderings rather than values: which of two
orthographies fails at the lower severity.

\emph{The permitted region.} We test the orderings over the region of
settings that the model permits, which is not a rectangle. Proposition
4, §4's result that an affordable whole-word grain prevents failure,
limits the storage cost from below and from above. Both limits rise with
the threshold, so the permitted region is a \textbf{wedge} in the plane
of threshold and storage cost (Figure 5, left). The two limits are
compatible except at thresholds far below the adopted one. Appendix A.4
gives the derivation, the predicted cells and the control.

\emph{The three tests.} The certified pairs keep their order in three
tests: throughout one part of the permitted region, when the
assembly-budget offset moves, and in the acquisition version at the
adopted settings. Fewer pairs pass the harder tests, which cover the
whole permitted region for thresholds from 1.5 to 4.0, with the
threshold also moved in the acquisition version. Appendix B describes
the weaker tests, and Table B7 gives the counts. All the counts use the
full lexicon's units per word for English's morpheme grain (§3; note
under Table B5).

\emph{The certificate.} With an exact certificate we test each pair over
a whole region of settings at once, so no reversal can hide between
sampled points (notes to Table B4). The region of the first test is the
part of a \((\tau, \lambda)\) rectangle, the \emph{box} (the same
thresholds and the admissible band at \(\tau = 2\)), that lies inside
the wedge.

\emph{What the count leaves out.} The count of 35 is conditional on the
adopted \(\kappa\), because the §6.5 sweep did not recompute it. The
certificate takes the measured inputs as exact, so errors in them could
reverse some pairs. We took each pair's worst case, one orthography's
ambiguities too high and the other's too low. English's phoneme-grain
ambiguity differs slightly between word lists (§5), and errors of up to
that size in the alphabetic ambiguities alone could reverse only
Finnish/French. With such errors about ten times as large, only about
two thirds of the orders are guaranteed, and some of the lost orders are
green pairs (Table B7). English's syllable-grain ambiguity differs by
about that larger amount, but with every English row from the full
lexicon all the orders hold. The certificate keeps the ambiguity mode,
\(h_0\), the grain set and Morfessor's \(\alpha\) fixed, and §§5, 6.4
and 8 vary some of them separately.

The orderings we treat as settled, for these measured inputs, are the
certified ones of Table B4. A claim about the whole wedge, or about both
versions at other thresholds, needs the smaller sets marked there. A
claim may instead be restated over \(H\) and \(N\), which are measured
and have no budget origin. The orders in §6.2 and §8.1 include other
pairs.

\hypertarget{discussion}{%
\subsection{8. Discussion}\label{discussion}}

For two decades, grain size theory has described a trade-off between
storage and ambiguity. Vousden et al.~(2011) expressed that trade-off
for English as a description length. Yang et al.~(2020) chose language
units by balancing storage against processing. Virpioja et al.~(2018)
used a similar balance in the Morfessor segmenter and tested its units
against Finnish word recognition. Harm and Seidenberg (1999) found that
phonologically impaired networks learned more word-specific
representations, a network result in the same direction as Proposition 1
and as Appendix C's rule that a reader with a greater deficit stores
more words. Ijuin and Wydell (2018) found that an impaired network for
Japanese read the coarser kanji more accurately than kana, although
among kanji its accuracy fell as characters gained morae. Smith et
al.~(2021) found that networks trained on a shallow alphabet showed more
phoneme-level structure in their phonological representations during
reading than networks trained on a deep one. All three networks learn
their representations from training rather than choosing a grain by a
stated cost. We price assembly by a reader's deficit, add a threshold,
and write the whole as a cost that a reader minimizes. The cost turns
verbal claims, such as §1's point about English whole-word storage, into
predictions with a stated direction. Published findings support some of
these predictions and contradict others.

Under the plain cost, a reader with a greater deficit never moves to a
grain with smaller units (fewer letters per unit; proved). If writing
system X is at least as costly as Y on all three parts of the cost at
every grain, every reader who can afford X can afford Y; comparing two
parts is not enough (proved). Given our measured tables and morpheme
segmentation, six Germanic orthographies never use their syllable grain,
and over the admissible storage costs at \(\tau = 2\) neither does
Hungarian (measured). Of the six Germanic grains, for five the result
does not depend on the cost being a weighted sum (measured). For Danish
the result does depend on the weighted sum: Danish's syllable grain is
shadowed, not dominated, so a reader with a fixed cap on storage and
assembly would use it (§5). On the denser byte-pair set, 4 of the 17
never-selected grains are shadowed (measured). A model that minimizes a
weighted sum can miss representations that some readers would use.

At least four of the plain model's predictions are wrong (Table B1 lists
further misses), and another, the one on cross-national prevalence that
the model was designed for, cannot be tested on published rates (§6.2).
First, the plain model predicts no dyslexia in an orthography with an
affordable whole-word route, which is false of Japanese (§6.1). The
acquisition version, in which a reader with a greater deficit gains less
from larger units, repairs the error: it predicts dyslexia in Japanese,
because at the adopted settings its reader never leaves the smallest
grain (§6.5). Second, on reading accuracy at the adopted settings, the
slope of the phonological weight on Ziegler et al.'s depth index has the
wrong sign on all four severity scales in the acquisition version and on
raw severity in the plain version (§6.3). Both wrong signs need the
readers who fail to read, scored at accuracy zero; with them left out,
both versions give the sign Ziegler et al.~report. The sign is weak
evidence either way: shuffling the five entropies among the languages
gives the model's sign in about half of the orders (§6.3). Third, if
severity falls as skill grows, the plain model predicts that readers
move to smaller units as their skill grows, the reverse of the
developmental order Frith (1985) and Ehri (2005) describe (§6.4).
Fourth, the plain model predicts that a greater deficit can speed
reading (§6.3).

Because the model is explicit, the source of its Japanese error can be
identified. The granularity-and-transparency hypothesis predicts no high
incidence of phonological dyslexia in Japanese. The plain model predicts
none at any severity, a claim that follows only while the stored kanji
units are counted as characters. Counted as whole spellings, Japanese
reading fails too, at a higher severity than English.

The bilingual reader we began with, AS, was severely dyslexic in English
and read Japanese well. Under the character count, the plain model
reproduces that split but predicts too much: no deficit of his could
ever make Japanese reading fail. Under the spelling count, the model
reproduces the split only through the mora grain. No kanji route is then
affordable to any reader, yet AS read kanji at the level of Japanese
undergraduates (§1), and no storage cost per unit meets both conditions
that bound it (Appendix A.4). At the adopted settings the acquisition
version gives no kanji route under either count: its reader never leaves
the mora grain, so it does not explain how AS read kanji.

\hypertarget{limitations}{%
\subsubsection{8.1 Limitations}\label{limitations}}

\begin{itemize}
\tightlist
\item
  \textbf{No reader-level empirical test.} The results concern
  orthographies; the model's central claim concerns readers. Our one
  item-level test of the model in adult readers, word-length effects
  over 31,513 items of the English Lexicon Project, has the predicted
  shape on the primary analysis of its response times (a regression on
  word frequency, length in letters, mean ambiguity per unit and that
  ambiguity multiplied by the number of units), but none of the three
  robustness checks named in the project's analysis plan reproduces it:
  the monosyllable subset, British Lexicon Project response times and
  English Lexicon Project accuracy (\path{data/length_test.txt}). The
  measurement therefore gives the model no support. We took the response
  times of the English Lexicon Project (Balota et al., 2007) and the
  British Lexicon Project (Keuleers et al., 2012) from the LexOPS
  lexicon (Taylor, Beith \& Sereno, 2020;
  \href{https://raw.githubusercontent.com/JackEdTaylor/lexopsdata/master/data/lexops.rda}{{\urlstyle{same}\def\UrlBreaks{\do\/}\def\UrlBigBreaks{}\mbox{https://}\nolinkurl{raw.githubusercontent.com/JackEdTaylor/lexopsdata/master/data/lexops.rda}}}).
\item
  \textbf{The item-level validation of the depth measure covers three
  languages, fails in one and is inconclusive in two.} Its pass
  criterion (0.005) and fail criterion (0.001) in added variance
  explained were recorded in this project, not externally registered, on
  2026-07-30, before any dataset was reachable. Added to a baseline of
  log word frequency and length in letters, summed surprisal adds ΔR² =
  0.0038 over 31,513 English Lexicon Project items, 0.0017 over 7,111
  Dutch Lexicon Project items (Keuleers, Diependaele \& Brysbaert, 2010)
  and 0.0001 over 15,429 French Lexicon Project items (Ferrand et al.,
  2010; lexique.org): the English and Dutch values fall between the two
  criteria (inconclusive) and the French value fails, all with the
  expected sign. French transcription is known to \emph{under}-report
  the quantity measured, a fact recorded before the data arrived, so the
  French null is the least interpretable.
\item
  \textbf{Portuguese ranks deeper than English on the model's measure of
  orthographic depth}, which no published ranking we found supports, and
  the cause is untested (§3).
\item
  \textbf{One measurement chain, and one seed per step-test population.}
  Every measured alphabetic input comes from espeak-ng (CMUdict for
  English), one aligner and Morfessor. A second way of cutting words
  into syllables (each opens with the longest consonant run that begins
  at least five listed words), and two other aligner settings (spelling
  units of at most three or two letters, not four), keep §7's 35 orders
  and leave the same seven syllable grains unselected at admissible
  storage costs. Under the second way of cutting, Danish's grain is
  selected at some storage costs above that range, and Norwegian's is
  shadowed, not dominated, unless the cutoff of five is lowered to one
  or two. The step-test verdicts of §6.3 and Appendix B use one seeded
  population each.
\item
  \textbf{The set of grains is a modeling decision}, compared at four
  settings (three in §5, and the rime grain below) but never swept. The
  choice of grains changes which grains are never selected, moves the
  critical severity (the deficit above which reading fails) of all 12
  alphabetic orthographies (English's from 0.193 to 0.216), and
  determines whether critical severity rises from English, the deepest
  orthography on published rankings, to the shallowest, Finnish. With
  the adopted four grains that ordering fails at its last step:
  Spanish's critical severity exceeds Finnish's (0.771 against 0.749;
  the comparison uses English, German, Italian, Spanish and Finnish).
  With the byte-pair set the ordering is kept (Finnish 0.931, Spanish
  0.873), but Finnish moves further from the published prevalence rates,
  which cannot be compared across countries (§6.2).
\item
  \textbf{Readers might not prefer different grains in different
  orthographies.} Schmalz et al.~(2017) found no reliable evidence that
  English readers rely more on word bodies (the vowel and the letters
  after it, as in \emph{-at}) than German readers do, a difference grain
  size theory predicts. Our syllable grain is one definition applied to
  all twelve orthographies alike.
\item
  \textbf{The rime grain is outside the ladder.} In simple one-morpheme
  English words, spellings map to sounds more predictably at the level
  of onsets and rimes (a syllable's first consonants, and its vowel with
  what follows) than at the level of single graphemes and phonemes
  (Treiman et al., 1995). A rime grain, computed from the same lists by
  cutting each syllable before its vowel, leaves the seven
  never-selected syllable grains unchanged, and adds Portuguese's
  phoneme grain to the never-selected set. In English the rime grain is
  less ambiguous per unit than the phoneme grain (about 0.77 against
  0.93 bits on 20,000-word samples). The rime grain is not part of the
  ladder used elsewhere in the paper.
\item
  \textbf{Assembly may not be optional.} Hebrew readers named words more
  slowly when the vowel signs gave a pronunciation that conflicted with
  the word they knew, so they translated letters to sounds even when
  they did not need to (Shimron \& Navon, 1982). The model treats
  assembly as a choice, and its whole-word grain charges none.
\item
  \textbf{The assembly count \(A(g) = \max(0, L/s_{g} - 1)\) is our
  assumption.} The count is zero for a whole word, because a stored word
  needs no assembly. The count's growth in a straight line with the
  number of units is a simplifying choice that we did not test.
\item
  \textbf{The reader population is a free parameter}, and any
  population-level claim here is conditional on it.
\end{itemize}

\hypertarget{next-steps}{%
\subsubsection{8.2 Next steps}\label{next-steps}}

The next step is a reader-level test. We could prepare it with data from
three published studies. Mauti et al.~(2023) fitted a diffusion model
(which separates how fast evidence builds up from how much evidence a
reader waits for) to lexical decisions (judging whether a letter string
is a word) by English and Italian students. Botezatu (2023) found that
bilinguals read English with units different from those of their first
language when their English was weak, and with their first language's
units when their English was strong. Marinelli et al.~(2016) found that
English and Italian children come to rely on larger units with age, at
different rates, with the word-length effect (slower reading of longer
words) as one index of that reliance. Botezatu deposited that study's
data and code
(\href{https://osf.io/rk3xv/}{{\urlstyle{same}\def\UrlBreaks{\do\/}\def\UrlBigBreaks{}\mbox{https://}\nolinkurl{osf.io/rk3xv/}}}),
and the other two studies state that their data are in the article.
Reanalyses of these data can show whether unit size shifts with skill
and writing system. None of the three articles reports a
phonological-awareness score or a group with dyslexia, so the reanalyses
cannot show whether the same phonological deficit leads to dyslexia in
one writing system and not in another. A test of that claim needs
phonological and reading scores from readers of at least two writing
systems. A further test should separate the two versions of the cost
(§§6.5 and 8.3).

\hypertarget{protection-by-a-writing-system-the-existing-evidence-and-what-a-test-needs}{%
\subsubsection{8.3 Protection by a writing system: the existing
evidence, and what a test
needs}\label{protection-by-a-writing-system-the-existing-evidence-and-what-a-test-needs}}

The two versions of the cost make different predictions for readers with
a severe phonological deficit (§6.5). Under the plain version, a reader
with an affordable whole-word grain can read at every severity, which we
call \emph{full protection}, whereas under the acquisition version none
of the thirteen writing systems we measured gives full protection. The
plain prediction is already wrong for Japanese: it rules out reading
failure caused by a phonological deficit, yet Japanese children with
dyslexia, chosen for difficulty in reading kana, scored below controls
on phonological awareness tasks (§6.1). In December 2026 we searched
OpenAlex, PubMed and Europe PMC for evidence beyond the findings of
§6.5. Evidence on protection needs readers with a large deficit. At the
adopted settings, both versions predict failure in English and success
in Japanese between severities 0.193 and 0.698, and within that range
they differ in Japanese reading accuracy only above 0.44.

Two findings from Chinese suggest that character reading depends on
phonological skill. They count against the plain version only if Chinese
has an affordable whole-word grain, which we have not measured, and if
the children read with that grain, which neither study shows. First,
among 223 children with dyslexia in Beijing, phoneme deletion (saying a
word without one of its sounds) predicted character reading. Among 241
typical readers it did not, although the difference between the two
groups fell short of significance (Song et al., 2020). The plain version
predicts no such dependence once the deficit is severe, but a subgroup
of 71 of the 223 children had nearly normal deletion scores on average.
The range of deletion scores was also narrower in the typical readers,
which weakens a correlation, and children in Beijing learn pinyin, a
phonetic script. Second, children in Hong Kong learn characters with no
phonetic script. After three weeks of training on the sounds within
syllables, Hong Kong children with dyslexia, or at high risk of
dyslexia, read more characters than an untrained comparison group (Wang,
2017). If the training in sounds caused the difference, character
reading in these children depends on phonological skill. But the trained
group's gain from before to after training was not significant, and the
lessons also showed printed characters. A third study found no
significant link: in 35 Hong Kong children with dyslexia, phonological
awareness correlated 0.19 with speeded and 0.21 with untimed character
reading (Wong et al., 2021). The sample is too small to rule out a
dependence.

Other findings fit partial protection, in which a whole-word script
reduces the effect of a deficit without removing it, but they do not
rule out full protection. Across eighteen studies, 41\% of Chinese
children with dyslexia had a deficit in phonological awareness. The
proportion was 49\% in the mainland studies and 26\% in the six Hong
Kong studies, with a wide interval for Hong Kong (5\% to 47\%; Li et
al., 2022). Among typically developing Japanese children, vocabulary was
the strongest predictor of kanji reading in Grades 3 to 5, and nonword
reading and repetition predicted it only in Grade 6 (Uno et al., 2009).
In a later study of 82 fifth and sixth graders, vocabulary and visual
memory predicted kanji reading and phonological ability did not (Sambai
et al., 2026). A Japanese patient with brain damage answered at most a
third of mora-deletion items correctly and read 98\% of kanji words
(Kato et al., 2006), and the bilingual reader AS read Japanese well and
English poorly (Wydell \& Butterworth, 1999). These two cases do not
distinguish between the versions. The model's severity scale is not tied
to a test score (§2.1), so we cannot say whether either reader reaches
the severity at which the versions differ.

Studies of English readers who lost phonological skill through brain
damage do not distinguish between the versions either. In patients with
perisylvian damage (around the Sylvian fissure), a phonological score
from spoken tasks correlated 0.80 with real-word reading (Rapcsak et
al., 2009). In fifteen patients with primary progressive aphasia (a
degenerative loss of language), a similar score predicted the reading
and spelling of real words (Henry et al., 2012). At the adopted
settings, an English reader who can still read uses the phoneme grain in
both versions, so both predict worse word reading when phonological
skill is lower. The patients would count against the plain version only
if they read the words as stored wholes.

The published evidence therefore counts against full protection in
Japanese without establishing partial protection. The evidence does not
single out the acquisition version, because charging the reader for each
whole-word unit read, in proportion to severity, as in the pinned
variant of §6.1, would also end full protection. The acquisition cost
and the pinned variant differ on the inventory. Under the acquisition
cost, a reader at a given severity keeps less of the whole-word grain's
saving when the inventory is larger. In the pinned variant, the
inventory does not change the effect of severity. We found no study that
tests whether the difference between readers with and without dyslexia
changes with the number of whole-word units.

Two further tests are needed, one of protection and one of the
acquisition cost.

The test of protection needs readers of a whole-word script with the
lowest phonological scores, measured with spoken tasks only, because a
task that uses print also measures reading. The readers must be selected
by their phonological scores rather than their reading, because a reader
whom the writing system protects would not be referred for problems in
reading it. The same readers should read whole-word units and small
units, such as kanji words and kana nonwords in Japan, or characters and
English words in Hong Kong, and should take tests of vocabulary and
visual memory.

Past the severity at which the plain version's reader changes to whole
words (about 0.44), kanji-word accuracy stays at ceiling under the plain
version. Under the acquisition version, whose reader stays on the mora
(§6.5), accuracy falls as the deficit grows, and reading fails past
about 0.698. Past the change, reading time rises under both versions
while reading succeeds, so the test must measure accuracy, with words of
several morae, for which the acquisition version predicts errors. The
spoken scores do not show whether a reader is past the change to whole
words, so a fall in accuracy counts against the plain version only if
the readers read the words as wholes.

Selecting only low scores weakens a correlation: with normally
distributed scores, a population correlation of 0.25 falls to 0.126 in
the lowest quarter, and 80\% power to detect it in a two-sided test at
the 0.05 level needs about 490 readers from that quarter. None of the
data sets we found meets these requirements. The closest is the school
sample of Uno et al.~(2009), 495 children not selected by reading, but
its lowest quarter holds only about 124 children, and its spoken
phonological test had only five items.

The test of the acquisition cost needs a different design, in which
readers with and without a phonological deficit learn whole-word
symbols, in sets of different sizes, for words that they can also read
in small units. The harm to measure is the cost that a deficit adds to
reading the symbols as wholes, in sets matched in ambiguity and in the
number of small units per word. If every reader reads the symbols as
wholes, the acquisition cost predicts that this harm, relative to zero
severity, grows with the size of the set, and the pinned variant
predicts no change with size. The test must therefore also show that the
readers read the symbols as wholes: when readers with and without a
deficit use different units, both costs can predict more harm in larger
sets.

\hypertarget{conclusion}{%
\subsection{9. Conclusion}\label{conclusion}}

We formalize the choice of grain size as a cost that a reader minimizes
and prove four results that hold for every value of the plain model's
free parameters. In an exploratory count on a four-grain ladder in
twelve alphabetic orthographies, with default morpheme splits, seven
syllable grains are never selected across the parameter values the model
permits at the adopted threshold: five are dominated, Danish's is
shadowed, and Hungarian's is selected only at storage costs below the
allowed range. Because the threshold has no absolute scale, we treat as
settled, for the measured inputs, only the orderings of alphabetic
systems that are certified across ranges of the threshold and the
storage cost (Table B4). At least four of the plain model's predictions
are wrong. One of them, that units shrink as skill grows, assumes that
severity falls with skill. Another, about the weight of phonological
skill on accuracy across orthographies, is wrong when every reader is
counted: on raw severity in the plain version, on all four severity
scales in the acquisition version. The prediction on cross-national
prevalence, which the model was designed for, cannot be tested on
published rates. The most serious error, a prediction of no dyslexia in
Japanese when kanji characters are the stored units, disappears in the
acquisition version, in which a reader with a greater deficit gains less
from larger units. The acquisition version also fits more published
findings that separate the two versions, but only in direction, and
those findings do not test the acquisition term itself, because at the
adopted settings that version's reader never leaves the smallest grain.
We therefore cannot choose between the versions on this evidence. The
two versions differ on whether a writing system can protect a reader at
every severity of the deficit. Under the plain version, a writing system
with an affordable whole-word grain protects the reader at every
severity. Under the acquisition version, no writing system does: reading
fails at a high enough severity in all thirteen writing systems we
measured, the twelve alphabetic ones and Japanese. Published findings
from Japanese readers count against protection at every severity, and
findings from Chinese readers may point the same way, although neither
set singles out the acquisition version (§8.3). Writing the grain size
account as a cost gives predictions that can be tested against published
data and in new studies.

\begin{center}\rule{0.5\linewidth}{0.5pt}\end{center}

\hypertarget{references}{%
\subsection{References}\label{references}}

Balota, D. A., Yap, M. J., Cortese, M. J., Hutchison, K. A., Kessler,
B., Loftis, B., Neely, J. H., Nelson, D. L., Simpson, G. B., \& Treiman,
R. (2007). The English Lexicon Project. \emph{Behavior Research Methods,
39}(3), 445--459.

Borgwaldt, S. R., Hellwig, F. M., \& De Groot, A. M. B. (2005). Onset
entropy matters --- letter-to-phoneme mappings in seven languages.
\emph{Reading and Writing, 18}(3), 211--229.
{\urlstyle{same}\def\UrlBreaks{\do\/}\def\UrlBigBreaks{}\mbox{https://}\nolinkurl{doi.org/10.1007/s11145-005-3001-9}}

Botezatu, M. R. (2023). The impact of L1 orthographic depth and L2
proficiency on mapping orthography to phonology in L2-English: An ERP
investigation. \emph{Applied Psycholinguistics, 44}(2), 237--263.
{\urlstyle{same}\def\UrlBreaks{\do\/}\def\UrlBigBreaks{}\mbox{https://}\nolinkurl{doi.org/10.1017/S0142716423000176}}

Caravolas, M., Lervåg, A., Defior, S., Seidlová Málková, G., \& Hulme,
C. (2013). Different patterns, but equivalent predictors, of growth in
reading in consistent and inconsistent orthographies.
\emph{Psychological Science, 24}(8), 1398--1407.
{\urlstyle{same}\def\UrlBreaks{\do\/}\def\UrlBigBreaks{}\mbox{https://}\nolinkurl{doi.org/10.1177/0956797612473122}}

Creutz, M., \& Lagus, K. (2002). Unsupervised discovery of morphemes. In
\emph{Morphological and phonological learning: Proceedings of the 6th
Workshop of the ACL Special Interest Group in Computational Phonology
(SIGPHON)} (pp.~21--30). Association for Computational Linguistics.
{\urlstyle{same}\def\UrlBreaks{\do\/}\def\UrlBigBreaks{}\mbox{https://}\nolinkurl{aclanthology.org/W02-0603}}

Ehri, L. C. (2005). Development of sight word reading: Phases and
findings. In M. J. Snowling \& C. Hulme (Eds.), \emph{The science of
reading: A handbook} (pp. 135--154). Blackwell Publishing.

Ehrgott, M. (2005). \emph{Multicriteria optimization} (2nd ed.).
Springer.
{\urlstyle{same}\def\UrlBreaks{\do\/}\def\UrlBigBreaks{}\mbox{https://}\nolinkurl{doi.org/10.1007/3-540-27659-9}}

Ferrand, L., New, B., Brysbaert, M., Keuleers, E., Bonin, P., Méot, A.,
Augustinova, M., \& Pallier, C. (2010). The French Lexicon Project:
Lexical decision data for 38,840 French words and 38,840 pseudowords.
\emph{Behavior Research Methods, 42}(2), 488--496.
{\urlstyle{same}\def\UrlBreaks{\do\/}\def\UrlBigBreaks{}\mbox{https://}\nolinkurl{doi.org/10.3758/BRM.42.2.488}}

Frith, U. (1985). Beneath the surface of developmental dyslexia. In K.
E. Patterson, J. C. Marshall, \& M. Coltheart (Eds.), \emph{Surface
dyslexia: Neurological and cognitive studies of phonological reading}
(pp.~301--330). Erlbaum.

Harm, M. W., \& Seidenberg, M. S. (1999). Phonology, reading
acquisition, and dyslexia: Insights from connectionist models.
\emph{Psychological Review, 106}(3), 491--528.
{\urlstyle{same}\def\UrlBreaks{\do\/}\def\UrlBigBreaks{}\mbox{https://}\nolinkurl{doi.org/10.1037/0033-295X.106.3.491}}

Henry, M. L., Beeson, P. M., Alexander, G. E., \& Rapcsak, S. Z. (2012).
Written language impairments in primary progressive aphasia: A
reflection of damage to central semantic and phonological processes.
\emph{Journal of Cognitive Neuroscience, 24}(2), 261--275.
{\urlstyle{same}\def\UrlBreaks{\do\/}\def\UrlBigBreaks{}\mbox{https://}\nolinkurl{doi.org/10.1162/jocn_a_00153}}

Heß, J., Karageorgos, P., Endlich, D., \& Richter, T. (2026). From
sublexical to lexical processing: Developmental effects of word
characteristics on word recognition difficulty in a transparent
orthography. \emph{Scientific Studies of Reading, 30}(1), 1--28.
{\urlstyle{same}\def\UrlBreaks{\do\/}\def\UrlBigBreaks{}\mbox{https://}\nolinkurl{doi.org/10.1080/10888438.2025.2586600}}

Ijuin, M., \& Wydell, T. N. (2018). A reading model from the perspective
of Japanese orthography: Connectionist approach to the hypothesis of
granularity and transparency. \emph{Journal of Learning Disabilities,
51}(5), 490--498.
{\urlstyle{same}\def\UrlBreaks{\do\/}\def\UrlBigBreaks{}\mbox{https://}\nolinkurl{doi.org/10.1177/0022219417718200}}

Jiménez, J. E., Guzmán, R., Rodríguez, C., \& Artiles, C. (2009).
Prevalencia de las dificultades específicas de aprendizaje: La dislexia
en español. \emph{Anales de Psicología, 25}(1), 78--85.

Kato, A., Fushimi, T., Shinkai, T., Tatsumi, I., \& Yamamoto, M. (2006).
Is phonological dyslexia in Japanese patients a selective impairment of
reading aloud kana nonwords? {[}In Japanese{]}. \emph{Higher Brain
Function Research, 26}(2), 189--199.
{\urlstyle{same}\def\UrlBreaks{\do\/}\def\UrlBigBreaks{}\mbox{https://}\nolinkurl{doi.org/10.2496/hbfr.26.189}}

Keuleers, E., Diependaele, K., \& Brysbaert, M. (2010). Practice effects
in large-scale visual word recognition studies: A lexical decision study
on 14,000 Dutch mono- and disyllabic words and nonwords. \emph{Frontiers
in Psychology, 1}, 174.
{\urlstyle{same}\def\UrlBreaks{\do\/}\def\UrlBigBreaks{}\mbox{https://}\nolinkurl{doi.org/10.3389/fpsyg.2010.00174}}

Keuleers, E., Lacey, P., Rastle, K., \& Brysbaert, M. (2012). The
British Lexicon Project: Lexical decision data for 28,730 monosyllabic
and disyllabic English words. \emph{Behavior Research Methods, 44}(1),
287--304.
{\urlstyle{same}\def\UrlBreaks{\do\/}\def\UrlBigBreaks{}\mbox{https://}\nolinkurl{doi.org/10.3758/s13428-011-0118-4}}

Khanolainen, D., Psyridou, M., Eklund, K., Aro, T., \& Torppa, M.
(2024). Predicting reading fluency growth from Grade 2 to age 23 with
parental and child factors. \emph{Scientific Studies of Reading},
\emph{28}(5), 485--509.
{\urlstyle{same}\def\UrlBreaks{\do\/}\def\UrlBigBreaks{}\mbox{https://}\nolinkurl{doi.org/10.1080/10888438.2024.2346323}}

Li, X., Hu, M., \& Liang, H. (2022). The percentages of cognitive skills
deficits among Chinese children with developmental dyslexia: A
systematic review and meta-analysis. \emph{Brain Sciences, 12}(5), 548.
{\urlstyle{same}\def\UrlBreaks{\do\/}\def\UrlBigBreaks{}\mbox{https://}\nolinkurl{doi.org/10.3390/brainsci12050548}}

Lindgren, S. D., De Renzi, E., \& Richman, L. C. (1985). Cross-national
comparisons of developmental dyslexia in Italy and the United States.
\emph{Child Development, 56}(6), 1404--1417. JSTOR 1130460.

Lyytinen, H., Erskine, J., Hämäläinen, J., Torppa, M., \& Ronimus, M.
(2015). Dyslexia---Early identification and prevention: Highlights from
the Jyväskylä Longitudinal Study of Dyslexia. \emph{Current
Developmental Disorders Reports, 2}, 330--338.
{\urlstyle{same}\def\UrlBreaks{\do\/}\def\UrlBigBreaks{}\mbox{https://}\nolinkurl{doi.org/10.1007/s40474-015-0067-1}}

Marinelli, C. V., Romani, C., Burani, C., McGowan, V. A., \& Zoccolotti,
P. (2016). Costs and benefits of orthographic inconsistency in reading:
Evidence from a cross-linguistic comparison. \emph{PLOS ONE, 11}(6),
e0157457.
{\urlstyle{same}\def\UrlBreaks{\do\/}\def\UrlBigBreaks{}\mbox{https://}\nolinkurl{doi.org/10.1371/journal.pone.0157457}}

Mauti, M., Marinelli, C. V., O'Connor, R. J., Zoccolotti, P., \&
Martelli, M. (2023). Decision times in orthographic processing: A
cross-linguistic study. \emph{Experimental Brain Research, 241}(2),
585--599.
{\urlstyle{same}\def\UrlBreaks{\do\/}\def\UrlBigBreaks{}\mbox{https://}\nolinkurl{doi.org/10.1007/s00221-022-06542-0}}

Rapcsak, S. Z., Beeson, P. M., Henry, M. L., Leyden, A., Kim, E.,
Rising, K., Andersen, S., \& Cho, H. (2009). Phonological dyslexia and
dysgraphia: Cognitive mechanisms and neural substrates. \emph{Cortex,
45}(5), 575--591.
{\urlstyle{same}\def\UrlBreaks{\do\/}\def\UrlBigBreaks{}\mbox{https://}\nolinkurl{doi.org/10.1016/j.cortex.2008.04.006}}

Sambai, A., Amiura, S., Ju, Y., \& Uno, A. (2026). Visual long-term
memory supports the development of orthographic representations
underlying whole-word and sub-word processing in reading Japanese kanji
words. \emph{Cognitive Neuropsychology}. Advance online publication.
{\urlstyle{same}\def\UrlBreaks{\do\/}\def\UrlBigBreaks{}\mbox{https://}\nolinkurl{doi.org/10.1080/02643294.2026.2760262}}

Schmalz, X., Robidoux, S., Castles, A., Coltheart, M., \& Marinus, E.
(2017). German and English bodies: No evidence for cross-linguistic
differences in preferred orthographic grain size. \emph{Collabra:
Psychology, 3}(1), 5.
{\urlstyle{same}\def\UrlBreaks{\do\/}\def\UrlBigBreaks{}\mbox{https://}\nolinkurl{doi.org/10.1525/collabra.72}}

Schwartz, N., Frost, R., \& Siegelman, N. (2026). \emph{Learning what
matters: How early readers adapt to reliable sources of information to
resolve print-speech uncertainty in an opaque writing system}. PsyArXiv.
{\urlstyle{same}\def\UrlBreaks{\do\/}\def\UrlBigBreaks{}\mbox{https://}\nolinkurl{doi.org/10.31234/osf.io/duphm_v1}}

Seki, A., Kassai, K., Uchiyama, H., \& Koeda, T. (2008). Reading ability
and phonological awareness in Japanese children with dyslexia.
\emph{Brain and Development, 30}(3), 179--188.
{\urlstyle{same}\def\UrlBreaks{\do\/}\def\UrlBigBreaks{}\mbox{https://}\nolinkurl{doi.org/10.1016/j.braindev.2007.07.006}}

Shahar-Yames, D., \& Prior, A. (2017). Reading development in upper
elementary language minority readers of Hebrew: The specific challenge
of fluency. \emph{Reading and Writing, 30}(5), 1065--1087.
{\urlstyle{same}\def\UrlBreaks{\do\/}\def\UrlBigBreaks{}\mbox{https://}\nolinkurl{doi.org/10.1007/s11145-016-9712-2}}

Shavit, A. Y. (2026). \emph{Orthographic depth at two scales, with
English also matched for lexicon size} (arXiv:2611.13400). arXiv.
{\urlstyle{same}\def\UrlBreaks{\do\/}\def\UrlBigBreaks{}\mbox{https://}\nolinkurl{doi.org/10.48550/arXiv.2611.13400}}

Shavit, A. Y. (in preparation). \emph{Cross-national dyslexia prevalence
reflects the diagnostic definition}.

Shimron, J., \& Navon, D. (1982). The dependence on graphemes and on
their translation to phonemes in reading: A developmental perspective.
\emph{Reading Research Quarterly, 17}(2), 210--228.
{\urlstyle{same}\def\UrlBreaks{\do\/}\def\UrlBigBreaks{}\mbox{https://}\nolinkurl{doi.org/10.2307/747484}}

Smith, A. C., Monaghan, P., \& Huettig, F. (2021). The effect of
orthographic systems on the developing reading system: Typological and
computational analyses. \emph{Psychological Review, 128}(1), 125--159.
{\urlstyle{same}\def\UrlBreaks{\do\/}\def\UrlBigBreaks{}\mbox{https://}\nolinkurl{doi.org/10.1037/rev0000257}}

Song, S., Zhang, Y., Shu, H., Su, M., \& McBride, C. (2020). Universal
and specific predictors of Chinese children with dyslexia -- Exploring
the cognitive deficits and subtypes. \emph{Frontiers in Psychology, 10},
2904.
{\urlstyle{same}\def\UrlBreaks{\do\/}\def\UrlBigBreaks{}\mbox{https://}\nolinkurl{doi.org/10.3389/fpsyg.2019.02904}}

Stevenson, H. W., Stigler, J. W., Lucker, G. W., Lee, S., Hsu, C., \&
Kitamura, S. (1982). Reading disabilities: The case of Chinese,
Japanese, and English. \emph{Child Development, 53}(5), 1164--1181.
JSTOR 1129005.

Taylor, J. E., Beith, A., \& Sereno, S. C. (2020). LexOPS: An R package
and user interface for the controlled generation of word stimuli.
\emph{Behavior Research Methods, 52}(6), 2372--2382.
{\urlstyle{same}\def\UrlBreaks{\do\/}\def\UrlBigBreaks{}\mbox{https://}\nolinkurl{doi.org/10.3758/s13428-020-01389-1}}

Treiman, R., Mullennix, J., Bijeljac-Babic, R., \& Richmond-Welty, E. D.
(1995). The special role of rimes in the description, use, and
acquisition of English orthography. \emph{Journal of Experimental
Psychology: General, 124}(2), 107--136.
{\urlstyle{same}\def\UrlBreaks{\do\/}\def\UrlBigBreaks{}\mbox{https://}\nolinkurl{doi.org/10.1037/0096-3445.124.2.107}}

Uno, A., Wydell, T. N., Haruhara, N., Kaneko, M., \& Shinya, N. (2009).
Relationship between reading/writing skills and cognitive abilities
among Japanese primary-school children: Normal readers versus poor
readers (dyslexics). \emph{Reading and Writing, 22}(7), 755--789.
{\urlstyle{same}\def\UrlBreaks{\do\/}\def\UrlBigBreaks{}\mbox{https://}\nolinkurl{doi.org/10.1007/s11145-008-9128-8}}

Virpioja, S., Lehtonen, M., Hultén, A., Kivikari, H., Salmelin, R., \&
Lagus, K. (2018). Using statistical models of morphology in the search
for optimal units of representation in the human mental lexicon.
\emph{Cognitive Science, 42}(3), 939--973.
{\urlstyle{same}\def\UrlBreaks{\do\/}\def\UrlBigBreaks{}\mbox{https://}\nolinkurl{doi.org/10.1111/cogs.12576}}

Virpioja, S., Smit, P., Grönroos, S.-A., \& Kurimo, M. (2013).
\emph{Morfessor 2.0: Python implementation and extensions for Morfessor
Baseline} (Aalto University publication series SCIENCE + TECHNOLOGY,
25/2013). Aalto University. http://urn.fi/URN:ISBN:978-952-60-5501-5

Vousden, J. I., Ellefson, M. R., Solity, J., \& Chater, N. (2011).
Simplifying reading: Applying the simplicity principle to reading.
\emph{Cognitive Science, 35}(1), 34--78.
{\urlstyle{same}\def\UrlBreaks{\do\/}\def\UrlBigBreaks{}\mbox{https://}\nolinkurl{doi.org/10.1111/j.1551-6709.2010.01134.x}}

Wang, L.-C. (2017). Effects of phonological training on the reading and
reading-related abilities of Hong Kong children with dyslexia.
\emph{Frontiers in Psychology, 8}, 1904.
{\urlstyle{same}\def\UrlBreaks{\do\/}\def\UrlBigBreaks{}\mbox{https://}\nolinkurl{doi.org/10.3389/fpsyg.2017.01904}}

Wong, Y. K., Tong, C. K.-Y., Lui, M., \& Wong, A. C.-N. (2021).
Perceptual expertise with Chinese characters predicts Chinese reading
performance among Hong Kong Chinese children with developmental
dyslexia. \emph{PLOS ONE, 16}(1), e0243440.
{\urlstyle{same}\def\UrlBreaks{\do\/}\def\UrlBigBreaks{}\mbox{https://}\nolinkurl{doi.org/10.1371/journal.pone.0243440}}

Wydell, T. N., \& Butterworth, B. (1999). A case study of an
English-Japanese bilingual with monolingual dyslexia. \emph{Cognition,
70}(3), 273--305.
{\urlstyle{same}\def\UrlBreaks{\do\/}\def\UrlBigBreaks{}\mbox{https://}\nolinkurl{doi.org/10.1016/S0010-0277(99)00016-5}}

Yang, J., Frank, S. L., \& van den Bosch, A. (2020). Less is better: A
cognitively inspired unsupervised model for language segmentation. In
\emph{Proceedings of the Workshop on the Cognitive Aspects of the
Lexicon} (pp.~33--45). Association for Computational Linguistics.
{\urlstyle{same}\def\UrlBreaks{\do\/}\def\UrlBigBreaks{}\mbox{https://}\nolinkurl{aclanthology.org/2020.cogalex-1.4/}}

Yang, J., van den Bosch, A., \& Frank, S. L. (2022). Unsupervised text
segmentation predicts eye fixations during reading. \emph{Frontiers in
Artificial Intelligence, 5}, 731615.
{\urlstyle{same}\def\UrlBreaks{\do\/}\def\UrlBigBreaks{}\mbox{https://}\nolinkurl{doi.org/10.3389/frai.2022.731615}}

Ziegler, J. C., Bertrand, D., Tóth, D., Csépe, V., Reis, A., Faísca, L.,
Saine, N., Lyytinen, H., Vaessen, A., \& Blomert, L. (2010).
Orthographic depth and its impact on universal predictors of reading: A
cross-language investigation. \emph{Psychological Science, 21}(4),
551--559.
{\urlstyle{same}\def\UrlBreaks{\do\/}\def\UrlBigBreaks{}\mbox{https://}\nolinkurl{doi.org/10.1177/0956797610363406}}

Ziegler, J. C., \& Goswami, U. (2005). Reading acquisition,
developmental dyslexia, and skilled reading across languages: A
psycholinguistic grain size theory. \emph{Psychological Bulletin,
131}(1), 3--29.
{\urlstyle{same}\def\UrlBreaks{\do\/}\def\UrlBigBreaks{}\mbox{https://}\nolinkurl{doi.org/10.1037/0033-2909.131.1.3}}

\hypertarget{appendix-a.-nine-statements-the-body-relies-on}{%
\subsection{Appendix A. Nine statements the body relies
on}\label{appendix-a.-nine-statements-the-body-relies-on}}

Each statement below is derived from the model's definitions. A
numerical check then tested each one, with a negative control chosen so
that the check could fail, and Wolfram Language re-ran the symbolic
steps of A.1 and A.4 to A.7, each with its own control. The checks are
evidence. The derivations are the proofs.

The settings and seeds behind the reported values are fixed in the
deposited scripts. Morfessor's corpus weight \(\alpha\) took the values
0.4, 0.6, 0.8, 1.0 and 1.5, and the tables use 1.0
(\path{pipeline/morphs.py}, \path{pipeline/run_morphs.py}). Each
language's byte-pair grains were learned with target vocabularies of
500, 1,000, 2,000, 4,000, 8,000, 16,000, 32,000 and 64,000 symbols,
counting the initial characters, and pairs seen once could be merged
(\path{pipeline/run_bpe.py}). In every language, the learner runs out of
pairs to merge before the 32,000 target, so the 32,000 and 64,000 grains
are identical (\path{pipeline/bpe.py}). These two grains hold 1.00 to
1.02 units per word on average, close to the whole-word grain, and are
left out of the byte-pair set of grains (\path{model/languages.py},
\path{data/bpe_frontier.tsv}). The exception is English's full lexicon,
where it does not run out and both grains stay in the set. The 40
readers of Appendix A.8 have fixed severities 0.02, 0.04, \ldots, 0.80,
so no random draw enters there (\path{model/theory.py}). The matched
20,000-word English sample (\path{pipeline/run_matched_english.py}),
Morfessor's training (\path{pipeline/morphs.py}) and the reader
populations (\path{model/population.py}) use seed 31. The searches of
Appendices A.2 and A.3 use seed 20261203
(\path{verification/p31_p3_appendix_searches.py}). The 400 instances of
Appendix A.5 use seed 20260917, and the 4,000-orthography search of
Proposition 1 in §6.5 and Appendix A.7 uses seed 1122
(\path{verification/p31_derive_wave12_2026-09-17.py}).

The seeded searches draw from these ranges. A.1's 200,000 draws take the
number of units per word uniform on 1 to 10, severity uniform on 0 to 3
and the per-link ambiguity and effort \(H + h_0\) uniform on 0 to 2,
with seed 31 (\path{verification/p31_coupling_rederive_2026-10-09/}).
Each of A.2's 120,000 systems has one to five grains, with \(H\) uniform
on 0 to 3 bits, \(N\) a whole number from 0 to 50,000, and \(A\) zero
with probability 0.2 and otherwise uniform on 0.05 to 8. Its \(\lambda\)
is log-uniform on 1e-6 to 1e-3, its \(\tau\) uniform on 0.2 to 4, and
its severity zero with probability 0.1 and otherwise uniform on 0 to 6.
A.3's 400,000 switches draw \(K_{i}\) and \(K_{j}\) uniform on 0 to 6
and \(\sigma_{0}\) uniform on 0.01 to 3, with a floor uniform on −12 to
0 in 80\% of them and no floor in the rest. Its 20,000 step responses
have two to five pieces, cut points uniform on 0 to 2, levels uniform on
−5 to 0 (sorted to be non-increasing with probability 0.33), a fall of
0.3 per unit of severity within each piece, and 60 readers each, whose
log severity is normal with mean −1.0 and standard deviation 0.6. The
4,000 synthetic orthographies of §6.5 and A.7 have two to five grains
and a mean word length uniform on 3 to 12 graphemes. Their unit sizes
are uniform between one grapheme and that length, with the largest set
to the whole word in 30\% of them. \(H\) is uniform on 0 to 2 bits,
\(N\) a whole number from 20 to 60,000, \(\kappa\) log-uniform on 1e-4
to 1e-1 and \(\lambda\) log-uniform on 1e-5 to 1e-3, and severity is
scanned from 0 to 6 at 201 points. A.3's simulated grain switch sets
\(h_0\) to 0.15 and has a fine grain of one grapheme with \(H = 0.9\)
and a new grain with \(H = 1.1\), and its 4,000 simulated readers have
log severity normal with mean −2.0 and standard deviation 0.8 (seed 7,
\path{model/theory.py}).

\hypertarget{a.1-layer-2-is-one-channel-at-a-fixed-number-of-units-per-word-and-on-log-scales-accuracy-is-the-more-severity-sensitive-one-at-two-units-or-more}{%
\subsubsection{A.1 Layer 2 is one channel at a fixed number of units per
word, and on log scales accuracy is the more severity-sensitive one at
two units or
more}\label{a.1-layer-2-is-one-channel-at-a-fixed-number-of-units-per-word-and-on-log-scales-accuracy-is-the-more-severity-sensitive-one-at-two-units-or-more}}

Take \(\varepsilon = 1 - \exp(-\sigma\,(H + h_0))\),
\(\text{accuracy} = (1 - \varepsilon)^{n - 1}\) and
\(\text{time} = n\,(1 + \sigma\,(H + h_0))\), as §2.2 defines them under
the adopted convention: we count the \(n - 1\) links between units for
accuracy and the \(n\) units for time. Then
\(1 - \varepsilon = \exp(-\sigma\,(H + h_0))\), so
\(\log(\text{accuracy}) = -(n - 1)\,\sigma\,(H + h_0)\) and

\[\begin{aligned} \text{time} - (n - \log \text{accuracy}) &= \sigma\,(H + h_0),\\ \text{equivalently}\quad \text{time} &= n + \frac{n}{n - 1}\,(-\log \text{accuracy}), \qquad n > 1, \end{aligned}\]

identically, for every \(\sigma \geq  0\), every \(H \geq  0\) and every
\(h_0 > 0\). At a fixed number of units per word above one, reading time
is the number of units plus a fixed multiple of minus log accuracy, so
the two observables are one observable in two coordinates. In the first
form, the residual is the slowdown of the one unit that has no link. At
English's phoneme grain at severity 1.0 the residual is 0.975 time units
against a decode time of 12.29, 8\% of the decode time. \(n\) is a
\emph{condition} of the identity and not a constant of it, so the
identity binds the two channels within a chosen grain and leaves a
family of lines, intercept \(n\) and slope \(n/(n - 1)\), across grains;
§2.2 states what that permits. At \(n = 1\) accuracy is identically one
and only time moves, so the second form does not apply there.

Differentiating in severity gives a slope of \(-(n - 1)(H + h_0)\) for
log accuracy and \((H + h_0)/(1 + \sigma\,(H + h_0))\) for log time.
Dividing the first magnitude by the second leaves
\((n - 1)(1 + \sigma\,(H + h_0))\). That ratio exceeds one, so that log
accuracy is the more severity-sensitive channel, exactly when
\((n - 1)(1 + \sigma\,(H + h_0)) > 1\). The condition \(n \geq  2\) with
\(\sigma > 0\) is sufficient, and \(n > 1\) is necessary; between one
and two units the order depends on severity, and at \(n = 3/2\),
\(\sigma\,(H + h_0) = 1/2\) the ratio is 3/4. On these two logarithmic
scales, then, accuracy is the more severity-sensitive channel at every
grain of two or more units and every positive severity, by a factor of
at least the number of links. The qualifier is necessary: dividing the
two \emph{raw} slopes instead gives
\([(n - 1)/n] \, \exp(-(n - 1)\,\sigma\,(H + h_0))\), which is below one
at every severity, so on raw accuracy against raw time the ordering
reverses. A random sweep of 200,000 parameter draws found no exception
to either statement: the log-scale ratio never fell to one with
\(n \geq  2\) and positive severity, and the raw-scale ratio never
reached one. The same sweep found the log ordering reversed in 11,429
draws, all with \(n\) below two.

At \(H = 0\) the log-accuracy slope is \(-(n - 1)\,h_0\), which is
non-zero whenever \(h_0\) is and the word has more than one unit. A
shallow orthography therefore cannot leave accuracy exactly immune to
severity at any sub-word grain. The slope can still be small, because
\(h_0\) and the number of links set its size.

The identity also bounds the slow-but-accurate shape at a fixed number
of units per word. Write \(x = \sigma\,(H + h_0)\), so that accuracy is
\(\exp(-(n - 1)\,x)\) and \(\text{time}/n = 1 + x\). For \(n > 1\),
accuracy of at least \(1 - \eta\), where \(\eta\) is the allowed
shortfall in word accuracy, is true exactly when
\(\text{time}/n - 1 \leq  -\log(1 - \eta)/(n - 1)\). At \(n = 2\) and
\(\eta = 0.01\) the largest relative slowdown is 0.01005. The bound
concerns a word with the mean number of units. If the layer is instead
applied word by word and averaged over words of different lengths, mean
accuracy and mean time still move along one curve as severity rises, but
that curve can keep mean accuracy near ceiling while mean time rises,
for example when most words are one unit long. If a word's number of
units \(U\) varies across words, mean accuracy is the average of
\(\exp(-x\,(U - 1))\), which by convexity is at least
\(\exp(-x\,(\operatorname{mean} U - 1))\), with equality at positive
\(x\) only when every word has the same count. With 99\% of words one
unit long and 1\% 101 units long, at \(x = 1\), mean accuracy is 0.990,
the mean-count formula gives 0.368, and mean time is twice its value at
zero severity. Wolfram Language confirms the equivalence and both
numbers; the controls (the bound without the \(n - 1\) divisor, and
equality of the two accuracies) return False
(\path{verification/p31_appendix_checks_2026-12-02/}).

The re-derivation checked both forms of the identity symbolically, and
the functions in \path{model/cost.py} reproduce the first on all 51
grains at three severities to within 2e-15. The control is the
unit-counting identity \(\text{time} = n - \log(\text{accuracy})\),
which under the adopted convention leaves a residual of exactly
\(\sigma\,(H + h_0)\), so the check can fail and does when it should
(\path{verification/p31_coupling_rederive_2026-10-09/p31_response_rederive.py}).

\hypertarget{a.2-the-exact-critical-reserve-and-what-it-does-at-severity-zero}{%
\subsubsection{A.2 The exact critical reserve, and what it does at
severity
zero}\label{a.2-the-exact-critical-reserve-and-what-it-does-at-severity-zero}}

Write \(B_{g} = H_{g} + \lambda\,N_{g}\) for the part of a grain's cost
that severity does not touch, so that
\(C_{g}(\sigma) = B_{g} + \sigma\,A_{g}\). Define the reserve \(R\) as
\(+\infty\) when some grain has \(A_{g} = 0\) and \(B_{g} \leq  \tau\),
and otherwise as the largest value of \((\tau - B_{g})/A_{g}\) over the
grains with \(A_{g} > 0\), or minus infinity when no grain has
\(A_{g} > 0\). Then a reader is manifest exactly when \(\sigma > R\),
with the infinite case meaning never manifest. The reserve is the
highest severity at which some grain is affordable, and the grain that
achieves the maximum is the last affordable grain as severity rises.

The reserve must not be clipped at zero. One might report the reserve
clipped to the admissible severity range, \(\max(0, R)\), because no
reader has a negative severity. Clipping and then testing
\(\sigma > \max(0, R)\) is wrong at a single point. When \(R\) is
negative, no grain is below threshold even at zero severity, so the
reader is manifest \emph{at} \(\sigma = 0\); the clipped rule reports 0
and the strict inequality then misses the reader. When the unclipped
maximum is negative the comparison is \(\geq\), not \(>\). No ordering
in this paper changes, because the affected set is a single point.

We checked the rule on 120,000 seeded severity-and-system pairs against
direct evaluation of the lowest cost and found no misprediction. The
rule without the infinite state mispredicts 18,113 of them. The clipped
rule with a strict inequality mispredicts 5,635, all at zero severity
(\path{verification/p31_p3_appendix_searches.py}).

\hypertarget{a.3-the-sign-law-and-what-a-grain-switch-does-to-accuracy-decode-time-and-the-length-slope}{%
\subsubsection{A.3 The sign law, and what a grain switch does to
accuracy, decode time and the length
slope}\label{a.3-the-sign-law-and-what-a-grain-switch-does-to-accuracy-decode-time-and-the-length-slope}}

Let \(S\) be reader severity and \(F(S)\) a response. If \(F\) is
non-increasing, then the covariance of \(S\) with \(F(S)\) is at most
zero. The proof is the Chebyshev association identity: for two
independent readers \(S\) and \(S'\),

\[\operatorname{Cov}(S, F(S)) = \tfrac{1}{2}\, E\big[(S - S')(F(S) - F(S'))\big]\]

and each realization of the product is at most zero, because the two
differences always carry opposite signs. As long as worse readers do
worse, the correlation between severity and the response cannot be
positive. A positive correlation is therefore evidence that the response
is not monotone, not evidence that the association is weak.

The same bound, a severity/accuracy correlation no greater than zero,
holds for the populations of §6.3 while no grain switch occurs. At a
fixed grain, accuracy falls with both of a reader's severities,
\(\sigma\) and the retrieval severity \(\sigma_{r}\). Given \(\sigma\),
the distribution of \(\sigma_{r}\) shifts upward as \(\sigma\) rises,
because their logarithms are jointly normal with correlation 0.5. A
reader who fails scores zero, and failure only gains readers as severity
rises, since every grain's cost rises with it. So in the plain version
mean accuracy at a given severity cannot rise with severity, and the
association identity above keeps the correlation between severity and
accuracy from being positive. In the acquisition version, where the
retained share also moves with severity, mean accuracy still never rises
with severity on a grid of 2,400 severities in all twelve alphabetic
orthographies
(\path{verification/p31_paper3_c3_controls_2026-12-19/acquisition_monotone.py}),
a computation rather than a proof.

Under a fixed grain the response is monotone, since
\(\log(\text{accuracy}) = -K\,\sigma\) with
\(K = (n - 1)(H + h_0) \geq  0\), the link count of §2.2 times each
link's ambiguity and effort. Under a chosen grain the response need not
be monotone. At a severity \(\sigma_{0} > 0\) where the reader switches
from grain \(i\) to a coarser grain \(j\), log accuracy jumps by
\(\sigma_{0}\,(K_{i} - K_{j})\), upward exactly when \(K_{j} < K_{i}\),
a condition coarsening does not guarantee. Substituting the crossing
condition
\(H_{i} + \lambda\,N_{i} + \sigma_{0}\,(n_{i} - 1) = H_{j} + \lambda\,N_{j} + \sigma_{0}\,(n_{j} - 1)\)
gives

\[\begin{aligned} K_j - K_i = {} & (n_i - n_j)\big[(n_j - 1)\sigma_0 - (H_i + h_0)\big]\\ & - (n_j - 1)\,\lambda\,(N_j - N_i), \end{aligned}\]

or, counting units rather than links,
\((n_{i} - n_{j})[n_{j}\,\sigma_{0} - (H_{i} + h_0)] - n_{j}\,\lambda\,(N_{j} - N_{i})\).
At a given crossing severity accuracy rises exactly when the coarser
grain has the smaller product of link count and per-unit effort,
\(K_{j} < K_{i}\). The inventories move where the crossing falls. In the
\(K\) form, which uses each grain's own ambiguity, the inventories do
not set the sign at a given crossing; the inventory term in the display
enters only because the crossing condition replaced \(H_{j}\). All
seventeen affordable crossings of the measured ladder (counted below)
satisfy the condition under either count at the adopted parameters. Both
forms were checked symbolically against the direct difference, with a
control that substitutes \(n_{j}\) for \(n_{j} - 1\) and leaves a
non-zero residual. With a measurement floor at level \(\ell\), the jump
is visible in the observable exactly when \(K_{j} < K_{i}\) and
\(-\sigma_{0}\,K_{j} > \ell\); with no floor the second condition is
vacuous and the jump happens regardless.

We checked the jump condition on 400,000 seeded random switches and
found no mismatch. Predicting a jump from \(K_{j} < K_{i}\) alone,
without the floor clause, gives 39,836 mismatches, so the clause is
needed. Among 8,965 non-increasing response schedules none had a
positive covariance. Among 11,035 schedules with an upward step 4,802
did (\path{verification/p31_p3_appendix_searches.py}).

The law is invariant under any increasing transform of the response,
because composing a non-increasing function with an increasing one
leaves it non-increasing. The law therefore governs raw accuracy as well
as log accuracy, which matters because §6.3 correlates severity with raw
accuracy as well as with log accuracy.

\emph{Decode time at a switch.} By A.1's first form, decode time changes
at a switch from grain \(i\) to a coarser grain \(j\) by

\[\Delta\,\text{time} = (n_j - n_i) - \Delta \log \text{accuracy} + \sigma\,(H_j - H_i)\]

Coarsening means fewer units, so the first term is negative. A switch
that raises accuracy makes \(\Delta \log(\text{accuracy})\) positive, so
the second term is negative too. The third term is positive whenever the
coarser grain is more ambiguous per unit. So decode time does not rise
at the switch if and only if

\[\sigma\,(H_j - H_i) \leq (n_i - n_j) + \Delta \log \text{accuracy},\]

and it falls strictly when that inequality is strict. With a reader's
two severities different, \(\sigma_{r}\,h_0\) replaces \(\sigma\,h_0\)
in A.1's residual and cancels from the change.

At the adopted \(\lambda = 2\times 10^{-4}\) and \(\tau = 2\), the
twelve orthographies and Japanese have seventeen affordable grain
crossings. Thirteen of them lie on the lower envelope and are switches a
reader actually makes. At each of the seventeen the grain gets coarser,
accuracy rises, whether it is computed from units or links, and decode
time falls.

At the adopted settings, the condition is met on the measured ladder
with a wide margin. The margin is how much \emph{more} per-unit
ambiguity a coarser grain would need before its decode time stopped
falling. The tightest of the seventeen, the one whose coarse grain needs
the smallest factor, is Italian's syllable-to-morpheme crossing. Its
coarse grain has 0.554 bits per unit and would need about 2.50, a factor
of 4.5, at the same crossing severity.

The prediction holds for the ladder we measured, at the adopted
settings, and is not a theorem about the model. At storage costs of
\(\lambda = 1.04\times 10^{-4}\) and below, inside the admissible band,
French's syllable-to-morpheme crossing is affordable, and that switch
lowers accuracy, whereas the prediction is for switches that raise it. A
synthetic ladder breaks the condition itself: a coarse grain at three
times the fine grain's per-unit ambiguity, crossed at severity 3.0,
raises accuracy and decode time together.

\emph{The length slope over a developmental window (§6.4).} The sweep
crosses \(\lambda\) at 5e-5, 2e-4, 1e-3 and 1e-2 with \(\tau\) at 1.5,
2, 2.5 and 3 and with both ambiguity modes (per unit and per word). Over
a developmental window from severity 0.35 down to 0.05, the sweep gives
191 language-by-setting cases in which a reader reads at both ends of
the window. The slope rises in 77 and falls in 114. The slope rises in
every case with a grain switch inside the window (77, with 0
exceptions). The slope rises in no case without a switch (0 of 114).

At a fixed grain, the length effect steepens with severity, at a rate
set by the grain's per-unit ambiguity. The slope's rate of increase with
severity is strictly positive for every grain when the assembly effort
\(h_0\) is positive, as it is here for all fifty-one grains. The model
treats development as falling severity, so with the grain kept fixed the
slope can only fall. The 0-of-114 count therefore follows from the
model.

\emph{The length slope at a switch.} This paragraph and the next two
compare the modeled slope of §6.4,
\(m_{g}(\sigma) = 1/s_{g} + \sigma\,(H_{g} + h_0)/s_{g}\), at two
grains. A finer grain always has the larger intercept, because a smaller
unit means more units. Two affine functions ordered that way at severity
zero stay ordered on the whole severity ray if and only if the finer
grain also has the larger severity coefficient, that is if and only if

\[(H_i + h_0)/s_i \;\geq\; (H_j + h_0)/s_j\]

for the finer grain \(i\) and the coarser \(j\); otherwise they cross
once, at a severity we can write down, with the finer grain's slope the
larger below that severity and the smaller above it. A developmental
switch to a finer grain raises the length slope unless the coarser grain
is so much more ambiguous per unit of its own size that its severity
coefficient overtakes the finer grain's, and there is then an exact
severity at which the direction turns over.

The inequality displayed above is true for 72 of the 74 ordered grain
pairs in our thirteen orthographies. The 75th within-language pair,
Japanese's mora and single-kanji grains, is given equal unit size (§3),
so neither grain is the coarser. The two pairs that fail are the
syllable and morpheme grains of French and of Hungarian, which turn over
at severity 2.18 and 32.4. Neither severity is reached inside the
admissible \(\lambda\) band. Inside that band, the French
syllable-to-morpheme switch, where it is affordable at \(\tau = 2\),
occurs at severity at most 0.676. Hungarian's syllable grain is never
selected at any admissible \(\lambda\).

The criterion compares the two slopes at the same severity, the severity
of the switch. A developmental window compares slopes at two different
severities, so the criterion does not fix the window's sign: at
\(\lambda = 8\times 10^{-5}\), a Portuguese reader improving from
severity 0.5 to zero moves from the morpheme to the syllable grain, and
the length slope still falls, from 0.421 to 0.417. The 77-of-77 split of
§6.4 is therefore a result of the swept windows, not a theorem of the
cost function.

\emph{A simulated grain switch (§6.3).} With two equal severities, the
correlation of §6.3's German readers on log accuracy is −1.0000 at a
fixed grain and +0.56 with the grain chosen. A simulation with two
invented grains, a grain switch and no floor gives a positive
severity/accuracy correlation in 11 of 20 settings. The settings cross
four sizes of the new grain (3.5, 4.5, 5.5 and 6.5 graphemes per unit,
in words of seven graphemes) with five switch severities (0.08, 0.10,
0.15, 0.20 and 0.30). At a representative setting, a new grain of 5.5
graphemes with the switch at severity 0.15, 46\% of readers are past the
switch; the correlation is +0.311, and with the grain fixed in the same
simulation the correlation is −0.820.

\hypertarget{a.4-the-admissible-set-is-a-wedge-not-a-rectangle-and-proposition-4-does-not-fail-inside-it}{%
\subsubsection{A.4 The admissible set is a wedge, not a rectangle, and
Proposition 4 does not fail inside
it}\label{a.4-the-admissible-set-is-a-wedge-not-a-rectangle-and-proposition-4-does-not-fail-inside-it}}

Proposition 4's two constraints on \(\lambda\) both use the same
inequality, that a zero-assembly grain is affordable when
\(H + \lambda\,N\) is at most \(\tau\), once in each direction. The
whole-word grain must be unaffordable in English and the kanji-word
grain affordable in Japanese, so

\[\lambda_{\text{lo}}(\tau) = \frac{\tau - H_{\text{word}}}{N_{\text{word}}} \;<\; \lambda \;\leq\; \frac{\tau - H_{\text{kw}}}{N_{\text{kw}}} = \lambda_{\text{hi}}(\tau)\]

with \(H_{\text{word}} = 0\) and \(N_{\text{word}} = 40{,}000\) for
English, and \(H_{\text{kw}} = 0.13267\), \(N_{\text{kw}} = 5{,}855\)
for Japanese. Both edges rise with the threshold, so the admissible
region is a wedge in the \((\tau, \lambda)\) plane rather than a
rectangle, and a band computed at one \(\tau\) is not the band at
another.

Here \(N_{\text{kw}}\) counts distinct characters (§6.1). The wedge
needs \(N_{\text{kw}} < N_{\text{word}}\). Counted as its 219,703 whole
spellings, the Japanese inventory exceeds English's 40,000, and the
upper edge then lies below the lower at every \(\tau\): 8.5e-6 against
5.0e-5 at \(\tau = 2\). No \(\lambda\) then satisfies both constraints.

Two consequences follow by substitution. First, the wedge is non-empty
only when \(\lambda_{\text{lo}}(\tau) < \lambda_{\text{hi}}(\tau)\),
which rearranges to
\(\tau > H_{\text{kw}} \, N_{\text{word}} / (N_{\text{word}} - N_{\text{kw}}) = 0.1554\)
bits; the two edges meet exactly there, and below it the model admits no
\(\lambda\) at all. Second, at any cell of a swept grid, Japanese
eventually crosses \(\tau\) if and only if
\(\lambda > \lambda_{\text{hi}}(\tau)\), that is, if and only if
Proposition 4's antecedent is false at that cell's own \(\tau\); whether
a finite sweep reaches the crossing also depends on its last severity.
Japanese has one zero-assembly grain, the minimum over grains is
non-decreasing in severity and converges to that grain's severity-free
cost, and the kanji-word grain has the lowest cost at high severity at
every \(\lambda\) inside the band, which reduces the question to the
affine inequality.

On Figure 5's grid, five thresholds crossed with five \(\lambda\) values
taken across the band computed at \(\tau = 2.0\), the inequality
predicts crossing in exactly two of twenty-five cells, both at
\(\tau = 1.5\), and the executed model crosses in exactly those two. The
companion prediction at the other edge, that no language crosses when
\(\lambda\) is at or below \(\tau/40{,}000\), is matched in exactly four
cells, including one exactly on the edge.

The control halves the Japanese kanji inventory from 5,855 to 2,927,
which doubles \(\lambda_{\text{hi}}\) and should empty the crossing set
while leaving every step of the computation in place. The crossing set
does become empty: the two crossing cells become zero, so the test can
fail. The wedge's emptiness threshold and the limit behavior were
re-derived symbolically in Wolfram Language, whose control computes the
same limit with the whole-word grain already unaffordable and returns
the opposite sign.

\hypertarget{a.5-proposition-2s-exact-hypothesis-is-a-mixture-condition-and-it-is-5s-convexification}{%
\subsubsection{A.5 Proposition 2's exact hypothesis is a mixture
condition, and it is §5's
convexification}\label{a.5-proposition-2s-exact-hypothesis-is-a-mixture-condition-and-it-is-5s-convexification}}

Let X and Y be orthographies with grain sets described by triples
\((H, N, A)\). The quantity Proposition 2 turns on is the value function
\(V(\lambda, \sigma) = \min\) over grains of
\(H + \lambda\,N + \sigma\,A\), because \(V_{Y}\) sitting at or below
\(V_{X}\) at every non-negative price pair puts every severity
affordable in X inside the set affordable in Y, at every threshold.

\textbf{The condition.} \(V_{Y} \leq  V_{X}\) on the whole non-negative
quadrant if and only if for every grain \(g\) of X there is a
probability mixture \(p\) over Y's grains whose averages are no larger
than \(g\)'s values on all three components at once:
\(\sum p_{h} N_{h} \leq  N_{g}\), \(\sum p_{h} A_{h} \leq  A_{g}\), and
\(\sum p_{h} H_{h} \leq  H_{g}\).

\textbf{Proof.} Fix \(g\). The requirement \(V_{Y} \leq  C^{X}_{g}\)
everywhere is the requirement that the supremum over the quadrant of
\(V_{Y} - \lambda\,N_{g} - \sigma\,A_{g}\) is at most \(H_{g}\). Write
\(V_{Y}\) as the minimum over the simplex of the mixed cost. That
minimum is a finite linear program in \(p\), and the supremum over
prices is its dual, so linear-programming duality exchanges the supremum
and the minimum. The inner supremum over the quadrant is infinite unless
both price coefficients are non-positive (that is, unless the mixture is
no larger than \(g\) on inventory and on assembly), and equals the
mixture's ambiguity otherwise. Minimizing over \(p\) gives the stated
condition. Setwise dominance, in which some single grain of Y is no
larger than \(g\) on all three components, is the case where \(p\) is a
vertex of the simplex, which is why it is sufficient and not necessary.
∎

A counterexample to necessity needs only three grains. Let X offer the
single grain \((1, 1, 1)\) and Y offer \((0, 0, 2)\) and \((0, 2, 0)\).
Then \(V_{Y} = \min(2\,\sigma, 2\,\lambda)\), which never exceeds
\(\lambda + \sigma\) and so never exceeds
\(V_{X} = 1 + \lambda + \sigma\); yet neither of Y's grains is as low as
X's on all three components. The mixture with equal weights gives
\((0, 1, 1)\), which is. Wolfram Language confirms the inequality by
quantifier elimination over the quadrant, and its control, which raises
Y's two slopes from 2 to 3 so that no mixture meets the condition,
returns false, with \(\lambda = \sigma = 2\) as the witness.

The condition was checked on 400 random instances with exact rational
arithmetic. Where the condition fails, an explicit violating price pair
was constructed in all 313 cases; a constructed violation settles an
instance outright. Where the condition holds, a falsification search
reaching prices of \(10^{6}\) found no violation in any of the 87. The
control deletes the inventory constraint from the mixture test, which
should make it certify instances that demonstrably have a violating
price pair; it certifies 73 such instances, so the test discriminates.

On the measured table the three conditions separate: of 156 ordered
language pairs (twelve alphabetic orthographies and Japanese), matched
pointwise dominance certifies none, setwise dominance certifies 1, and
the mixture condition certifies 3. The two pairs only a mixture reaches
both have Swedish as the dominating orthography, with English and German
as the dominated ones. On English's full lexicon mixtures reached seven,
five of them with English dominated.

Under acquisition the test is exact one severity at a time, on two
components. The severity term \(\sigma\,(n_{\text{eff}} - 1)\) is not
linear in a fixed triple, so the three-component test above does not
carry over. At a fixed severity, though, each grain costs
\(Q + \lambda\,N\) with \(Q = H + \sigma\,(n_{\text{eff}} - 1)\), and
storage still enters linearly. The same argument then gives an exact
test at that severity: \(V_{Y} \leq  V_{X}\) at every non-negative
storage price if and only if every grain of X has a mixture of Y's
grains with no more inventory and no greater \(Q\). A mixture of two
grains suffices, and different severities may need different mixtures.
Two sets of grains can agree under the plain cost and disagree under
acquisition. Take Y with grains \((H, N, n) = (0, 50, 5)\) and
\((0, 250, 1)\), and X with the same two plus their midpoint
\((0, 150, 3)\), both with a five-unit fallback. The plain minima of X
and Y are equal at every price and severity. At \(\sigma = 13/25\),
\(\kappa = \log(2)/26\), \(\lambda = 1/5000\) and \(\tau = 2\), X's
costs are 2.09, 2.065 and 1.98, so X is readable at its midpoint and Y
is not. Switching acquisition off restores equal minima of 0.05, which
is the control (\path{verification/p31_mixture_example_2026-11-28.py}).

The convexification gap is the smallest cost disadvantage. At grain
\(g\)'s budget the gap is \(H_{g}\) minus the least ambiguity of a
mixture of grains with no more inventory and no more assembly than
\(g\). The minimization is a finite linear program, and its dual is the
largest value, over non-negative \((\lambda, \sigma)\), of
\(V(\lambda, \sigma) - \lambda\,N_{g} - \sigma\,A_{g}\). Subtracting
from \(H_{g}\) gives the gap as the least value, over the same prices,
of \(C_{g} - V\): the smallest amount by which \(g\) costs more than the
grain with the lowest cost. If every entropy moves by at most \(e\) and
\(N\) and \(A\) stay fixed, both the mixture's least ambiguity and
\(H_{g}\) move by at most \(e\), so the gap moves by at most \(2e\). The
range of prices matters: over the admissible storage band alone, whose
lower edge is excluded, the smallest disadvantage can be larger, and a
disadvantage of zero reached only at that edge does not mean the grain
is selected inside the band. Wolfram Language reproduces a three-grain
example in which the gap and the smallest disadvantage are both 1/5; its
control, which moves the entropies by 1/10 each, closes the gap to zero
(\path{verification/p31_appendix_checks_2026-12-02/}).

\emph{A check of the program behind §5's gaps.} We ran the program on
grains that should have no gap. For each of the 110 grains that are
neither shadowed nor dominated (the grains on the lower convex hull),
the program returns zero to within the solver tolerance of 1e-7 bits
that the code uses. All four shadowed grains return at least 0.0012
bits, twelve thousand times that tolerance. The released code computes
these matched-English gaps with one floating-point linear-programming
solver (HiGHS, in scipy). A recomputation in exact rational arithmetic,
with the byte-pair rows' units per word re-trained to four decimals,
gives the same 110 zeros and the same four gaps. We decided which grains
are shadowed by testing linear-programming feasibility in two
dimensions, over the vertices of the line arrangement.

\hypertarget{a.6-the-zero-assembly-reserve-is-a-singular-limit-and-layer-2-fixes-the-perturbation}{%
\subsubsection{A.6 The zero-assembly reserve is a singular limit, and
layer 2 fixes the
perturbation}\label{a.6-the-zero-assembly-reserve-is-a-singular-limit-and-layer-2-fixes-the-perturbation}}

Write \(B_{w}\) for a whole-word grain's severity-free cost. With a
per-unit severity burden \(w_{u}\) at that grain, its reserve is
\((\tau - B_{w})/w_{u}\), which is finite for every positive \(w_{u}\).
As \(w_{u}\) falls to zero the reserve diverges to plus infinity when
the grain costs less than the threshold (\(\tau > B_{w}\), as Japanese's
does), stays zero at equality, and falls to minus infinity when the
grain is already unaffordable. An affordable grain is therefore immune
only at \(w_{u} = 0\). Wolfram Language returns the divergence directly,
and its control, the same limit with \(\tau\) below \(B_{w}\), returns
the opposite infinity.

A generalization writes the severity burden as
\(w_{u}\,n_{g} + w_{l}\,(n_{g} - 1)\), with \(n_{g}\) the units per word
and \(w_{u}\) and \(w_{l}\) the weights per unit and per link. Layer 1
is the case \((w_{u}, w_{l}) = (0, 1)\): severity per link. Layer 2's
decode time is the case \((w_{u}, w_{l}) = (H + h_0, 0)\) up to
\(\beta\): severity per unit. \(\beta\) is the conversion between them
and is not a formality. Layer 1's severity multiplies a count and layer
2's multiplies a quantity in bits inside an exponential that must be
dimensionless; no conversion is measured or derived in this study, so
\(\beta = 1\) is an assumption. No other parameter can absorb \(\beta\),
because the two layers are coupled.

Taking layer 2's own per-unit slowdown as the burden layer 1 should
charge fixes \(w_{u} = \beta\,(H_{g} + h_0)\), so the conversion
\(\beta\), already counted in §7 for layer 2, enters layer 1 as well. At
\(\beta = 1\) the Japanese kanji-word grain has \(B_{w} = 1.3037\) bits
against \(\tau = 2.0\), and a pinned slope of \(0.1827\), so its reserve
is 3.81, finite where link-counting gives infinity. Critical severities
under the pinned variant run from 0.153 (Danish) to 5.29 (Finnish) with
Japanese at 3.81 and English at 0.166, so the English--Japanese gap is a
factor of 22.9. No alphabetic orthography becomes immune. Across
\(\beta\) from 0.5 to 4 the Japanese figure runs 7.62 to 0.95, a factor
of eight, inversely proportional to \(\beta\), so no number here can be
reported without its \(\beta\).

The control sets \(h_0\) to zero and charges the pinned slope per link,
\(\beta\,H_{g}\,(n_{g} - 1)\), which is exactly zero at any one-unit
whole-word grain, whatever its residual ambiguity. Run that way,
Japanese is immune again while English still crosses, so the finite
reserve above is a consequence of the pinned slope rather than of the
solver.

\hypertarget{a.7-proposition-1-is-a-theorem-under-the-plain-cost-and-a-conditional-under-acquisition}{%
\subsubsection{A.7 Proposition 1 is a theorem under the plain cost and a
conditional under
acquisition}\label{a.7-proposition-1-is-a-theorem-under-the-plain-cost-and-a-conditional-under-acquisition}}

Under the plain cost, the only severity-carrying term is assembly, which
is non-increasing in grain size, so the grain a reader chooses is
non-decreasing in severity and Proposition 1 is true for every
orthography with no numbers involved. Under the acquisition version the
severity term is \(\sigma\,(n_{\text{eff}} - 1)\), where
\(n_{\text{eff}} = k_{g}\,(L/s_{g}) + (1 - k_{g})\,(L/s_{\text{min}})\)
and \(k_{g} = \exp(-\kappa\,\sigma\,N_{g})\) is the retained share, the
assumed share of grain \(g\)'s assembly saving the reader keeps. Because
\(k_{g}\) decays at a rate proportional to \(N_{g}\), \(n_{\text{eff}}\)
can rise with severity fastest at a coarse, large-inventory grain, the
opposite direction to assembly. How fast \(n_{\text{eff}}\) rises also
depends on how much of that saving the reader still keeps. Proposition 1
becomes an inequality between the two effects.

The inequality can fail. Take the case with the widest cost margin in
the search below, a four-grain orthography with mean word length 10.90
graphemes, grains \((H, N, s_{g})\) of \((0.433, 50388, 1.226)\),
\((1.976, 13872, 4.160)\), \((1.357, 5051, 7.573)\) and
\((0.696, 42474, 10.253)\), at \(\kappa = 2.523\times 10^{-4}\) and
\(\lambda = 1.293\times 10^{-5}\). At severity 0.06 the reader takes the
coarsest grain, size 10.25, at a cost of 1.47 bits. At severity 0.09
they take the size-7.57 grain instead, at 1.53 bits. The reader has
moved to a \emph{smaller} grain at a \emph{higher} severity, because the
advantage of the large inventory has decayed further than that of the
small one. Both costs are below \(\tau = 2.0\), so in the model the
reader can still read. At severity 0.09 the runner-up is 0.152 bits
away; the two grains tie at the continuous switch near 0.062, and each
has strictly the lowest cost on its own side, so the switch is not
floating-point noise. Wolfram Language reproduces all four costs to
seven significant figures from the equations rather than from the
released code, and its control runs the same orthography on the plain
cost, where the chosen grain never moves.

Over 4,000 randomly drawn orthographies with acquisition rates spanning
three orders of magnitude, ties broken toward the coarser grain so that
no violation is a tie artifact, Proposition 1 fails in 83 (2.1\%), of
which 17 fail below threshold. The percentage is a property of the
search distribution, and not an estimate of how often real orthographies
violate the theorem. Two controls bracket the search: run on the plain
cost, where Proposition 1 is a theorem, it returns zero violations of
4,000, so it does not report false violations; run on an inverted
acquisition term, where a worse reader acquires \emph{more} of a large
inventory, it returns 31, so it can find them.

The measured table cannot discriminate on this question. Across all
thirteen orthographies at 2,001 severity points each, at the adopted
\(\kappa\) and \(\lambda\), no violation appears, but none appears under
the inverted control either, because at those settings the acquisition
version's reader never leaves the smallest grain and the inverted
version's reader moves only to coarser grains. Other settings can: on
the measured Japanese ladder, \(\lambda = 7.5\times 10^{-5}\) and
\(\kappa = 3.5\times 10^{-4}\) give an affordable move from mora to the
kanji-word grain and back to mora. At the first move, near severity
0.338, decode time falls from 3.88 to 2.47 units. The evidence that
Proposition 1 can fail under acquisition therefore comes from the random
search, whose controls gave the expected results, and from this Japanese
ladder. The exact test below covers the adopted settings.

Two exact statements cover what the grid could not. Both assume
\(\kappa > 0\) and a positive inventory at every grain. Write
\(B_{g} = H_{g} + \lambda\,N_{g}\) for a grain's cost at zero severity,
\(n_{0}\) for the finest grain's units per word,
\(d_{g} = n_{0} - n_{g}\) and \(q_{g} = \kappa\,N_{g}\). Under
acquisition a grain costs
\(B_{g} + \sigma\,(n_{0} - 1 - d_{g}\,\exp(-q_{g}\,\sigma))\), and its
severity derivative,
\(n_{0} - 1 - d_{g}\,\exp(-q_{g}\,\sigma)\,(1 - q_{g}\,\sigma)\), is
positive at every positive severity when \(n_{0} > 1\), because every
grain has at least one unit per word. The lowest cost therefore rises
strictly with severity: once reading fails, it fails at every greater
severity, even where the chosen grain reverses. The persistence of
failure does not need the exponential form. If each retained share
\(k_{g}\) lies between 0 and 1 and never rises with severity, the
bracket \(n_{0} - 1 - d_{g}\,k_{g}\) never falls and is at least
\(n_{g} - 1\), so no grain's cost falls as severity rises. The rise can
then be weak rather than strict: a whole-word grain that keeps all of
its saving costs \(B_{g}\) at every severity. Second,
\(\sigma\,\exp(-q_{g}\,\sigma)\) reaches its largest value,
\(1/(e\,q_{g})\) with \(e\) Euler's number, at \(\sigma = 1/q_{g}\), so
the finest grain has the lowest cost at every severity if and only if
\(B_{g} - B_{\text{finest}} \geq  d_{g}/(e\,q_{g})\) for every other
grain, and it alone has the lowest cost at every positive severity when
the inequality is strict. At the adopted \(\kappa\) and \(\lambda\) all
thirteen measured orthographies pass this test; the smallest margin is
0.095, at Portuguese's syllable grain. On all thirteen, Proposition 1 is
true at every severity, not only at the sampled points, because the
choice never moves. The control is the Japanese setting above, which
fails the test by 0.028 and does move. Every grain's cost grows at the
same rate, \(n_{0} - 1\), at high severity, and its gap to the finest
grain tends to \(B_{g} - B_{\text{finest}}\) because
\(d_{g}\,\sigma\,\exp(-q_{g}\,\sigma)\) vanishes, so a reader who leaves
a finest grain that has strictly the lowest cost at zero severity must
return to it at some greater severity, as that Japanese reader does. The
derivative, the peak and the general case were checked in Wolfram
Language, and the thirteen margins in Python from \path{model/cost.py},
which also finds no move on a 20,002-point grid up to severity 100,000;
the same grid finds the Japanese control's return
(\path{verification/p31_appendix_checks_2026-12-02/}).

\emph{A criterion for other extensions.} An inequality on the cost shows
in advance which extensions keep Proposition 1, before a search is run.
The proposition is true under any extension whose cost has
\emph{decreasing differences} in severity across grain size: the
severity derivative of a coarser grain's cost never exceeds a finer
grain's. Once the coarser grain is preferred it then stays preferred,
and the optimal grain is non-decreasing. That condition is sufficient,
not necessary, and it is the finite-choice form of monotone comparative
statics.

Under the plain cost the condition is met trivially, because the
severity derivative is just \(A_{g}\), ordered by grain size. Under
acquisition the derivative gains a second term: severity also erodes
access to a large inventory, which raises the effective number of units
per word again, fastest where the inventory is largest. The ordering can
then reverse. At the counterexample's own parameters, at severity 0.06,
the coarsest grain's severity derivative is about 6.4 against about 1.5
for the grain the reader drops to, so the inequality fails exactly where
the search found the violation. The counterexample is therefore the
expected result of losing the single-crossing property.

\hypertarget{a.8-the-facts-about-ranks-that-4-uses-and-how-often-layer-2-breaks-their-condition}{%
\subsubsection{A.8 The facts about ranks that §4 uses, and how often
layer 2 breaks their
condition}\label{a.8-the-facts-about-ranks-that-4-uses-and-how-often-layer-2-breaks-their-condition}}

Let \(J\) readers have scores, and let a percentile criterion select the
\(k\) readers with the lowest scores, with \(0 < k < J\). A tie at the
cutoff means that the \(k\)-th and the next lowest scores are equal.

\emph{The share.} With no tie at the cutoff, exactly one set of \(k\)
readers has the \(k\) lowest scores. The criterion therefore selects the
share \(k/J\), whatever the scores are.

\emph{The same readers.} Let \(Q\) be the set that the criterion selects
in the first orthography, with no tie at its cutoff. If every reader in
\(Q\) scores strictly below every other reader in the second
orthography, then \(Q\) holds the \(k\) lowest scores there, with no tie
at the cutoff, so the criterion selects \(Q\) again. If some reader in
\(Q\) scores at or above some reader outside \(Q\), then \(Q\) is not
the one set with the \(k\) lowest scores there, and the criterion does
not select \(Q\) alone.

\emph{Every cutoff at once.} If both orthographies order the readers in
the same strict order, with no ties, the condition is met at every
\(k\). If a pair of readers is reversed or tied in the second
orthography, a cutoff between the two in the first orthography breaks
the condition. ∎

An enumeration of every pattern of order and ties for up to four readers
agrees with the three statements. Two control versions of the
statements, which ignore ties, disagree with the enumeration, as they
should.

\emph{How often layer 2 breaks the condition.} Over every one of the
51,480 ways of pairing two simulated readers with two of our
orthographies, layer 1 reorders in 0 and layer 2 in 5,929 (11.5\%).

Layer 2's rate counts only reversals, the smaller of two failures, and
counts them over all comparisons, including those that cannot show a
reversal. The other failure is ties:

\begin{itemize}
\tightlist
\item
  \textbf{Reversals where one can show.} Only 32,810 of those
  comparisons separate the two readers in \emph{both} orthographies,
  which is what it takes to show a reversal at all; among those the rate
  is 18.1\%.
\item
  \textbf{Ties in one orthography.} A further 12,777 separate two
  readers in one orthography and tie them in the other. A tie breaks the
  same condition, because the two orthographies then do not share one
  strict order, and the reversal count does not detect it. Together,
  36.3\% of all the comparisons violate the condition for identical
  selection at every cutoff at once (the same strict order, no ties).
  Pairs of readers who tie in both orthographies are not counted in that
  share.
\item
  \textbf{Ties at the cutoff.} The proof also assumes no tie at the
  cutoff, and the model violates that assumption too. A reader with no
  affordable grain scores zero, so 31 of our 40 readers share a single
  score in the most degenerate orthography. Of the 468 percentile
  criteria available across our languages and cutoffs, 190 select
  different sets under two opposite tie-breaking rules. The cutoff
  itself is well defined; what the model's own output cannot determine
  is which of the tied readers fall below it.
\end{itemize}

The other 278 criteria have no tie at the cutoff, and for most of them
the selected readers still change with the orthography. Two
orthographies select the same readers exactly when, in the second
orthography, every reader whom the first one selects scores strictly
below every reader whom it does not select (Shavit, in preparation). By
that condition, 266 of the 278 select a different set of readers in at
least one of the other eleven orthographies. The 12 that never change
are the criteria that select every reader but the mildest. For a finite
group of readers, the two statements cited to Shavit (in preparation)
are facts about ranks, the first two of the three proved above. For a
population described by a distribution with no probability mass at the
cutoff, the share below the \(q\)-quantile is \(q\) by the definition of
a quantile.

The reversal rate is also not a stable quantity. Moving \(\tau\) across
the thresholds that our check sweeps, from 1.5 to 3, moves it from 2.5\%
to 26.2\%. The rate tracks how many readers share the failure floor (the
lowest score the model can return, which every reader with no affordable
grain receives) and not how much the model reorders. We therefore do not
report the rate as an estimate. Because it leaves out the ties, it is
only a lower bound on how often the condition fails at the adopted
\(\tau\).

\hypertarget{a.9-the-prevalence-fit-fixes-spacings-not-a-location-or-a-scale}{%
\subsubsection{A.9 The prevalence fit fixes spacings, not a location or
a
scale}\label{a.9-the-prevalence-fit-fixes-spacings-not-a-location-or-a-scale}}

§6.2's prevalence fit has an exact location-and-scale indeterminacy in
its latent severity scale, a \emph{gauge freedom}, which limits what a
good fit could ever mean. The population layer draws severity from a
lognormal distribution with parameters \(\mu\) and \(s\) and predicts,
for language \(l\),

\[p_l = 1 - \Phi\!\left(\frac{\log \sigma^{*}_{l} - \mu}{s}\right),\]

with \(\Phi\) the standard normal distribution function, for
\(0 < \sigma^{*}_{l} < \infty\). A language with no finite critical
severity has prevalence 0. A language with reserve at or below zero
(Appendix A.2) has prevalence 1, because the lognormal puts no mass at
zero severity; only a negative reserve means failure at zero itself.
Write \(x_{l} = \log \sigma^{*}_{l}\). For any \(a > 0\) and any real
\(b\), the substitution

\[x_l \to a x_l + b, \qquad \mu \to a\mu + b, \qquad s \to a s\]

leaves \((x_{l} - \mu)/s\) unchanged at every \(l\), and therefore
leaves \emph{every} predicted prevalence exactly unchanged.

The freedom arises because the map from the model's severity price to a
reader's severity has no anchor. The cost model does not produce it. The
freedom moves every log critical severity by one common affine map. At
the fitted values the cost model's own parameters cannot produce that
map: neither a common shift nor a common rescaling lies in the span of
the critical severities' derivatives with respect to \(\tau\) and
\(\lambda\). The prevalence likelihood therefore identifies only the
standardized shape of the critical-severity vector, its spacings
relative to its own spread, and never its absolute location or scale.
Convert each observed rate to a normal tail score
\(z_{l} = \Phi^{-1}(1 - p_{l})\). An exact lognormal fit exists
precisely when \(\log \sigma^{*}_{l} = \mu + s\,z_{l}\) for all \(l\),
that is, when the log critical severities lie on one straight line
against the tail scores. Fitting \(\mu\) and \(s\) is fitting that line.

An external anchor for \(\sigma^{*}\) removes the indeterminacy. With
the log critical severities fixed, \(\mu\) and \(s\) are the intercept
and slope of one line through points that are not all equal, so they are
recovered uniquely. In a numerical check, the recovery returns the
generating values to fourteen decimal places, while three different
\((\mu, s)\) pairs fit the same prevalences exactly once the critical
severities move with them.

Two conditions make the recovered fit a unique lognormal, a third makes
a good fit informative, and the fit meets all three. A unique fit needs
at least two rates that differ and a positive fitted slope. An
informative fit needs at least three languages.

\emph{At least two rates must differ.} The fit is a least-squares line
through the points \((z_{l}, \log \sigma^{*}_{l})\). The fit's design
matrix has the two columns \(1\) and \(z\), and that matrix's Gram
determinant is \(M^{2}\) times the variance of the tail scores, where
\(M\) counts languages. So the fit has exactly one solution if and only
if at least two of the observed prevalence rates differ, a rank
statement rather than a numerical observation. The condition can fail in
practice. The Lindgren reading-only row quoted in §6.2 reports 16\% in
Italy and 16\% in the United States, the cutoff's percentile. If all the
rates are equal, any scale \(s\) reproduces the one common tail score,
so \(s\) stays free even with the critical severities anchored. The four
rates the fit uses do differ.

\emph{The fitted slope must be positive.} A unique least-squares line
with \(s \leq  0\) is arithmetically fine and is not a lognormal at all.
A unique line is therefore necessary for identification and not
sufficient. The slope is positive exactly when the tail scores and the
log critical severities have positive covariance. Orthographies with
lower critical severity then tend to have higher prevalence, but single
pairs can break the order: the four rates meet the condition although
Finnish is out of order (§6.2). At the adopted settings, the slope would
be negative with the Spanish study's broader rate, 8.6\%, in place of
3.2\%.

\emph{At least three languages are needed before a good fit tests
anything.} Two points always lie on a line. With two languages, an exact
lognormal fit exists exactly when the language with the lower critical
severity has the higher prevalence, and two equal rates fit only two
equal critical severities and leave \(s\) free. A good two-language fit
therefore shows only the order. From three languages upward, \(M - 2\)
degrees of freedom are left over, and the straightness of the line
becomes a real test.

The gauge freedom \((a, b)\) differs from \(\tau\)'s. \(\tau\) enters
each language's critical severity through that language's own last
affordable grain, with coefficient \(1/A_{g}\). Moving \(\tau\)
therefore moves the critical severities by different amounts, which is
not a common affine map on the log critical severities. The \((a, b)\)
freedom is exactly a common affine map, so neither freedom can reproduce
the other.

\hypertarget{appendix-b.-the-values-behind-2-to-7}{%
\subsection{Appendix B. The values behind §§2 to
7}\label{appendix-b.-the-values-behind-2-to-7}}

The seven tables print the values that §§2.1, 5, 6.3, 6.5 and 7 take
from the released files, and the text around them gives details that
§§2.1, 4, 5, 6.3 and 7 point to. Appendix D names the scripts that write
and check them.

\Needspace{30\baselineskip}

\textbf{Table B1. The evidence scorecard (§6.5).} Each row is one
finding in \path{data/evidence_scorecard.txt}, and each cell shows
whether a configuration reproduces it. The first two result columns,
``plain'' and ``acq.'' (acquisition), are the versions compared in §6.5,
both at the adopted storage cost \(\lambda = 2\times 10^{-4}\) and the
reader population's location \(\mu = -1.0\). The third column (``low
storage cost'') is the acquisition version at
\(\lambda = 2\times 10^{-5}\), below the admissible band. The last two
(``low location'') move the population's location to \(\mu = -2.5\).
``Compares'' marks a finding the scorecard uses to choose between
configurations, ``check'' one that every configuration must pass, and
``contested'' one that another sourced finding contradicts. ``Derived''
marks a statement that comes from the model itself, and ``known
failure'' a finding that no configuration reproduces but the scorecard
still lists. The first three rows are the findings of Table 3. A row
marked ``compares'' keeps that mark even if another finding contradicts
it or no configuration reproduces it. ``n/a'' means that this table
gives no verdict for that configuration on the finding. ``Not scored''
marks the growth row, because its check compares only the measured
ambiguity of English and Spanish and runs neither version, and the two
second-language rows, because the plain version has no second-language
reader and the paper's comparison leaves them out. The two
second-language rows rest on Shahar-Yames and Prior (2017, Table 2,
p.~1075): language-minority fifth graders read vowelized text less
accurately than native readers (92.3\% against 94.4\%) and unvowelized
text less accurately by a wider margin (87.8\% against 91.6\%). The
acquisition version predicts no penalty on pointed text, so its cell
there reads ``no''. These readers only approximate the model's
second-language reader, who has no Hebrew morphology, so the rows test
the direction of the prediction and not its size.

\begingroup\footnotesize

\begin{longtable}[]{@{}
  >{\raggedright\arraybackslash}p{(\columnwidth - 14\tabcolsep) * \real{0.30}}
  >{\raggedright\arraybackslash}p{(\columnwidth - 14\tabcolsep) * \real{0.14}}
  >{\raggedright\arraybackslash}p{(\columnwidth - 14\tabcolsep) * \real{0.09}}
  >{\raggedright\arraybackslash}p{(\columnwidth - 14\tabcolsep) * \real{0.09}}
  >{\raggedright\arraybackslash}p{(\columnwidth - 14\tabcolsep) * \real{0.09}}
  >{\raggedright\arraybackslash}p{(\columnwidth - 14\tabcolsep) * \real{0.09}}
  >{\raggedright\arraybackslash}p{(\columnwidth - 14\tabcolsep) * \real{0.09}}
  >{\raggedright\arraybackslash}p{(\columnwidth - 14\tabcolsep) * \real{0.09}}@{}}
\toprule
finding & source & role & plain & acq. & acq., low storage cost & acq.,
low location & plain, low location \\
\midrule
\endhead
The word-length effect on word-recognition time in lexical decision
shrinks from Grade 2 to Grade 4 & Heß et al.~(2026) & compares & no &
yes & yes & yes & no \\
A reader with a greater deficit is not faster & Lyytinen et al.~(2015) &
compares & no & yes & yes & yes & no \\
In a transparent orthography, phonological awareness predicts accuracy
and rapid naming predicts fluency (scored on fluency) & Lyytinen et
al.~(2015) & compares & no & yes & no & yes & no \\
Phonological awareness loses its predictive strength earlier in a
transparent orthography than in a non-transparent one (tested across
languages, not across ages: rapid naming's advantage for fluency should
grow as ambiguity falls) & Lyytinen et al.~(2015) & compares & no & no &
no & no & no \\
Accuracy stays near ceiling in a transparent orthography and not in a
deep one & Lyytinen et al.~(2015) & check & yes & yes & yes & yes &
yes \\
A reader can be impaired in English and able to read Japanese & Wydell
\& Butterworth (1999) & check & yes & yes & yes & yes & yes \\
Above some severity, Japanese reading runs through whole kanji words &
the model itself & derived & yes & no & no & no & yes \\
An impaired English reader cannot read every word from a memorized sight
vocabulary & Wydell \& Butterworth (1999) & check & yes & yes & yes &
yes & yes \\
Language-minority readers are penalized on pointed text & Shahar-Yames
\& Prior (2017) & not scored & n/a & no & yes & no & n/a \\
Language-minority readers are also penalized on unpointed text &
Shahar-Yames \& Prior (2017) & not scored & n/a & yes & yes & yes &
n/a \\
Phonological awareness adds almost nothing to fluency in Finnish &
Khanolainen et al.~(2024) & known failure & no & no & no & no & no \\
Reading skill grows more slowly in a deeper orthography & Caravolas et
al.~(2013) & not scored & n/a & n/a & n/a & n/a & n/a \\
Predictor weights do not differ across orthographies & Caravolas et
al.~(2013) & contested & n/a & n/a & n/a & n/a & n/a \\
The phonological weight on accuracy rises with depth & Ziegler et
al.~(2010) & compares & no & no & no & no & no \\
Phonological awareness outweighs rapid naming for accuracy in every
language & Ziegler et al.~(2010) & compares & yes & yes & yes & yes &
no \\
In Finnish, phonological awareness outweighs rapid naming for reading
speed & Ziegler et al.~(2010) & contested & no & no & yes & no & no \\
The rapid-naming weight does not vary significantly with depth & Ziegler
et al.~(2010) & contested & no & no & yes & no & no \\
The phonological weight on reading speed rises with depth & Ziegler et
al.~(2010) & compares & no & no & no & yes & no \\
\bottomrule
\end{longtable}

\endgroup

\Needspace{21\baselineskip}

\textbf{Table B2. How strongly phonological severity predicts decode
time (§6.3).} Each cell is the Pearson correlation between a reader's
phonological severity and their modeled decode time, over the readers
who can read. The rows are the five orthographies Ziegler et al.~(2010)
measured, ordered from shallow to deep by our measured ambiguity \(H\)
at the phoneme grain. Each population has 2,000 readers drawn with a
fixed seed. Both severities are lognormal, with location \(\mu\), spread
0.6 and a correlation of 0.5 between their logarithms. The fluency
finding requires the correlation's size to rise with depth. In this row
order only the last column, the acquisition version at \(\mu = -2.5\),
meets it. In Ziegler et al.'s own depth order, which puts French last,
no column does.

\begin{longtable}[]{@{}
  >{\raggedright\arraybackslash}p{(\columnwidth - 10\tabcolsep) * \real{0.20}}
  >{\raggedright\arraybackslash}p{(\columnwidth - 10\tabcolsep) * \real{0.14}}
  >{\raggedright\arraybackslash}p{(\columnwidth - 10\tabcolsep) * \real{0.15}}
  >{\raggedright\arraybackslash}p{(\columnwidth - 10\tabcolsep) * \real{0.18}}
  >{\raggedright\arraybackslash}p{(\columnwidth - 10\tabcolsep) * \real{0.15}}
  >{\raggedright\arraybackslash}p{(\columnwidth - 10\tabcolsep) * \real{0.18}}@{}}
\toprule
orthography & \(H\) at the phoneme grain & plain, \(\mu = -1.0\) &
acquisition, \(\mu = -1.0\) & plain, \(\mu = -2.5\) & acquisition,
\(\mu = -2.5\) \\
\midrule
\endhead
Finnish & 0.029 & -0.5032 & +0.4125 & -0.7787 & +0.7215 \\
Hungarian & 0.046 & -0.5006 & +0.4911 & -0.7211 & +0.8088 \\
French & 0.470 & +0.9635 & +0.9635 & +0.9945 & +0.9945 \\
Dutch & 0.547 & -0.8152 & +0.9536 & -0.4771 & +0.9953 \\
Portuguese & 0.985 & -0.0423 & +0.9656 & -0.7238 & +0.9975 \\
\bottomrule
\end{longtable}

\emph{The step test (§6.3).} The step test, by which Table B1 scores the
phonological weight's rise with depth, requires a weight that rises at
every step across the five languages. The test has an accuracy form and
a reading-speed form, named for the outcome that the weight predicts.
Both forms fail at the adopted population in both versions. Ziegler et
al.'s own weights fail the step test (Hungarian 0.45 above Dutch 0.39;
their Table 2), so the test is too strict. With the languages ordered by
our measured ambiguity, as in Table B2, the step test gives three
outcomes.

\begin{itemize}
\tightlist
\item
  The accuracy form on raw severity fails under every configuration; in
  the adopted plain one, French (deepest of the five on Ziegler et al.'s
  index) falls below Finnish (shallowest).
\item
  The accuracy form on square-root, log or rank severity passes only
  under the acquisition version with a reader population other than the
  adopted one. On rank severity, French lies above Finnish in the
  adopted plain configuration.
\item
  The reading-speed form fails in the adopted plain configuration. The
  reading-speed form passes only under the acquisition version with the
  low-location population, \(\mu = -2.5\) (Table B2).
\end{itemize}

\emph{The correlations (§6.3).} In §6.3's draw, severity and accuracy
correlate 0.780 in size in Finnish, 0.695 in Hungarian, 0.651 in Dutch
and 0.669 in Portuguese.

\Needspace{12\baselineskip}

\textbf{Table B3. The swept values behind Figure 5's grid.} The five
thresholds and five storage costs make the 25 cells, and the storage
costs are equally spaced across the admissible band, which §7 sets with
Proposition 4's condition, at \(\tau = 2\) (Appendix A.4); the first of
them is the band's excluded lower edge. The adopted \(2\times 10^{-4}\)
lies 56\% of the way up the band. With 2,136 kanji and no residual
ambiguity, the band would be 3.3× as wide; the dissociation in AS allows
costs up to 0.00325. The offset is sampled at \(\tau = 2\) and
\(\lambda = 2\times 10^{-4}\), and §7's certificate covers its entire
range there.

\begin{longtable}[]{@{}ll@{}}
\toprule
swept freedom & values \\
\midrule
\endhead
threshold \(\tau\) & 1.5, 2.0, 2.5, 3.0, 4.0 \\
storage cost \(\lambda\) & 5.000e-05, 1.172e-04, 1.845e-04, 2.517e-04,
3.189e-04 \\
assembly-budget offset & 0, 0.05, 0.1, 0.2, 0.4, 0.8 \\
\bottomrule
\end{longtable}

\emph{One freedom at a time.} We moved the threshold, the
assembly-budget offset and the model version, each with the others
fixed. The pairs that fail include two that matter elsewhere in the
paper: English/Portuguese, the pair affected by the limitation of the
depth measure (§3), and Finnish/Spanish, the pair that determines
whether critical severity follows published depth rankings from English,
the deepest, to Finnish, the shallowest (§8.1). The offset alone moves
only 5 pairs, all of them also moved by \(\tau\).

\emph{Threshold and storage cost together.} Proposition 4 constrains
\(\tau\) and \(\lambda\) jointly (Appendix A.4), so the joint sweep runs
across the \(\lambda\) band that Proposition 4 requires. The grid keeps
a pair of orthographies only if the pair also passes the one-at-a-time
tests. A reversal region narrower than one of the grid's 25 cells would
go unseen.

\emph{The grid and the wedge.} A grid built at one threshold leaves the
wedge when the threshold moves, which accounts for the grid's two odd
regimes. The two cells where Japanese crosses the threshold lie above
the wedge, and the four cells where no language crosses lie at or below
its lower edge (Appendix A.4). In the other 19 cells every alphabetic
system fails and Japanese does not, and the grid's count uses these 19.
The grid keeps all 35 certified pairs, because its 19 cells are points
of the certified region and it applies the same test of the acquisition
version.

\Needspace{22\baselineskip}

\textbf{Table B4. The 35 orderings certified over the part of the box
inside the wedge (§7).} Each pair appears once, in the row of the
language that comes first in the alphabet. An asterisk marks the three
pairs not certified over the whole wedge, with \(\tau\) from 1.5 to 4.0.
A bracket gives the \(\tau\) at which the acquisition version reverses
the pair. The counts without the bracketed pairs (Table B7) are upper
bounds because \(\lambda\) and \(\kappa\) stay at their adopted values.

\begin{longtable}[]{@{}
  >{\raggedright\arraybackslash}p{(\columnwidth - 2\tabcolsep) * \real{0.18}}
  >{\raggedright\arraybackslash}p{(\columnwidth - 2\tabcolsep) * \real{0.82}}@{}}
\toprule
orthography & certified partners later in the alphabet \\
\midrule
\endhead
Danish & Finnish, Hungarian, Norwegian, Spanish, Swedish \\
Dutch & English, Finnish, Hungarian, Spanish {[}3.346{]}, Swedish \\
English & Finnish, German, Hungarian, Italian, Norwegian, Spanish,
Swedish \\
Finnish & French {[}2.065{]}, German, Norwegian, Portuguese, Swedish \\
German & Hungarian, Spanish {[}3.428{]}, Swedish \\
Hungarian & Italian*, Norwegian, Portuguese, Spanish*, Swedish \\
Italian & Portuguese, Spanish* \\
Norwegian & Spanish {[}3.456{]}, Swedish \\
Portuguese & Spanish \\
\bottomrule
\end{longtable}

Notes to Table B4. \emph{The certificate.} Each critical severity is the
largest of finitely many functions affine in \(\tau\) and \(\lambda\),
so checking finitely many vertices, in exact arithmetic, decides each
pair. A certificate for the threshold and the storage cost alone and the
grid keep the same number of pairs, but each set holds two pairs that
the other lacks. The certificate rejects Danish/Dutch and
Portuguese/Swedish, because each reverses strictly inside one cell of
the grid and at no sampled point. The certificate keeps French/Hungarian
and Spanish/Swedish, which both reverse under the acquisition version of
§2.3. \emph{The wedge and the box.} The wedge and the box have the same
\(\lambda\) interval at \(\tau = 2.0\), but both ends of the wedge's
interval are lower than the box's at smaller thresholds and higher at
larger ones. \emph{The whole box.} Over the whole box, Hungarian and
Spanish change order in a narrow strip, with thresholds of about 1.6 to
1.8 and storage costs of about 2.8e-4 to 3.2e-4, where Japanese can fail
too.

\Needspace{32\baselineskip}

\textbf{Table B5. The measured inputs of the cost, grain by grain.} For
each grain, \(H\) is the ambiguity in bits (\(H_{g}\)), \(N\) is the
number of distinct unit types (\(N_{g}\)), and \(n\) is the number of
units per word of §3, the measured chunk count adjusted for word length
(for the mora and the single kanji, an assumed value: §3). The
orthographies run from the most to the least ambiguous at the smallest
grain, with Japanese last. For Japanese, the three groups of columns are
the mora, the single kanji and the kanji word. The kanji word's \(N\)
counts distinct characters (§6.1). The whole-word grain of the other
twelve orthographies has zero ambiguity, 40,000 unit types and one unit
per word. English is the matched sample of 20,000 words (§3), and the
note below the table covers its morpheme entry.

\begingroup\footnotesize\setlength{\tabcolsep}{4pt}

\begin{longtable}[]{@{}lrrrrrrrrr@{}}
\toprule
orthography & phoneme \(H\) & \(N\) & \(n\) & syllable \(H\) & \(N\) &
\(n\) & morpheme \(H\) & \(N\) & \(n\) \\
\midrule
\endhead
Portuguese & 0.9851 & 218 & 6.64 & 0.6991 & 3,186 & 2.96 & 0.8087 &
5,233 & 2.09 \\
Danish & 0.9798 & 300 & 6.11 & 0.9839 & 5,367 & 2.63 & 0.7244 & 6,214 &
1.99 \\
English & 0.9254 & 331 & 6.22 & 1.0051 & 9,508 & 2.42 & 0.9520 & 6,287 &
2.17 \\
German & 0.6044 & 174 & 6.42 & 0.5104 & 6,252 & 2.45 & 0.4668 & 5,296 &
2.15 \\
Norwegian & 0.5993 & 71 & 6.47 & 0.7854 & 5,245 & 2.49 & 0.5964 & 5,082
& 2.05 \\
Dutch & 0.5471 & 151 & 6.53 & 0.5274 & 6,535 & 2.44 & 0.4353 & 5,574 &
2.12 \\
French & 0.4703 & 533 & 5.24 & 0.2675 & 8,705 & 2.21 & 0.4402 & 9,656 &
1.81 \\
Italian & 0.4318 & 182 & 6.98 & 0.5104 & 2,690 & 3.13 & 0.5542 & 3,533 &
2.22 \\
Swedish & 0.4171 & 94 & 6.39 & 0.5782 & 5,714 & 2.47 & 0.3668 & 5,302 &
2.06 \\
Spanish & 0.3233 & 97 & 7.00 & 0.2491 & 2,965 & 2.95 & 0.2006 & 4,582 &
2.14 \\
Hungarian & 0.0465 & 87 & 6.80 & 0.0168 & 5,227 & 2.76 & 0.0496 & 4,512
& 2.07 \\
Finnish & 0.0292 & 68 & 6.77 & 0.0388 & 2,889 & 2.94 & 0.0402 & 5,856 &
2.05 \\
Japanese & 0.1119 & 94 & 3.68 & 1.0704 & 5,814 & 3.68 & 0.1327 & 5,855 &
1.00 \\
\bottomrule
\end{longtable}

\endgroup

Note to Table B5. English's morpheme row uses 2.17 units per word, from
the full lexicon, and the matched sample gives 2.35 (§3). Some printed
values would change with 2.35. The reversal rate at a threshold of 3
would be 26.0\% (Appendix A.8). English and French would keep their
order, so the certified counts 37, 35, 32, 31 and 28 in Table B7 would
each rise by one. With 2.17 kept, rounding units per word as printed
would also raise each count by one: Danish/Dutch would pass. English's
morpheme line in Figure 1 is drawn with 2.17.

\Needspace{12\baselineskip}

\textbf{Table B6. Never-selected grains under other settings (§5).}

\begin{longtable}[]{@{}
  >{\raggedright\arraybackslash}p{(\columnwidth - 14\tabcolsep) * \real{0.10}}
  >{\raggedright\arraybackslash}p{(\columnwidth - 14\tabcolsep) * \real{0.12}}
  >{\raggedright\arraybackslash}p{(\columnwidth - 14\tabcolsep) * \real{0.12}}
  >{\raggedleft\arraybackslash}p{(\columnwidth - 14\tabcolsep) * \real{0.11}}
  >{\raggedleft\arraybackslash}p{(\columnwidth - 14\tabcolsep) * \real{0.13}}
  >{\raggedleft\arraybackslash}p{(\columnwidth - 14\tabcolsep) * \real{0.13}}
  >{\raggedleft\arraybackslash}p{(\columnwidth - 14\tabcolsep) * \real{0.11}}
  >{\raggedright\arraybackslash}p{(\columnwidth - 14\tabcolsep) * \real{0.18}}@{}}
\toprule
grains & storage costs & English words & never selected & dominated &
shadowed & outside & gaps, bits \\
\midrule
\endhead
ladder & admissible & sample & 7 & 5 & 1 & 1 & 0.2229 \\
ladder & wide & sample & 6 & 5 & 1 & 0 & 0.2229 \\
ladder & admissible & full list & 7 & 5 & 1 & 1 & 0.2229 \\
byte-pair & admissible & sample & 17 & 6 & 4 & 7 & 0.0012 to 0.0146 \\
byte-pair & admissible & full list & 19 & 7 & 6 & 6 & 0.0012 to
0.6862 \\
byte-pair & admissible & sample, 2.35 & 15 & 6 & 3 & 6 & 0.0012 to
0.0090 \\
\bottomrule
\end{longtable}

Note to Table B6. ``Outside'' counts grains selected only outside the
swept range. The last row uses 2.35 units per word (note to Table B5).
The fourth row uses the unrounded 2.1662; with 2.17 it reads 16, 6, 4
and 6. The wide sweep runs from 1e-6 to 100, and severity from 0 to 2.4;
two whole-word grains of the byte-pair set, Hungarian's and Finnish's,
need only a severity above 2.4. Hungarian's syllable grain is selected
below \(\lambda = 2.4\times 10^{-5}\). On the ladder, Danish's gap is
23\% of the grain's ambiguity, and its best mixture holds one part
phoneme grain to six parts morpheme grain and needs 1.58 links per word.
In the fourth row, the gaps are 0.7\% (Spanish) to 15\% (Hungarian) of
the grain's ambiguity. The numbers of never-selected syllable grains at
\(\alpha\) 0.4, 0.6, 0.8, 1.0 and 1.5 are 2, 5, 7, 7 and 0 over the
admissible band, and 0, 3, 6, 6 and 0 over the wide sweep. At 0.8,
Spanish's replaces English's.

With the full list, English never selects its syllable grain at any of
the five values. On the byte-pair set, two other English byte-pair
grains and the morpheme grain are then shadowed, instead of the one in
§5, and the largest gap is 87\% of its grain's ambiguity.

\Needspace{12\baselineskip}

\textbf{Table B7. Pairs that keep their order, of 66 (§7).}

\begin{longtable}[]{@{}
  >{\raggedright\arraybackslash}p{(\columnwidth - 6\tabcolsep) * \real{0.37}}
  >{\raggedright\arraybackslash}p{(\columnwidth - 6\tabcolsep) * \real{0.20}}
  >{\raggedleft\arraybackslash}p{(\columnwidth - 6\tabcolsep) * \real{0.14}}
  >{\raggedright\arraybackslash}p{(\columnwidth - 6\tabcolsep) * \real{0.30}}@{}}
\toprule
tests & region & pairs & what the count leaves out \\
\midrule
\endhead
the three tests of §7 & box & 35 & \(\kappa\), input errors \\
the same, and the acquisition version's threshold & box & at most 31 &
its \(\lambda\), \(\kappa\) \\
three tests & wedge & 32 & \(\kappa\), input errors \\
the same, and the acquisition version's threshold & wedge & at most 28 &
its \(\lambda\), \(\kappa\) \\
three tests & whole box & 34 & \(\kappa\), input errors \\
first test alone (threshold, storage cost) & box & 37 & offset,
acquisition version \\
19 grid cells, and one freedom at a time & sampled settings & 37 &
settings between the samples \\
one freedom at a time & sampled settings & 45 & joint changes \\
three tests, alphabetic ambiguities off by up to 0.0106 bits & box & 34
& \(\kappa\) \\
three tests, alphabetic ambiguities off by up to 0.1 bits & box & 23 &
\(\kappa\) \\
three tests, English from the full list & box & 36 & \(\kappa\), input
errors \\
\bottomrule
\end{longtable}

Note to Table B7. A ``box'' row covers the part of the box inside the
wedge; ``whole box'' leaves out only the part below it, where every pair
ties. The two rows on ambiguities count the orders that no such error
can reverse; six of the 12 lost at 0.1 bits are green in Figure 5. With
the full list, all 35 hold and English/French joins them.

\emph{Counting ambiguity per unit and per word (§2.1).} In the measured
table, a larger grain is less ambiguous in most orthographies only under
the per-word count, which is not the default. Per unit, at least one
step to a larger grain (phoneme to syllable, syllable to morpheme) does
not lower ambiguity in nine of our twelve alphabetic orthographies by
point estimate, because a bigger unit contains more of a word's
uncertainty: Norwegian's syllable grain is \emph{more} ambiguous per
unit than its phoneme grain. (For two of the nine, Danish and Finnish,
Shavit (2026) treats the syllable step as level.) Per word, both steps
lower ambiguity in ten of twelve. French and Hungarian are the
exceptions, because their morpheme grains carry more per-word ambiguity
than their syllable grains. Under the per-word count seven syllable
grains are again never selected, but Italian's replaces Hungarian's, and
most phoneme grains are never selected either.

\emph{Portuguese and English (§4).} In our own table, Portuguese and
English are non-dominated at the phoneme grain, and the crossover is at
\(\lambda^{*}\) = 5.2832e-04 against an adopted \(2\times 10^{-4}\), so
above the crossover which language is ``deeper'' has two different
answers depending on whether one reads \(H\) alone or the cost at zero
severity (Portuguese words have more phoneme-grain units, so the
crossover rises with severity). The crossover is the entropy gap divided
by the inventory gap, \((0.9851 - 0.9254)/(331 - 218) =\) 597/1,130,000,
and the adopted \(\lambda\) is 62\% below it, so at the adopted setting
the two rankings agree. The crossover is exact for the four-decimal
values stored in \path{data/entropy_table.tsv}, and for English in
\path{data/lexicon_size_control.tsv}. Our sample is unusual: over 100
further samples of 20,000 English words the crossover runs from 3.14e-4
to 5.83e-4 (median 4.11e-4), always above the adopted \(\lambda\).

Whether ambiguity alone and the full cost rank English and Portuguese
differently at the adopted \(\lambda\) depends on English's lexicon
size. On English's full list, 114,954 words against Portuguese's 20,000,
English has 532 phoneme-grain units rather than the 331 of its matched
rows. The crossover then falls to 1.5637e-04, and the adopted
\(\lambda\) is 28\% above it, so the two rankings disagree there. On the
matched rows, the two rankings disagree at some prices inside the
admissible wedge of §7, but only where the threshold \(\tau\) exceeds
3.23, against the adopted 2.0 (1.97 to 3.55 over the 100 samples).

\hypertarget{appendix-c.-the-partition-version-some-words-stored-the-rest-assembled}{%
\subsection{Appendix C. The partition version: some words stored, the
rest
assembled}\label{appendix-c.-the-partition-version-some-words-stored-the-rest-assembled}}

A reader probably does not use one grain for a whole language. Each word
is either stored whole or assembled, with storage paid once and assembly
paid per encounter, so

\[\text{memorize } w \iff \lambda < P(w)\, C_{\text{asm}}(w, \sigma),\]

where \(P(w)\) is the word's encounter probability and
\(C_{\text{asm}}(w, \sigma)\) the cost of assembling it rather than
retrieving it. By this rule a reader stores a word when its one-time
storage cost is smaller than the assembly cost that storing the word
saves. Two qualifications apply. First, the rule is not a minimum
description length derivation: a description-length argument needs an
explicit code for the stored lexicon and the residual, which we have not
written. Second, the comparison is dimensionally incomplete as written:
a one-time cost is compared with a per-encounter expected cost, so a
horizon belongs in it. With \(T\) the expected number of future
encounters the rule is \(S_{w} < T\,P(w)\,C_{\text{asm}}(w, \sigma)\),
and the \(\lambda\) above is therefore an \emph{amortized} storage cost
per unit that has absorbed \(T\), not a pure memory cost. The partition
therefore identifies the ratio of storage cost to horizon but neither
one separately. A common \(T\) preserves the order of words and moves
the cutoff. Ranking by \(P(w)\,C_{\text{asm}}(w, \sigma)\) is unchanged,
so the sequence in which words enter the stored vocabulary is unchanged;
but a word is stored when \(T\) exceeds
\(S_{w} / [P(w)\,C_{\text{asm}}(w, \sigma)]\), and raising \(T\) moves
more words over their own thresholds. Every statement about the
partition here is made at a given amortized storage cost per unit,
\(\lambda = S / T\), which we sweep, so a change in \(T\) alone only
relabels the swept axis. A \emph{count} of stored words does depend on
the horizon, so each count we report for the partition is given with its
\(\lambda\). The rule implies the frequency weighting: high-frequency
words tend to enter the stored vocabulary first, which resembles the
sight-word inventories that many reading curricula teach. Raising
\(\sigma\) moves the cutoff down that order, so a reader with a greater
deficit stores more words.

The order differs from the frequency rank. The decision is ranked by
\(P(w)\,C_{\text{asm}}(w, \sigma)\), and with assembly cost proportional
to a word's link count the ranking is by frequency \emph{times length}.
On the German, Spanish and Finnish lexicons the difference is
systematic: with words assembled at the phoneme grain, at the adopted
\(\lambda = 2\times 10^{-4}\) and severities 0.05 to 0.35, about one in
eight to one in five of the stored words are not among the \(n\) most
frequent words, where \(n\) is the number of stored words, because
frequent words are short and short words have few links. The comparison
with sight-word inventories is therefore approximate: the words that the
model stores but a frequency rule would not are the long ones. The
storage cutoff itself moves through a fixed order, since the severity
term is common to every word and cannot reorder them.

The partition is a different model from the plain version of §2.1, in
which the reader chooses \emph{one} grain for a whole language by
minimizing \(H_{g} + \lambda\,N_{g} + \sigma\,A_{g}\). In this appendix
the reader chooses \emph{per word} whether to store or assemble. The
decision unit changes, so the theorems do not transfer automatically.
Writing the assembly cost of word \(w\), with \(n_{w}\) its number of
links, as
\(C_{\text{asm}}(w, \sigma) = n_{w}\,[H + \sigma\,(H + h_0)]\), with the
conversion \(\beta\) of §2.2 at 1, the storage switch for a word with at
least one link occurs at

\[\sigma_w = \frac{\lambda/(P(w)\, n_w) - H}{H + h_0},\]

which is a \emph{family} of word-specific crossovers indexed by
frequency and length, not the few language-wide crossovers that the
plain version produces. A word with no link costs nothing to assemble,
so the reader never stores it. Three consequences follow:

\begin{enumerate}
\def\labelenumi{\arabic{enumi}.}
\tightlist
\item
  \textbf{The whole-word route (Proposition 4) does not transfer.} The
  proposition is all-or-none: a language whose whole-word grain is
  affordable is immune at every severity. Storing a \emph{subset} of
  words cannot cap the cost of the words outside it, so under the
  partition a reader can store a serviceable sight-word lexicon and
  still fail on unfamiliar and low-frequency items. The Japanese
  immunity result in §6.1 is a statement about §2.1's model and should
  not be read as a statement about readers.
\item
  \textbf{The monotonicity theorem has a different subject here.}
  Proposition 1's ``worse readers choose coarser grains'' is a claim
  about a grain index. Its counterpart here is that the \emph{stored set
  expands} with severity (nested and nondecreasing, provided
  \(H + h_0 > 0\)). The counterpart is a different proposition about a
  different object, and this appendix's numbers support the counterpart.
\item
  \textbf{The partition's stored set need not correspond to any grain on
  the ladder.} A per-word lexicon is a different representation from a
  coarser grain, so no result derived by minimizing over the ladder
  applies to a per-word lexicon.
\end{enumerate}

We leave open whether the partition version or the one-grain version is
the model we propose. The choice is separate from the one in §6.5: there
the cost changes, and here the decision unit changes.

\hypertarget{appendix-d.-the-main-scripts-section-by-section}{%
\subsection{Appendix D. The main scripts, section by
section}\label{appendix-d.-the-main-scripts-section-by-section}}

\begin{itemize}
\tightlist
\item
  \textbf{Section 2 and Appendix C.} The chunk-count identity of §3 is
  checked against \path{data/entropy_table.tsv}. The ambiguity counts of
  §2.1, printed in Appendix B, are checked in
  \path{verification/p31_paper3_review_triage_2026-09-24.py} (check 6),
  and the coupling of §2.2 in
  \path{verification/p31_coupling_rederive_2026-10-09/}, each with its
  control. The whole-word convention of §2.2 is that of
  \path{model/cost.py}, and Appendix C's comparison of the two models
  was verified against \path{model/cost.py} and
  \path{model/partition.py}. The stored-word share is part D of
  \path{verification/p31_verify_rows_1_23_1_24_2026-09-08.py}, with its
  control. The severities and accuracies of the worked examples in §2.1
  and §6.3 come from
  \path{verification/p31_paper3_worked_examples_2026-12-22.py}.
\item
  \textbf{Section 4 and Appendix A.8.} The counts for the criterion
  result come from \path{model/theory.py}, run on the matched English
  rows by \path{pipeline/run_matched_english.py}. The 278, 266 and 12
  come from
  \path{analysis/p4-lemma1_2026-12-04a/p31_p4_lemma1_count.py}.
\item
  \textbf{Section 5.} The convexification gaps come from
  \path{pipeline/run_convexification_gap.py}, which
  \path{pipeline/run_matched_english.py} runs on the matched English
  rows of §3. The exact recomputation is
  \path{verification/p31_paper3_exact_gaps_2026-12-28.py}. The tracked
  \path{data/convexification_gap.txt} holds the full-lexicon run quoted
  in Appendix B. The \(\alpha\) recount and its planted row are
  \path{verification/p31_paper3_c3_controls_2026-12-19/alpha_count_control.py};
  it also finds one cell (Finnish, \(\alpha = 0.4\), wide sweep) where
  the released grid misses a selecting point; the note to Table B6
  counts it. Hungarian's threshold and the 84,000 come from
  \path{verification/p31_paper3_c3_controls_2026-12-19/hungarian_threshold.py}.
  The statuses in Figure 2 come from
  \path{verification/p31_paper3_worked_examples_2026-12-22.py}.
\item
  \textbf{Section 6.1.} The switch at severity 0.44 comes from
  \path{pipeline/run_kanji_route.py}. The costs of 1.30, 44.07 and 8.13
  bits and the critical severity 0.698 come from
  \path{verification/p31_japanese_check.py}. Japanese's critical
  severity of 3.81 under the pinned variant comes from
  \path{verification/p31_derive_wave12_2026-09-17.py}. English's
  critical severities, 0.193 in the plain model and 0.166 under that
  variant, come from \path{pipeline/run_matched_english.py}.
\item
  \textbf{Section 6.2 and Appendix A.9.} The three conditions for unique
  recovery are checked in
  \path{verification/p31_prevalence_gauge_2026-09-25.py}, and the
  identification check, with its control, in
  \path{verification/p31_paper3_review_triage_2026-09-24.py} (check 4).
\item
  \textbf{Section 6.3.} The slope table comes from
  \path{verification/p31_paper3_slope_vs_ziegler_2026-12-18.py}, the
  seven further seeds and the French draw from
  \path{verification/p31_paper3_floor_slopes_2026-12-18.py}, the step
  test from \path{verification/p31_paper3_step_test_2026-12-18.py}, the
  sign step's planted control and the 120 assignments from
  \path{verification/p31_paper3_c3_controls_2026-12-19/slope_sign_control.py},
  and the simulated grain switch and the decode-time condition from
  \path{verification/p31_p5_floor_truncation_2026-09-25.py}. The
  decode-time drop is checked in the released model code
  (\path{model/theory.py}).
\item
  \textbf{Section 6.4.} The trial-data reanalysis is
  \path{pipeline/run_development.py}, its shuffled and planted controls
  are
  \path{verification/p31_paper3_c3_controls_2026-12-19/hess_interval_control.py},
  the raw-latency shares are in
  \path{verification/p31_paper3_raw_latency_2026-12-18/}, and the pair
  criterion behind the switch split (72 of 74 grain pairs, Appendix A.3)
  is check 1 of
  \path{verification/p31_paper3_review_triage_2026-09-24.py}.
\item
  \textbf{Section 6.5.} The scorecard comes from
  \path{pipeline/run_evidence.py}, and the 4,000-orthography search from
  \path{verification/p31_derive_wave12_2026-09-17.py}. The 14\% fall in
  Table 3, the acquisition version's counts in Table 4 and the storage
  cost of 1.7e-4 come from
  \path{verification/p31_paper3_supporting_numbers_2026-12-22.py}. The
  checks behind §3's units per word for Japanese, §6.4's 12\% bound and
  correct responses, and §6.5's readers who can read are in
  \path{verification/p31_paper3_premise_checks_2026-12-22.py}.
\item
  \textbf{Section 7.} The exact ordering certificate is
  \path{verification/p31_ordering_certificate_2026-09-25.py}. The error
  bounds come from
  \path{verification/p31_paper3_measurement_settings_2026-12-28/measurement_error.py}.
\item
  \textbf{Section 8.1.} The item-level values come from
  \path{pipeline/run_lexicon.py}, run once per language;
  \path{data/item_level.tsv} holds the three results. The critical
  severities on the four-grain ladder and on the byte-pair set come from
  \path{verification/p31_paper3_supporting_numbers_2026-12-22.py}. The
  rime grain comes from \path{pipeline/run_rime.py} and
  \path{pipeline/run_rime_duality.py}, and its 0.77 bits from
  \path{verification/p31_rime_english_subsample.py}. In the folder of
  §7's error bounds, \texttt{settings\_recount.py} counts under the
  second syllable cutter and the aligner settings, and
  \texttt{realigned\_rows.py} trains the aligner.
\item
  \textbf{Section 8.3.} The predictions for the two proposed tests come
  from
  \path{verification/p31_paper3_protection_predictions_2026-12-24.py},
  and the correlation of 0.126 and the 490 readers from
  \path{verification/p31_paper3_protection_sample_size_2026-12-24.py},
  each with its controls.
\item
  \textbf{Appendix A.} The main scripts are
  \path{verification/p31_derive_wave12_2026-09-17.py} and
  \path{verification/p31_paper3_review_triage_2026-09-24.py}, with
  transcripts in \path{verification/logs/}. The seeded searches of A.2
  and A.3 are in \path{verification/p31_p3_appendix_searches.py}. The
  enumeration of A.8 is
  \path{verification/p31_rank_facts_2026-12-22.py}.
\item
  \textbf{Appendix B.}
  \path{verification/p31_paper3_appendix_tables_2026-12-04.py} writes
  every value of Tables B1 to B4 from the analysis outputs, and
  \path{verification/p31_paper3_appendix_tables_recheck_2026-12-04.py}
  recomputes Tables B2 and B4 and the storage costs of Table B3 from the
  measured tables without the model's code and checks Table B1 against
  the scorecard file. Table B5 comes from
  \path{verification/p31_paper3_worked_examples_2026-12-22.py}, Tables
  B6 and B7 from
  \path{verification/p31_paper3_tables_b6_b7_2026-12-28.py}, and the
  crossover's range from
  \path{verification/p31_crossover_100_samples_2026-12-25/}.
\end{itemize}

\begin{center}\rule{0.5\linewidth}{0.5pt}\end{center}

\hypertarget{data-and-code-availability}{%
\subsection{Data and code
availability}\label{data-and-code-availability}}

The code, the measured tables and the verification scripts named in this
paper are in the folder \path{paper3/} of
{\urlstyle{same}\def\UrlBreaks{\do\/}\def\UrlBigBreaks{}\mbox{https://}\nolinkurl{github.com/shaadam/p31DyslexiaData}}.
File paths in the text are relative to that folder. Running
\texttt{python3\ run\_all.py} there reruns the main scripts that need no
third-party file in under 15 minutes and checks each output against the
stored copy. The tables are computed from CMUdict, from espeak-ng
transcriptions of the 2018 FrequencyWords lists (film subtitles), from
JmdictFurigana and from UniDic. Shavit (2026) documents the alphabetic
sources. The source dictionaries and word lists are not included, and
the folder's NOTICES file names each one with its source and license.
The trial data of Heß et al.~(2026) are at
{\urlstyle{same}\def\UrlBreaks{\do\/}\def\UrlBigBreaks{}\mbox{https://}\nolinkurl{osf.io/3tcu8/}}
and the French Lexicon Project file at
{\urlstyle{same}\def\UrlBreaks{\do\/}\def\UrlBigBreaks{}\mbox{http://}\nolinkurl{www.lexique.org}}.
Appendix A gives the main settings and seeds behind the reported values,
and the scripts fix the rest.

\hypertarget{use-of-ai-tools}{%
\subsection{Use of AI tools}\label{use-of-ai-tools}}

AI tools (Claude, ChatGPT, Gemini, Perplexity and Wolfram) helped the
author draft technical passages, edit the language, write verification
code, search the literature and check the mathematics, and gave
adversarial reviews. The author directed this work and checked and
revised all text and code. No AI tool is an author.

\clearpage

\begin{verse}

\emph{From letters to words entire,}\\
\emph{The reader adapts as needs require.}\\
\emph{Where theory fails, new questions rise,}\\
\emph{And understanding we reprise.}

\end{verse}

\end{document}